\pdfoutput=1
\documentclass[aps,prx,reprint,superscriptaddress,longbibliography,floatfix]{revtex4-2}

\usepackage[utf8]{inputenc}
\usepackage[english]{babel}
\usepackage[T1]{fontenc}
\usepackage{fix-cm}
\usepackage{lmodern}
\usepackage{microtype}
\usepackage{amsmath,amssymb,amsthm}
\usepackage{mathtools}
\mathtoolsset{showonlyrefs}
\usepackage{booktabs}
\usepackage{longtable}
\usepackage{array}
\usepackage{graphicx}
\usepackage{enumitem}
\usepackage{xcolor}
\usepackage{placeins}
\usepackage{algpseudocode}
\usepackage{xurl}
\usepackage{hyperref}

\definecolor{qteal}{RGB}{15,108,125}
\definecolor{apsblue}{HTML}{1B4F9C}

\hypersetup{
  colorlinks=true,
  linkcolor=apsblue,
  citecolor=apsblue,
  urlcolor=apsblue
}
\newcommand{\figref}[2]{\hyperref[#1]{\ref*{#1}(#2)}}

\theoremstyle{plain}
\newtheorem{theorem}{Theorem}
\newtheorem{proposition}{Proposition}

\theoremstyle{definition}
\newtheorem{definition}{Definition}
\newtheorem{example}{Example}
\newtheorem{remark}{Remark}

\newcommand{\F}{\mathbb{F}}
\newcommand{\Z}{\mathbb{Z}}
\newcommand{\dcirc}{d_{\mathrm{circ}}}
\newcommand{\code}[3]{[\![#1,#2,#3]\!]}
\newcommand{\wt}{\operatorname{wt}}
\newcommand{\rank}{\operatorname{rank}}
\newcommand{\tr}{\operatorname{tr}}
\newcommand{\SGA}{SGA}
\newcommand{\LCCSS}{LC-CSS}
\newcommand{\numDomCodes}{158}
\newcommand{\maxBlockShrink}{58\%}

\newcounter{algorithm}

\makeatletter
\def\@author@join@#1#2#3{%
  \def\@author{{#1}{#2{\comma@space}{}\frontmatter@footnote{#3}}}%
}
\def\doauthor#1#2#3{%
  \ignorespaces#1\unskip\@listcomma
  \begingroup
   #3%
  \endgroup#2%
  \space \@listand
}
\makeatother

\begin{document}

\title{Symplectic Group-Algebra Quantum LDPC Codes Beyond the CSS Barrier}

\author{Xinyang Yu}
\altaffiliation{These authors contributed equally.}
\email{yuxy18@fudan.edu.cn}
\affiliation{State Key Laboratory of Surface Physics, Institute of Nanoelectronics and Quantum Computing, and Department of Physics, Fudan University, Shanghai 200433, China}
\affiliation{Shanghai Buchou Quantum Technology Co., Ltd}

\author{Yanyan Chen}
\altaffiliation{These authors contributed equally.}
\email{chenyanyan18@fudan.edu.cn}
\affiliation{State Key Laboratory of Surface Physics, Institute of Nanoelectronics and Quantum Computing, and Department of Physics, Fudan University, Shanghai 200433, China}
\affiliation{Shanghai Buchou Quantum Technology Co., Ltd}

\author{Shuaifan Cao}
\author{Zhihao Zhang}
\author{Siyuan Wang}
\author{Dong Chen}
\affiliation{State Key Laboratory of Surface Physics, Institute of Nanoelectronics and Quantum Computing, and Department of Physics, Fudan University, Shanghai 200433, China}
\affiliation{Shanghai Buchou Quantum Technology Co., Ltd}

\author{Xiangdong Zeng}
\affiliation{Shanghai Buchou Quantum Technology Co., Ltd}

\author{Yueyang Min}
\affiliation{State Key Laboratory of Surface Physics, Institute of Nanoelectronics and Quantum Computing, and Department of Physics, Fudan University, Shanghai 200433, China}
\affiliation{Shanghai Buchou Quantum Technology Co., Ltd}

\author{Shaoyu Yin}
\affiliation{Shanghai Buchou Quantum Technology Co., Ltd}

\author{Xiaopeng Li}
\email{xiaopeng\_li@fudan.edu.cn}
\affiliation{State Key Laboratory of Surface Physics, Institute of Nanoelectronics and Quantum Computing, and Department of Physics, Fudan University, Shanghai 200433, China}
\affiliation{Shanghai Buchou Quantum Technology Co., Ltd}
\affiliation{Shanghai Qizhi Institute, Shanghai, China}

\begin{abstract}
Low-overhead fault-tolerant quantum computation requires codes combining high encoding rate and large distance with low-weight parity checks. While structured high-rate quantum low-density parity-check (qLDPC) codes promise substantial savings, previous studies mainly focus on Calderbank--Shor--Steane (CSS) codes that separate checks into pure $X$ and pure $Z$ operators. Here, we show that omitting $Y$ operators imposes an intrinsic check-overhead barrier. In contrast, balanced $X$, $Y$, and $Z$ checks reduce the checks per qubit by up to $25\%$ at fixed single-qubit syndrome weight, opening a high-rate regime inaccessible to CSS or any two-Pauli check construction. To access this regime, we construct \emph{symplectic group-algebra} (\SGA{}) codes by lifting base matrices over group algebras into commuting mixed-Pauli check matrices. We establish a sharp algebraic separation for these lifts: positive-rate abelian lifts of a fixed base shape are capped at code distance $d = O(1)$, whereas non-abelian lifts achieve constant rate and linear distance $k, d = \Theta(n)$ strictly inside the CSS-inaccessible regime. With symmetry-guided search and our exact binary-symplectic distance certifier (\texttt{PauliVise}), we discover finite-length codes shrinking block lengths by up to $\maxBlockShrink{}$ over CSS baselines (e.g., weight-$6$ $\code{72}{12}{8}$, weight-$10$ $\code{236}{61}{22}$, and weight-$12$ $\code{294}{148}{12}$) at design rates up to $2/3$. Finally, time-reversed bare-ancilla schedules exploit three-Pauli mixing to suppress hook errors, preserving full circuit distance up to $d = 14$. In circuit-level memory simulations decoded by our GPU decoder (\texttt{PauliSieve}), weight-$6$ $\code{240}{40}{12}$ and weight-$8$ $\code{196}{50}{14}$ achieve logical error rates of $2.5\times 10^{-12}$ and $9.1\times 10^{-13}$ at $p = 10^{-3}$. These results establish native non-CSS group-algebra codes as a practical framework for ultra-low-overhead fault-tolerant quantum computing.
\end{abstract}

\maketitle

\section{Introduction}
\label{sec:intro}

High-rate quantum low-density parity-check (qLDPC) codes achieve constant qubit overhead in fault-tolerant quantum computation by encoding many logical qubits into a single sparse block~\cite{Gottesman2014ConstantOverhead,Breuckmann2021QLDPC,Tillich2014HGP,Panteleev2022GoodQLDPC,Leverrier2022Tanner}. Most leading structured qLDPC constructions, however, still rely on the Calderbank--Shor--Steane (CSS) condition $H_X H_Z^T = 0$~\cite{Calderbank1996CSS,Steane1996CSS}, including bivariate-bicycle (BB) and planar codes~\cite{Bravyi2024BB,Steffan2025Tile,Voss2025MB,Liang2025Twisted}, lifted-product and group-algebra codes~\cite{Panteleev2021QCLDP,Lin2024_2BGA,HirasakiLee2026Lifting,Lee2026Spectroscopy,Lee2026GroupValued}, and recent ultra-high-rate pair-partition families~\cite{Kasai2026Quantum,OkadaKasai2026SquareHGP,OkadaKasai2026AffineCoset,OkadaKasai2026Rate23,OkadaKasai2026PP,OkadaKasai2026LowWt}. Since CSS checks never use $Y$, either a single-qubit $X$ or $Z$ error flips at most half of the checks acting on that qubit, imposing extra check overhead for the same level of local error protection~\cite{Gallager1963,Lee2026UltraHighRate}.

Several recent studies have moved beyond standard CSS designs, exploring non-CSS families such as chain-complex embeddings~\cite{YuanBaspin2026NonCSS}, mirror codes~\cite{KhesinLu2026Mirror}, XYZ and Clifford-deformed bicycle codes~\cite{Leroux2025Romanesco,Baldelli2026XYZ,Baldelli2026CyclicXYZ,CruzBenito2026LLM}, and symplectically halved pair-partition codes~\cite{Lee2026UltraHighRate}, alongside compact CSS constructions~\cite{Yang2026GALA,Hong2026ZSZ,Bhardwaj2026Mitten}. Mixing $X$, $Y$, and $Z$ checks on shared qubits sharpens local error detection without increasing qubit degree, yet breaks the $X/Z$ separation underlying standard algebraic code lifts, distance certifiers, and bare-ancilla syndrome-extraction circuits~\cite{Zhang2026ASC,Zhang2026Proxima,Strikis2026LRC,Cheng2026Certifying}. This raises a central question: can non-CSS qLDPC codes achieve lower check overhead while retaining provable distance scaling, exact finite-length verification, and bare-ancilla fault tolerance?

\begin{figure*}[t]
\centering
\includegraphics[width=\textwidth]{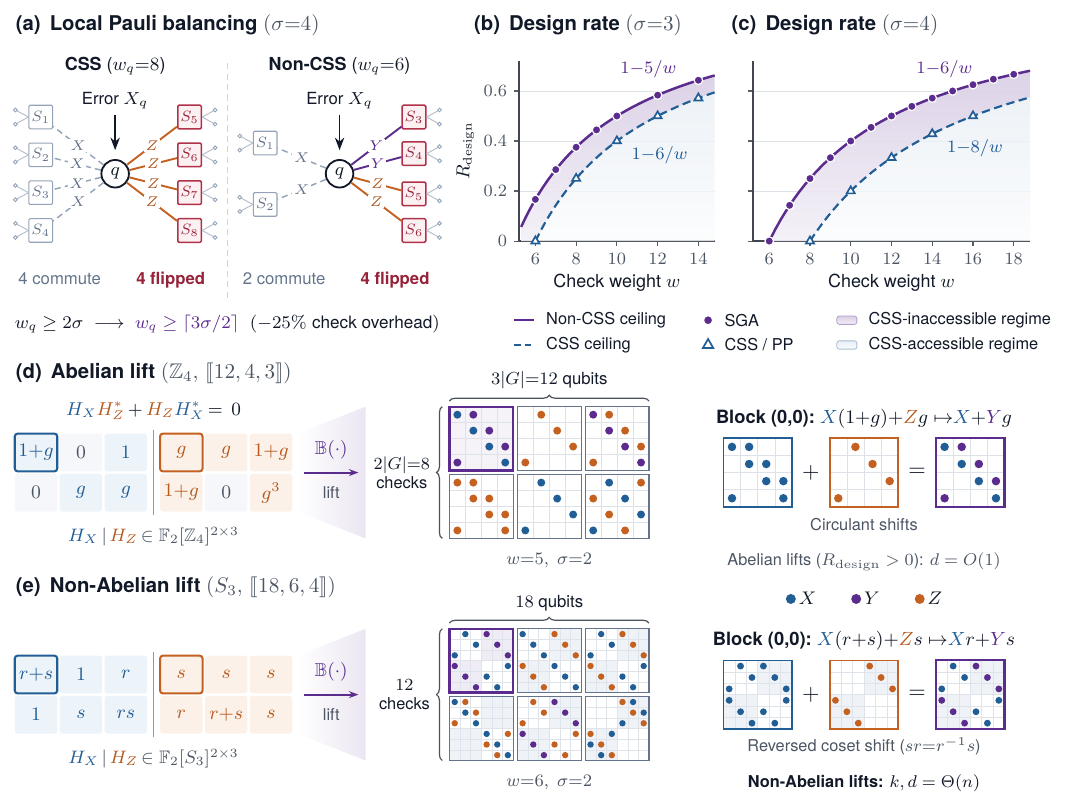}
\caption{\textbf{Breaking the CSS rate ceiling via \SGA{} lifting.} \textbf{(a)}~Guaranteeing minimum single-qubit syndrome weight $\sigma = 4$ for every single-qubit Pauli error forces qubit degree $w_q \ge 8$ on any CSS or two-Pauli qubit versus $w_q \ge 6$ on a balanced non-CSS qubit ($-25\%$ check overhead). \textbf{(b)--(c)}~Exact-distance \SGA{} lifts saturate both the $\sigma = 3$ non-CSS ceiling $1 - 5/w$ at the plotted weights across $w = 6\text{--}14$ and the $\sigma = 4$ ceiling $1 - 6/w$ across $w = 6\text{--}18$ inside the CSS-inaccessible regimes $(1 - 2\sigma/w,\, 1 - \lceil 3\sigma/2\rceil/w]$ (Table~\ref{tab:codes} and Table~\ref{tab:app_frontier_sat}). \textbf{(d)}~Abelian \SGA{} lifting over $\Z_4$ ($\code{12}{4}{3}$, Example~\ref{ex:z5_20}) maps a commuting pair $H_X, H_Z \in \F_2[\Z_4]^{2\times 3}$ entrywise into circulant $4\times 4$ Pauli blocks, illustrated by block~$(0,0)$ where $X(1+g)+Zg \mapsto X+Yg$. \textbf{(e)}~Non-abelian \SGA{} lifting over $S_3 = \langle r, s \mid r^3 = s^2 = 1,\, sr = r^2 s\rangle$ ($\code{18}{6}{4}$, Example~\ref{ex:s3_18}), where $sr = r^{-1}s$ reverses off-diagonal coset shifts (shaded $3\times 3$ blocks). This breaks the commutative structure that caps positive-rate abelian lifts at $d = O(1)$, unlocking linear dimension and distance $k, d = \Theta(n)$ strictly inside the CSS-inaccessible regime (Theorem~\ref{thm:dichotomy}).}
\label{fig:rate_advantage}
\end{figure*}

We answer this question in the affirmative. Our unified framework for non-CSS qLDPC codes integrates algebraic code construction, exact distance certification, and fault-tolerant syndrome extraction. Balancing $\{X,Y,Z\}$ check incidences on each qubit reduces the minimum qubit degree required for a given single-qubit syndrome weight by up to $25\%$ relative to any CSS or two-Pauli code [Fig.~\figref{fig:rate_advantage}{a}], opening a high-rate regime strictly above the CSS design-rate ceiling [Fig.~\figref{fig:rate_advantage}{b--c}]. To construct codes directly in this regime, we lift compact base matrices over finite group algebras into commuting mixed-Pauli blocks, forming \emph{symplectic group-algebra} (\SGA{}) codes [Fig.~\figref{fig:rate_advantage}{d--e}]. Whereas positive-rate abelian lifts of a fixed base shape saturate at constant distance $d = O(1)$, non-abelian lifts achieve linear dimension and distance, $k, d = \Theta(n)$, strictly above the CSS rate ceiling.

\begin{figure*}[t]
\centering
\includegraphics[width=\textwidth]{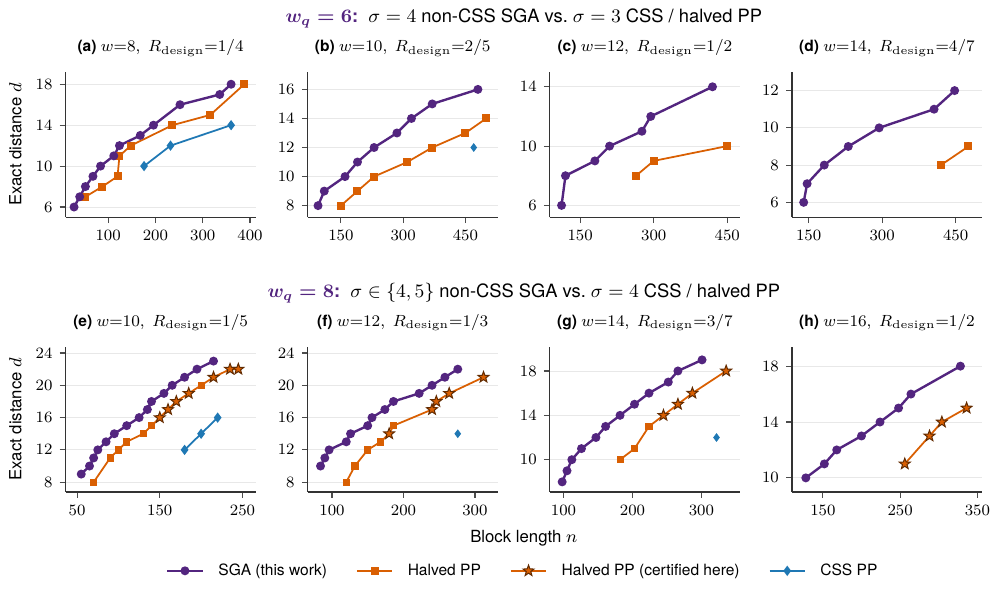}
\caption{\textbf{Distance scaling $d(n)$ at matched $(w, R_{\mathrm{design}}, w_q)$.} \textbf{(a)--(d)} ($w_q=6$): $\sigma=4$ \SGA{} versus CSS and halved pair-partition (PP) baselines matched at maximum qubit degree $w_q=6$ ($\sigma=3$)~\cite{Lee2026UltraHighRate}. \textbf{(e)--(h)} ($w_q=8$): $\sigma\in\{4,5\}$ \SGA{} ($\sigma=4$ in (e),(g); $\sigma=5$ in (f),(h)) versus CSS and halved PP baselines matched at maximum qubit degree $w_q=8$ ($\sigma=4$). Circles, diamonds, and squares denote proved exact Pauli distances; stars mark previously open halved PP upper bounds~\cite{Lee2026UltraHighRate} newly certified exact by \texttt{PauliVise} (completing exact distance certification of every plotted halved PP benchmark).}
\label{fig:matched_slices}
\end{figure*}

\begin{figure*}[t]
\centering
\includegraphics[width=\textwidth]{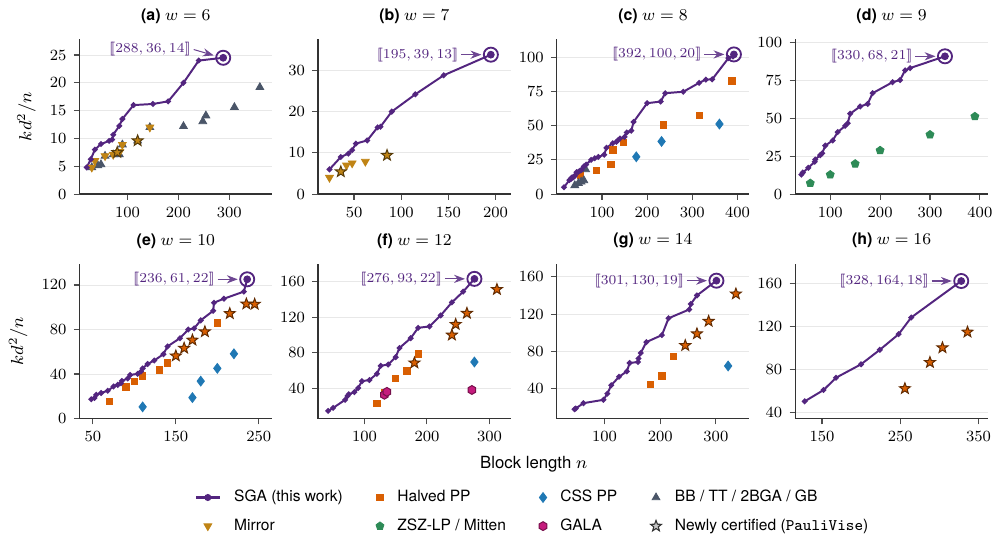}
\caption{\textbf{Encoding-efficiency frontier $kd^2/n$ across check weights $w$.} \textbf{(a)--(h)}~Compare \SGA{} Pareto frontiers over the plotted finite block-length window ($n \le 400$) against BB/Twisted Toric/2BGA/GB~\cite{Bravyi2024BB,Liang2025Twisted,Lin2024_2BGA,Panteleev2021QCLDP}, Mirror ($w\in\{6,7\}$)~\cite{KhesinLu2026Mirror}, ZSZ-LP/Mitten ($w=9$)~\cite{Hong2026ZSZ,Bhardwaj2026Mitten}, GALA ($w=12$)~\cite{Yang2026GALA}, and CSS/halved PP~\cite{Lee2026UltraHighRate} baselines. Filled symbols denote proved exact Pauli distances, stars colored by parent family mark prior upper bounds newly certified exact by \texttt{PauliVise} (completing exact certification of all plotted baselines), and ringed dots with arrows identify each panel's peak \SGA{} code.}
\label{fig:frontier}
\end{figure*}

At practical block lengths, verifying these gains requires exact distances rather than heuristic upper bounds, which can miss low-weight mixed-Pauli logical operators. Across finite block lengths (Figs.~\ref{fig:matched_slices}--\ref{fig:frontier}), our \SGA{} lifts span two complementary regimes: high-rate balanced codes that substantially reduce block lengths relative to matched CSS and halved pair-partition baselines, and compact weight-$6$ lifts that surpass BB codes at the same check weight and length. Every featured code carries an exact distance certified by our binary-symplectic solver \texttt{PauliVise} [Fig.~\figref{fig:paulivise_sieve}{a}] and is proved inequivalent to any CSS code under local Clifford operations.

Finally, we turn these static advantages into fault-tolerant quantum memories using a single bare ancilla per check. 
Although mixed-Pauli overlaps obstruct standard group-equivariant schedules, the same Pauli mixing can be exploited to suppress hook errors. Using symmetry-adapted, time-reversed schedules, we preserve the full code distance without flag qubits.
To benchmark these memories deep below threshold, we build an all-GPU three-stage decoder for unified non-CSS detector error models, \texttt{PauliSieve} [Fig.~\figref{fig:paulivise_sieve}{b}]. In circuit-level simulations (Fig.~\ref{fig:ler_benchmark}), \SGA{} memories suppress logical error rates by over two orders of magnitude below Gross at more than threefold lower qubit overhead, and surpass Gross at eightfold lower overhead above rate $1/2$.

The remainder of this paper is organized as follows. Section~\ref{sec:noncss_regime} derives the non-CSS design-rate and check-overhead advantage. Section~\ref{sec:sga_framework} introduces the \SGA{} framework and analyzes its asymptotic distance scaling. Section~\ref{sec:frontier} presents exact symplectic certification alongside our two finite-length code frontiers. Section~\ref{sec:sec} describes bare-ancilla scheduling and reports circuit-level memory benchmarks, and Section~\ref{sec:discussion} discusses hardware implementation and outlook.

\section{Beyond the CSS Rate Ceiling}
\label{sec:noncss_regime}
\label{sec:rate_adv}

To pinpoint the origin of the CSS check-overhead barrier, we first examine how many parity checks detect a single-qubit error. In classical and CSS qLDPC codes, this local error sensitivity is governed by the per-basis column weight $d_v$, the number of $X$- or $Z$-checks incident on each qubit, which equals the number of checks anticommuting with a single-qubit $Z$ or $X$ error. Gallager's regular-ensemble analysis~\cite{Gallager1963} shows that raising $d_v$ above~$2$ produces a strictly positive linear-distance exponent, and finite-length CSS design studies confirm column weight as the primary lever for compressing block length at fixed distance. For instance, lifting $d_v$ from $3$ to $4$ at $R_{\mathrm{design}} = 1/2$ shrinks the block length needed for $d = 18$ by $3.2\times$, at the price of raising check weight from $w = 12$ to $w = 16$~\cite{Lee2026UltraHighRate}. Larger single-qubit syndrome weight likewise strengthens weight-$1$ confinement against measurement errors~\cite{Quintavalle2021SingleShot} and boosts belief-propagation message diversity~\cite{Kuo2020RefinedBP}.

Extending this local criterion beyond CSS codes requires a measure that does not rely on separating $X$ and $Z$ checks. Consider a general stabilizer check matrix $H = (H_X\,|\,H_Z) \in \F_2^{m\times 2n}$ of maximum check weight $w$ and design rate $R_{\mathrm{design}} := 1 - m/n$ (actual rate $R = k/n = R_{\mathrm{design}} + \Delta k/n$ with $\Delta k = m - \rank_{\F_2}(H)$~\cite{Lee2026UltraHighRate}). Because its checks mix $X$, $Y$, and $Z$ operators on shared qubits, the per-basis column weight $d_v$ is no longer well defined. Letting $|s(E)|$ denote the syndrome weight of a Pauli operator $E$ (the number of checks in $H$ that anticommute with $E$), we compare CSS and non-CSS check matrices on an equal footing through a basis-independent analogue of $d_v$:

\begin{definition}[Minimum single-qubit syndrome weight]
\label{def:sigma}
The \emph{minimum single-qubit syndrome weight} of a stabilizer
check matrix $H \in \F_2^{m\times 2n}$ is defined as
\begin{equation}
  \sigma(H) :=
  \min_{\substack{q \in \{1,\dots,n\} \\
                  P \in \{X,Y,Z\}}}
  |s(P_q)|.
  \label{eq:sigma_def}
\end{equation}
\end{definition}

Like the check weight $w$ and qubit degree $w_q$, $\sigma := \sigma(H)$
depends on the choice of check matrix $H$, even for a fixed
code subspace. For CSS codes, $\sigma$ reduces to the minimum
column weight across the two check matrices $H_X$ and $H_Z$.
In particular, when both matrices have uniform column weight
$d_v$, we recover $\sigma = d_v$. Thus, $\sigma$ extends the
familiar column-weight parameter of classical and CSS LDPC
codes to general stabilizer codes%
~\cite{Gallager1963,MacKay2004SparseGraph,Lee2026UltraHighRate}.

\begin{table}[t]
\centering
\caption{Representative exact-distance \SGA{} codes spanning $6 \le w \le 18$ (non-abelian groups in \textcolor{qteal}{teal}). All carry exact \texttt{PauliVise} distances, same-weight non-halvability (Proposition~\ref{thm:nonhalvable}), and certified non-local-Clifford CSS (\LCCSS{}) status (Proposition~\ref{prop:nonlccss}); $^\dagger$ marks CSS-inaccessible codes ($R_{\mathrm{design}} > 1 - 2\sigma/w$). Baseline comparisons appear in Appendix~\ref{app:catalog}.}
\label{tab:codes}
\scriptsize
\setlength{\tabcolsep}{2.6pt}
\renewcommand{\arraystretch}{1.06}
\begin{tabular}{@{}llcccc@{}}
\toprule
\textbf{Code $\code{n}{k}{d}$} & \textbf{Group $G$} & $w$ & $\sigma$ & $R_{\mathrm{design}}$ & $kd^2/n$ \\
\midrule
\multicolumn{6}{@{}l@{}}{\textit{Hardware-minimal lifts} \textup{(}$6 \le w \le 7$\textup{)}} \\
$\code{72}{12}{8}$           & \textcolor{qteal}{$A_4{\times}\Z_2$}                & $6$  & $2$ & $0$   & $10.67$ \\
$\code{300}{60}{11}$         & \textcolor{qteal}{$\Z_5{\times}(\Z_3{\rtimes}\Z_4)$}& $6$  & $2$ & $1/5$ & $24.20$ \\
$\code{312}{8}{24}$          & \textcolor{qteal}{$A_4{\times}\Z_{13}$}             & $6$  & $3$ & $0$   & $14.77$ \\
$\code{195}{39}{13}^\dagger$ & $\Z_{39}$                                           & $7$  & $3$ & $1/5$ & $33.80$ \\
\midrule
\multicolumn{6}{@{}l@{}}{\textit{Balanced intermediate-weight lifts \textup{(}$8 \le w \le 16$\textup{)}}} \\
$\code{84}{22}{10}^\dagger$  & $\Z_{21}$                                           & $8$  & $4$ & $1/4$ & $26.19$ \\
$\code{360}{91}{18}^\dagger$ & $\Z_{30}$                                           & $8$  & $4$ & $1/4$ & $81.90$ \\
$\code{390}{81}{22}^\dagger$ & \textcolor{qteal}{$\Z_{13}{\times}S_3$}        & $8$  & $4$ & $1/5$ & $100.52$ \\
$\code{114}{38}{10}$         & \textcolor{qteal}{$D_{19}$}                         & $9$  & $3$ & $1/3$ & $33.33$ \\
$\code{330}{68}{21}^\dagger$ & $\Z_{66}$                                           & $9$  & $4$ & $1/5$ & $90.87$ \\
$\code{236}{61}{22}^\dagger$ & $\Z_{59}$                                           & $10$ & $4$ & $1/4$ & $125.10$ \\
$\code{276}{93}{22}^\dagger$ & $\Z_{46}$                                           & $12$ & $5$ & $1/3$ & $163.09$ \\
$\code{301}{130}{19}$        & $\Z_{43}$                                           & $14$ & $4$ & $3/7$ & $155.91$ \\
$\code{328}{164}{18}^\dagger$& $\Z_{41}$                               & $16$ & $5$ & $1/2$ & $162.00$ \\
\midrule
\multicolumn{6}{@{}l@{}}{\textit{High-rate CSS-inaccessible ceiling} \textup{(}$\sigma{=}4,\, R_{\mathrm{design}}{\ge}1/2$\textup{)}} \\
$\code{294}{148}{12}^\dagger$& $\Z_{49}$                                           & $12$ & $4$ & $1/2$ & $72.49$ \\
$\code{294}{169}{10}^\dagger$& $\Z_{42}$                                           & $14$ & $4$ & $4/7$ & $57.48$ \\
$\code{450}{271}{10}^\dagger$& $\Z_{30}$                                           & $15$ & $4$ & $3/5$ & $60.22$ \\
$\code{414}{277}{8}^\dagger$ & $\Z_{23}$                                           & $18$ & $4$ & $2/3$ & $42.82$ \\
\bottomrule
\end{tabular}
\end{table}

Maximizing $\sigma$ per incident check exposes an immediate advantage of three-Pauli mixing [Fig.~\figref{fig:rate_advantage}{a}]. Guaranteeing $\sigma = 4$ requires degree $w_q = 8$ on a CSS qubit ($4X,4Z$), whereas balanced three-Pauli incidence ($2X,2Y,2Z$) achieves $\sigma = 4$ with only $w_q = 6$ checks per qubit. This cuts single-qubit check overhead by $25\%$. Theorem~\ref{thm:rate_adv} formalizes this bound across arbitrary check weights:

\begin{theorem}[Non-CSS design-rate bound]
\label{thm:rate_adv}
Let $H \in \F_2^{m \times 2n}$ be a stabilizer check matrix of maximum check weight $w$, qubit degrees $w_q$, and minimum single-qubit syndrome weight $\sigma$.
\begin{enumerate}[leftmargin=1.4em,itemsep=1pt]
  \item If each qubit supports at most two Pauli types across $H$ \textup{(}including CSS and two-Pauli halved matrices such as Ref.~\cite{Lee2026UltraHighRate}\textup{)}, then $w_q \ge 2\sigma$ and
  \begin{equation}
    R_{\mathrm{design}} \le 1 - \frac{2\sigma}{w}.
    \label{eq:rate_css}
  \end{equation}
  \item For general non-CSS check matrices, $w_q \ge \lceil 3\sigma/2 \rceil$ and
  \begin{equation}
    R_{\mathrm{design}} \le 1 - \frac{\lceil 3\sigma/2 \rceil}{w}.
    \label{eq:rate_noncss}
  \end{equation}
Equality holds if and only if every check has weight $w$ and, up to a local permutation of $\{X,Y,Z\}$ at each qubit $q$, the incident check counts satisfy
\[
  (w_{q,X},w_{q,Y},w_{q,Z}) =
  \begin{cases}
    (t,t,t), & \sigma = 2t,\\
    (t,t+1,t+1), & \sigma = 2t+1.
  \end{cases}
\]
\end{enumerate}
\end{theorem}

\begin{proof}
For each qubit $q$ and $P \in \{X,Y,Z\}$, let $w_{q,P}$ count the checks acting as $P$ on $q$, with qubit degree $w_q := w_{q,X} + w_{q,Y} + w_{q,Z}$. Because $P_q$ commutes with checks acting as $P$ on $q$ and anticommutes with the other two types, $|s(P_q)| = w_q - w_{q,P}$, so Definition~\ref{def:sigma} yields $\sigma \le w_q - \max_P w_{q,P}$. Counting check--qubit incidences gives $n \min_q w_q \le m w$, hence $R_{\mathrm{design}} \le 1 - \min_q w_q / w$. When qubit $q$ touches at most two Pauli types, $\max_P w_{q,P} \ge \lceil w_q/2 \rceil$, forcing $\sigma \le \lfloor w_q/2 \rfloor$ and $w_q \ge 2\sigma$. Across all three Pauli types, $\max_P w_{q,P} \ge \lceil w_q/3 \rceil$, permitting $\sigma \le \lfloor 2w_q/3 \rfloor$ and thus $w_q \ge \lceil 3\sigma/2 \rceil$.
\end{proof}

Theorem~\ref{thm:rate_adv} breaks the CSS trade-off between single-qubit syndrome weight and qubit overhead. At fixed $w$ and $\sigma > 0$, balanced three-Pauli checks reduce the minimum check overhead $1 - R_{\mathrm{design}}$ by $25\%$ for even $\sigma$. For odd $\sigma = 2t+1$, the reduction is $t/(4t+2)$, which approaches $25\%$ as $\sigma$ grows. With one bare ancilla per parity check ($m_{\mathrm{anc}} = m$), the total qubit overhead per logical qubit obeys
\begin{equation}
  \frac{N_{\mathrm{tot}}}{k} = \frac{n + m}{k} = \frac{1}{R} + \frac{1 - R_{\mathrm{design}}}{R} = \frac{2 - R_{\mathrm{design}}}{R},
  \label{eq:footprint}
\end{equation}
\noeqref{eq:sigma_def,eq:rate_css,eq:rate_noncss,eq:footprint}
separating the data-qubit overhead $1/R$ from the ancilla-qubit overhead $(1 - R_{\mathrm{design}})/R$: raising $R_{\mathrm{design}}$ directly lowers ancilla-qubit overhead, and lifting both $R_{\mathrm{design}}$ and $R$ trims data and ancilla qubits simultaneously. For example, reaching $R_{\mathrm{design}} = 1/2$ at $\sigma = 4$ requires $w \ge 16$ in any two-Pauli check matrix versus $w \ge 12$ with balanced three-Pauli checks. Relative to $\sigma = 3$ high-rate CSS codes~\cite{Kasai2026Quantum,OkadaKasai2026Rate23}, balanced checks either lower the check weight or lift $\sigma$ to $4$ at matched weight. The \SGA{} constructions introduced below saturate both non-CSS ceilings across Fig.~\figref{fig:rate_advantage}{b--c} (Table~\ref{tab:codes} and Appendix~\ref{app:catalog}).

We seek to realize these resource savings in codes whose
non-CSS structure is intrinsic to the code itself.
The presence of all three Pauli operators in a check matrix
alone does not establish this property, since even a CSS
code admits mixed-Pauli generating sets.
In Appendix~\ref{app:noncss_ineq}, we develop criteria certifying genuine non-CSS structure (inequivalence to any local-Clifford CSS, or \LCCSS{}, code).
The central challenge is thus to construct structured non-CSS codes that control local $\{X,Y,Z\}$ multiplicities while maintaining low check weight and pairwise commutativity.

\section{Symplectic Group-Algebra Framework}
\label{sec:sga_framework}

We address this challenge through a symplectic group-algebra lifting framework. A pair of small matrices over a finite group algebra encodes the full set of mixed-Pauli checks [Fig.~\figref{fig:rate_advantage}{d--e}]. Their rows determine the check weights, and their columns determine how often $X$, $Y$, and $Z$ act on each qubit. All lifted checks commute if and only if the two matrices satisfy a single algebraic identity. Even at fixed check weight and design rate, the choice of group can change how the code distance scales with block length.

\subsection{Group-Algebra Lifting}
\label{sec:sga_def}

Constructing low-weight three-Pauli codes natively forfeits the CSS orthogonality shortcut $H_X H_Z^T = 0$, calling for an algebraic lift in which coupled $\{X,Y,Z\}$ generators commute directly. Identify each $n$-qubit Pauli operator $\bigotimes_{q=0}^{n-1} X^{a_q} Z^{b_q}$ with a binary symplectic vector $(a\,|\,b) \in \F_2^{2n}$~\cite{Calderbank1998GF4}, where $(a_q,b_q) = (0,0),(1,0),(0,1),(1,1)$ represent $I,X,Z,Y$. Two rows $u=(a\,|\,b)$ and $u'=(a'\,|\,b')$ commute if and only if
\begin{equation}
  \langle u, u' \rangle_{\mathrm{sp}} = a\cdot (b')^T + b\cdot (a')^T \equiv 0 \pmod{2},
  \label{eq:spip}
\end{equation}
so a check matrix $H$ is self-commuting if and only if $H\Omega H^T = 0$ with symplectic form $\Omega = \begin{pmatrix}0&I_n\\ I_n&0\end{pmatrix}$. Let $G$ be a finite group of order $|G|$, equipped with the antipode $u^* := \sum_{g\in G} u_g g^{-1}$ over $\F_2[G]$. Extending the right-regular permutation representation $[\mathbb{B}(g)]_{h,k} = \delta_{k,hg}$ blockwise~\cite{Panteleev2021QCLDP,Lin2024_2BGA,HirasakiLee2026Lifting,Lee2026GroupValued} defines an injective matrix homomorphism obeying $\mathbb{B}(UV) = \mathbb{B}(U)\mathbb{B}(V)$ and $\mathbb{B}(U)^T = \mathbb{B}(U^*)$, yielding left-$G$-equivariant \SGA{} check matrices since left multiplication commutes with $\mathbb{B}$.

\begin{definition}[Symplectic group-algebra (\SGA) code]
\label{def:sga}
Given $J \times L$ base matrices $H_X, H_Z \in \F_2[G]^{J\times L}$ with entries $a_{i,\ell} := (H_X)_{i,\ell}$ and $b_{i,\ell} := (H_Z)_{i,\ell}$, the associated \emph{symplectic group-algebra} (\SGA) check matrix is
\begin{equation}
  H = \big(\mathbb{B}(H_X) \;\big|\; \mathbb{B}(H_Z)\big) \in \F_2^{J|G| \times 2L|G|},
  \label{eq:srawlift}
\end{equation}
acting on $n = L|G|$ qubits with $m = J|G|$ checks, design rate $R_{\mathrm{design}} = 1 - J/L$, row weights $w_i = \sum_{\ell=0}^{L-1}|\operatorname{supp}(a_{i,\ell})\cup\operatorname{supp}(b_{i,\ell})|$, and dimension $k = n - \rank_{\F_2}(H)$ whenever $H\Omega H^T = 0$. We write $Xg=(g,0)$, $Zg=(0,g)$, and $Yg=(g,g)$ for Pauli monomials in $(a_{i,\ell},b_{i,\ell})$.
\end{definition}

\begin{proposition}[\SGA{} commutation criterion]
\label{thm:zerodefect}
Let $D_{i,\ell} := a_{i,\ell} b_{i,\ell}^* + b_{i,\ell} a_{i,\ell}^* \in \F_2[G]$. The check matrix~\eqref{eq:srawlift} satisfies $H\Omega H^T = 0$ if and only if $H_X H_Z^* + H_Z H_X^* = 0$ in $\F_2[G]^{J\times J}$, explicitly
\begin{align}
  \sum_{\ell=0}^{L-1} D_{i,\ell} &= 0 \;\; (0\le i < J), \label{eq:selfdefect}\\
  \sum_{\ell=0}^{L-1} \big(a_{i,\ell} b_{i',\ell}^* + b_{i,\ell} a_{i',\ell}^*\big) &= 0 \;\; (0\le i < i' < J). \label{eq:crosscomm}
\end{align}
\end{proposition}

\begin{proof}
Since $\mathbb{B}$ is injective, $\mathbb{B}(H_X)\mathbb{B}(H_Z)^T + \mathbb{B}(H_Z)\mathbb{B}(H_X)^T = 0$ holds if and only if $H_X H_Z^*+H_Z H_X^*=0$. Since $(H_X H_Z^*+H_Z H_X^*)_{i',i} = ((H_X H_Z^*+H_Z H_X^*)_{i,i'})^*$, these matrix entries yield Eqs.~\eqref{eq:selfdefect}--\eqref{eq:crosscomm}.
\end{proof}

Whereas every CSS row trivially satisfies $D_{i,\ell} = 0$ block by block, mixed-Pauli rows can carry nonzero self-commutation terms $D_{i,\ell} \ne 0$ that cancel across columns in Eq.~\eqref{eq:selfdefect}. Moreover, because $D_{i,\ell}$ vanishes identically on order-$2$ elements ($g^2 = 1_G$) and pairs each remaining element with its inverse, groups rich in order-$2$ elements impose far fewer commutation constraints per row (Appendix~\ref{app:algebra_levers}).

\begin{example}[Explicit $2\times 3$ \SGA{} code $\code{12}{4}{3}$ over $\Z_4$]
\label{ex:z5_20}
Take $G = \Z_4 = \langle g \mid g^4 = 1\rangle$, $J=2$, $L=3$, and base matrices $H_X, H_Z \in \F_2[\Z_4]^{2\times 3}$ (Fig.~\figref{fig:rate_advantage}{d}) with entries $a_{i,\ell}, b_{i,\ell}$:
\begin{equation}
  H_X = \begin{pmatrix}
    1{+}g & 0 & 1 \\
    0 & g & g
  \end{pmatrix}, \qquad
  H_Z = \begin{pmatrix}
    g & g & 1{+}g \\
    1{+}g & 0 & g^3
  \end{pmatrix}.
  \label{eq:ex20}
\end{equation}
Overlapping monomials in $(H_X, H_Z)$ generate $Y$ operators [Fig.~\figref{fig:rate_advantage}{d}]. In row~$0$, columns~$0$ and~$2$ each carry nonzero self-defect $D_{0,0} = D_{0,2} = g + g^3$ while $D_{0,1} = 0$, canceling across Eq.~\eqref{eq:selfdefect} where blockwise CSS commutation fails. Lifting Eq.~\eqref{eq:ex20} yields a full-rank uniform weight-$5$ code $\code{12}{4}{3}$ ($R = R_{\mathrm{design}} = 1/3$). Eight of its $12$ qubits (columns~$0$ and~$2$) support all three Paulis $(1X,1Y,2Z)$, ruling out same-weight symplectic halving (Proposition~\ref{thm:nonhalvable}), and our affine projector test excludes any local-Clifford mapping to a CSS code (Proposition~\ref{prop:nonlccss}).
\end{example}

\begin{example}[Non-abelian $2\times 3$ \SGA{} code $\code{18}{6}{4}$ over $S_3$]
\label{ex:s3_18}
Take $G = S_3 = \langle r, s \mid r^3 = s^2 = 1,\, sr = r^2 s\rangle$ ($|G|=6$), $J=2$, $L=3$, and base matrices $H_X, H_Z \in \F_2[S_3]^{2\times 3}$ (Fig.~\figref{fig:rate_advantage}{e}):
\begin{equation}
  H_X = \begin{pmatrix}
    r{+}s & 1 & r \\
    1 & s & rs
  \end{pmatrix}, \qquad
  H_Z = \begin{pmatrix}
    s & s & s \\
    r & r{+}s & s
  \end{pmatrix}.
  \label{eq:ex_s3}
\end{equation}
Here block~$(0,0)$ yields $X(r{+}s) + Zs \mapsto Xr + Ys$, whose reversed coset shifts arise directly from $sr = r^{-1}s$ [Fig.~\figref{fig:rate_advantage}{e}]. Lifting Eq.~\eqref{eq:ex_s3} yields a uniform weight-$6$ code $\code{18}{6}{4}$ ($w_q = 4$, $\sigma = 2$, $R = R_{\mathrm{design}} = 1/3$) that is likewise non-halvable and non-\LCCSS{}.
\end{example}

\begin{remark}[CSS and halved pair-partition limits]
Making each base row~$i$ purely $X$-type ($b_{i,\ell}=0$ for all~$\ell$) or purely $Z$-type ($a_{i,\ell}=0$ for all~$\ell$) recovers standard CSS group-algebra and pair-partition codes~\cite{Lin2024_2BGA,OkadaKasai2026PP}, while restricting to disjoint single-monomial $X$ and $Z$ shifts recovers two-Pauli halved pair-partition codes~\cite{Lee2026UltraHighRate}. Allowing overlapping multi-term polynomials over $\F_2[G]$ natively generates coupled $\{X,Y,Z\}$ checks without reverting to a CSS structure.
\end{remark}

Fixing the base shape $(J,L)$ sets the design rate $R_{\mathrm{design}} = 1 - J/L$, while holding the check weight $w$ constant preserves sparsity across arbitrarily large finite groups $G$. Whether the code distance grows with $|G|$ or stalls at a constant therefore depends on the structure of $G$.

\subsection{Non-Abelian Distance Scaling}
\label{sec:dichotomy}

At positive design rate ($J < L$), this group dependence produces a sharp asymptotic separation between finite abelian and non-abelian lifts:

\begin{theorem}[Abelian barrier and non-abelian linear scaling \textup{(}informal; formal statement and proof in Appendix~\ref{app:op10_abelian}\textup{)}]
\label{thm:dichotomy}
Consider \SGA{} codes of fixed base shape $(J,L)$ with positive design rate \textup{(}$J < L$\textup{)} and constant check weight $w$:
\begin{enumerate}[leftmargin=1.4em,itemsep=2pt]
  \item \textbf{Constant-distance barrier:} Every lift over a finite abelian group obeys a uniform bound $d = O(1)$ independent of block length $n$.
  \item \textbf{Non-abelian linear scaling:} Over finite non-abelian groups, applying the linear-distance CSS construction of Ref.~\cite{GayJeronimo2026GoodQLTC} yields non-\LCCSS{} \SGA{} families with $k, d = \Theta(n)$ inside the CSS-inaccessible regime $R_{\mathrm{design}} > 1 - 2\sigma/w$.
\end{enumerate}
\end{theorem}

Intuitively, abelian groups grow only polynomially with graph distance, so a finite local neighborhood eventually contains more qubits than incident checks, forcing a constant-weight logical operator. Even presentations commuting over exponentially growing free groups still saturate at $d = O(1)$, so reaching linear distance requires richer group relations. Non-abelian lifts from Ref.~\cite{GayJeronimo2026GoodQLTC} overcome both barriers by combining spectral expansion with a fixed local encoding and Clifford mixing.

\begin{figure*}[t]
\centering
\includegraphics[width=\textwidth]{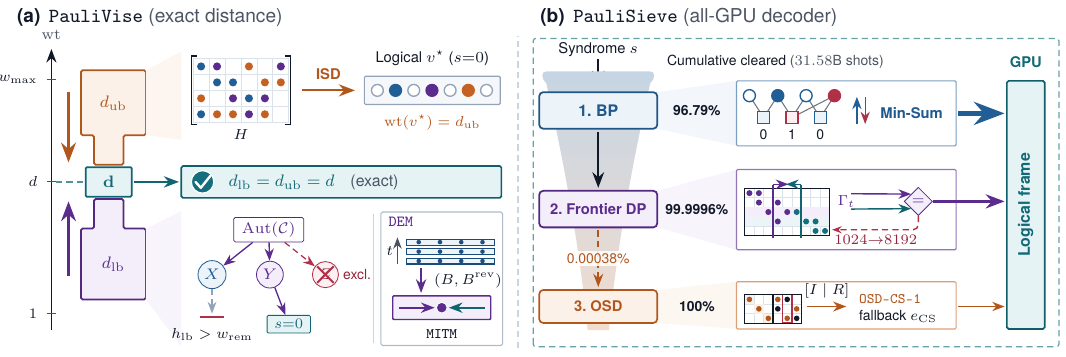}
\caption{\textbf{Exact non-CSS distance certification (\texttt{PauliVise}) and all-GPU decoding (\texttt{PauliSieve}).} \textbf{(a)}~Because mixed-Pauli checks cannot decouple into $X$ and $Z$ sectors, \texttt{PauliVise} clamps exact code and circuit distance ($d_{\mathrm{lb}} = d_{\mathrm{ub}} = d$) directly over coupled $\{X,Y,Z\}$ operators by pairing witness search ($v^\star$) with exact mixed-Pauli branch-and-bound accelerated by code symmetries ($\mathrm{Aut}(\mathcal{C})$), sibling exclusion, lower-bound pruning, and single-round hook reduction (Appendices~\ref{app:pv_search} and~\ref{app:paulivise_dem}--\ref{app:hook_proof}). \textbf{(b)}~\texttt{PauliSieve} decodes unified, undecomposed non-CSS detector error models on a single GPU via a three-stage cascade: fast belief propagation clears the bulk ($96.79\%$), bidirectional Guided Frontier~DP~\cite{LeverrierUrbanke2026Frontier,Leverrier2026GuidedFrontier} raises cumulative clearance to $99.9996\%$, and on-GPU ordered-statistics decoding~\cite{Roffe2020BPOSD} closes the remaining $0.00038\%$ to $100\%$ valid corrections across the $3.16\times 10^{10}$-shot Fig.~\ref{fig:ler_benchmark} dataset (Appendix~\ref{app:sim_protocol}).}
\label{fig:paulivise_sieve}
\end{figure*}

While Theorem~\ref{thm:dichotomy} establishes asymptotic scaling, finding the strongest finite-length codes requires combining these algebraic rules with exact mixed-Pauli distance certification.

\section{Exact-Distance Finite Frontier}
\label{sec:frontier}
\label{sec:search_funnel}
\label{sec:exact_cert}
\label{sec:matched_perf}

Discovering compact codes from the algebraic rules of Secs.~\ref{sec:noncss_regime}--\ref{sec:sga_framework} proceeds in cost-ordered stages. We first select base shapes $(J,L,w)$, balanced Pauli multiplicities, and finite groups rich in involutions, filtering candidates by commutation and short-cycle screening~\cite{Kasai2026Quantum} (Appendix~\ref{app:search_protocol}). Survivors undergo exact $\F_2$ rank calculation and fast randomized information-set decoding (ISD)~\cite{Kasai2026Witnesses,Pryadko2022QDistRnd} to prune low-distance matrices. Finally, our binary-symplectic solver \texttt{PauliVise}~\cite{Cheng2026Certifying} [Fig.~\figref{fig:paulivise_sieve}{a} and Appendix~\ref{app:pv_search}] certifies exact distances ($d_{\mathrm{lb}} = d_{\mathrm{ub}} = d$), and Proposition~\ref{prop:nonlccss} confirms non-\LCCSS{} status~\cite{Wang2026LCCSS}.

Exact mixed-Pauli certification is decisive whenever heuristic upper bounds overlook structured logical operators. Because mixed-Pauli checks couple $X$, $Y$, and $Z$ errors, sector-split CSS solvers do not apply, and randomized ISD can miss low-weight mixed or all-$Y$ logicals. Across published benchmarks~\cite{Liang2025Twisted,Hong2026ZSZ,Lee2026QEDist} (Appendix~\ref{app:pv_bench} and Table~\ref{tab:app_audit_summary}), \texttt{PauliVise} reproduces all prior exact controls, certifies every plotted frontier halved-PP benchmark~\cite{Lee2026UltraHighRate} exact, and exposes strictly smaller true distances on published Mirror codes~\cite{KhesinLu2026Mirror} (such as $\code{93}{5}{\le 21} \to 11$ via an all-$Y$ witness).

Across finite block lengths (Figs.~\ref{fig:matched_slices}--\ref{fig:frontier} and Table~\ref{tab:codes}), our two design levers---three-Pauli balancing and non-abelian lifting---take the lead in complementary weight regimes~\cite{Bravyi2024BB,Liang2025Twisted,KhesinLu2026Mirror,Lin2024_2BGA,Panteleev2021QCLDP,Hong2026ZSZ,Bhardwaj2026Mitten,Yang2026GALA,Lee2026UltraHighRate}. At check weights $w \ge 8$, the $\sigma = 4$ ceiling $1 - 6/w$ is strictly positive, so balanced $\{X,Y,Z\}$ incidence directly drives the advantage: \SGA{} lifts saturate this CSS-inaccessible ceiling and shrink block lengths by up to $\maxBlockShrink{}$ relative to matched CSS baselines at fixed $(w, R_{\mathrm{design}}, w_q)$, exemplified by weight-$10$ $\code{236}{61}{22}$ and weight-$12$ $\code{294}{148}{12}$; with all plotted halved-PP benchmarks certified exact, \SGA{} frontiers surpass every matched baseline curve.

At hardware-minimal weight $w = 6$, by contrast, $1 - 6/w = 0$ leaves no positive-rate room for uniform $(2X,2Y,2Z)$ balance (Appendix~\ref{app:algebra_levers}). Instead, non-abelian lifting takes over to break abelian distance limits at lower rates, yielding compact codes such as $\code{72}{12}{8}$ and $\code{240}{40}{12}$ that overtake BB, twisted-toric, and mirror benchmarks [Fig.~\figref{fig:frontier}{a}]. Across all weights, $\numDomCodes{}$ exact-distance \SGA{} codes strictly dominate published baselines in $(n,k,d,w)$, with representative champions cataloged in Appendix~\ref{app:catalog}. Turning these static qubit savings into fault-tolerant memories requires extracting mixed-Pauli syndromes without flag ancillas or hook-error degradation.

\section{Fault-Tolerant Quantum Memory}
\label{sec:sec}

\subsection{Bare-Ancilla Mixed-Pauli Scheduling}
\label{sec:scheduling}

\begin{figure*}[t]
\centering
\includegraphics[width=\textwidth]{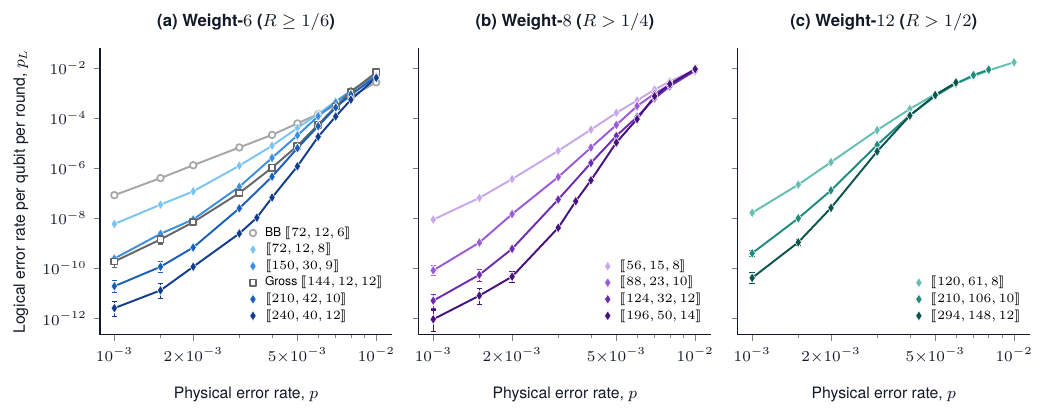}
\caption{\textbf{Circuit-level memory performance under bare-ancilla extraction.} Per-logical-qubit per-round logical error rate $p_L = 1 - (1 - P_{\mathrm{block}})^{1/(kd)}$ (with $d$-round block failure probability $P_{\mathrm{block}}$) over $d$ rounds of noisy alternating $(B,B^{\mathrm{rev}})$ syndrome extraction ($p_{\mathrm{idle}} = 0$), averaged over logical $X$- and $Z$-basis memory experiments decoded with \texttt{PauliSieve} ($p = 10^{-3}$ data in Table~\ref{tab:app_ler_summary}). Solid curves connect directly simulated points, and error bars denote $95\%$ CI where larger than the marker size. \textbf{(a)}~Weight-$6$ non-abelian \SGA{} codes compared against BB and reordered Gross CSS controls. \textbf{(b)}~Weight-$8$ \SGA{} codes at matched six-check qubit degree ($w_q = 6$). \textbf{(c)}~High-rate weight-$12$ \SGA{} codes ($R > 1/2$, $w_q = 6$).}
\label{fig:ler_benchmark}
\end{figure*}

To carry these qubit-overhead savings of \SGA{} codes into fault-tolerant circuits without adding flag qubits, we measure each stabilizer check $S_i$ using a single bare ancilla $a_i$.
For each data qubit $q \in \operatorname{supp}(S_i)$, let $P_{i,q} \in \{X,Y,Z\}$ denote the Pauli factor of $S_i$ acting on $q$. We prepare $a_i$ in $\lvert+\rangle$, apply a controlled-$P_{i,q}$ gate from $a_i$ to each $q$ at time step $t_{i,q}$, and finally measure $a_i$ in the $X$ basis.
On neutral-atom hardware, each controlled-$P_{i,q}$ interaction compiles to a single Rydberg $\mathrm{CZ}$ gate conjugated by local single-qubit Cliffords~\cite{Xu2024NeutralAtom}, keeping the dominant two-qubit gate count at one per check--qubit incidence. Each round therefore requires $m$ ancilla resets and readouts and $N_{2\mathrm{Q}}/k = \bar{w}_q/R$ two-qubit gates per logical qubit (with average qubit degree $\bar{w}_q$ and rate $R = k/n$), translating lower qubit degree and higher rate directly into lower two-qubit gate and ancilla-qubit overhead.

When stabilizer checks are measured in parallel to keep the circuit depth low, gates from different checks interleave on shared data qubits. On any shared qubit $q$ where checks $S_i$ and $S_j$ act with distinct non-identity Paulis ($P_{i,q} \ne P_{j,q}$), swapping the order of their controlled-Pauli gates introduces a spurious $\mathrm{CZ}_{a_i,a_j}$ gate between ancillas $a_i$ and $a_j$. Because all checks commute, this anticommuting overlap $\mathcal{Q}_{ij}$ has even size. Reordering the interleaved gates into sequential check measurements therefore cancels all spurious $\mathrm{CZ}_{a_i,a_j}$ gates for every pair $i \ne j$ if and only if $S_i$ precedes $S_j$ on an even number of qubits in $\mathcal{Q}_{ij}$~\cite{Zhang2026ASC}, equivalently
\begin{equation}
  \prod_{q \in \mathcal{Q}_{ij}} \operatorname{sgn}(t_{j,q} - t_{i,q}) = 1.
  \label{eq:tickparity}
\end{equation}
Each factor in Eq.~\eqref{eq:tickparity} records which check acts first at shared qubit $q$, so an even number of order reversals cancels all induced ancilla-to-ancilla $\mathrm{CZ}$ phases. In CSS codes, measuring all $X$-checks before all $Z$-checks satisfies Eq.~\eqref{eq:tickparity} automatically, since every factor has the same sign over the even-sized overlap $\mathcal{Q}_{ij}$. In mixed $\{X,Y,Z\}$ codes, however, even translates within the same check orbit can act with anticommuting Paulis on shared qubits, so no global two-stage ordering exists and Eq.~\eqref{eq:tickparity} must be satisfied explicitly across the schedule.

To preserve the group symmetry of an \SGA{} lift for compact compilation and parallel control, one naturally seeks a \emph{group-equivariant} schedule~\cite{Nguyen2026Disassembling,Rocha2026LocalASC}. Such a schedule satisfies $t_{\pi(i),\pi(q)} = t_{i,q}$ for every symmetry $\pi$ mapping checks $i \mapsto \pi(i)$ and data qubits $q \mapsto \pi(q)$. In a mixed-Pauli code, however, combining equivariance with Eq.~\eqref{eq:tickparity} can create a direct obstruction:

\begin{proposition}[Involution obstruction for equivariant scheduling]
\label{thm:involution}
Suppose an order-$2$ code symmetry $\pi$ \textup{(}$\pi^2 = 1$\textup{)} swaps two checks $S_i \leftrightarrow S_j$ and acts without fixed points on their anticommuting overlap $\mathcal{Q}_{ij}$. If $|\mathcal{Q}_{ij}| \equiv 2 \pmod{4}$, then no $\pi$-equivariant bare-ancilla schedule exists.
\end{proposition}

\begin{proof}
Because $\pi$ partitions $\mathcal{Q}_{ij}$ into $|\mathcal{Q}_{ij}|/2$ (an odd number of) swapped pairs $\{q, q'\}$, equivariance forces $t_{i,q'} = t_{j,q}$ and $t_{j,q'} = t_{i,q}$, while single-qubit serialization forbids $t_{i,q} = t_{j,q}$. Thus $t_{i,q} < t_{j,q}$ implies $t_{j,q'} < t_{i,q'}$ (and vice versa), so each swapped pair contributes $-1$ to the product in Eq.~\eqref{eq:tickparity}, yielding $(-1)^{|\mathcal{Q}_{ij}|/2} = -1$.
\end{proof}

For example, on the dihedral code $\code{88}{23}{10}$ over $D_{11} = \langle r, s \mid r^{11} = s^2 = 1,\, srs = r^{-1}\rangle$, left multiplication by the reflection $s$ swaps pairs of checks (such as those indexed by $r$ and $sr$) that anticommute on two reflection-exchanged data qubits, so any $s$-equivariant schedule forces product~$-1$ in Eq.~\eqref{eq:tickparity}. In Table~\ref{tab:sec}, this involution obstruction rules out reflection-symmetric schedules on $\code{88}{23}{10}$ and inversion-symmetric schedules on $\code{124}{32}{12}$ and $\code{196}{50}{14}$. We avoid it either by keeping only cyclic translation symmetry or by combining the reflection with a local-Clifford Pauli permutation, which changes the swapped check pairs and restores compact bare-ancilla schedules.

Even when Eq.~\eqref{eq:tickparity} holds, a single mid-cycle ancilla fault can propagate onto data qubits as a multi-qubit \emph{hook error}, lowering the circuit distance $\dcirc$ below $d$~\cite{Chao2018Flag,KhesinLu2026Mirror}. Alternating a base schedule $B$ with its time-reversed counterpart $B^{\mathrm{rev}}$ in a $(B, B^{\mathrm{rev}}, B, \dots)$ sequence~\cite{KishonyFowler2026OffTheHook} breaks multi-round hook chains and ensures that the $N_{\mathrm{rd}}$-round circuit distance equals its single-round value, $\dcirc^{\mathrm{alt}}(N_{\mathrm{rd}}) = \dcirc(1)$~\cite{ShawTerhal2025BBMorphing,ShawTerhal2026Morphing}. Within a single round, balanced $\{X,Y,Z\}$ connectivity also helps suppress hook errors. A pure-$X$ CSS hook commutes with all $X$-checks, so each affected qubit anticommutes with only half of its incident checks. Under balanced three-Pauli connectivity, by contrast, each affected qubit anticommutes with two-thirds of its incident checks, flipping extra detectors rather than propagating silently. We certify $\dcirc$ directly on undecomposed Stim~\cite{Gidney2021Stim} detector error models using \texttt{PauliVise-DEM} [Fig.~\figref{fig:paulivise_sieve}{a} and Appendix~\ref{app:circuit_cert}].

\subsection{Circuit-Level Memory Performance}
\label{sec:circuit_perf}

\begin{table}[tbp]
\centering
\caption{Bare-ancilla alternating $(B,B^{\mathrm{rev}})$ schedules for weight-$6$, weight-$8$, and high-rate $w = 12$ ($R > 1/2$) \SGA{} memories and BB CSS controls~\cite{Bravyi2024BB,Lee2026QEDist} (non-abelian groups in \textcolor{qteal}{teal}). Columns list qubits $(n{+}m)/k$ and two-qubit gates $N_{2\mathrm{Q}}/k$ per logical qubit per round, plus exact $\dcirc$; $^\ast$reordered Gross schedule~\cite{Strikis2026LRC} certified exact here.}
\label{tab:sec}
\scriptsize
\setlength{\tabcolsep}{3.0pt}
\renewcommand{\arraystretch}{1.06}
\begin{tabular}{@{}llccc@{}}
\toprule
\textbf{Code $\code{n}{k}{d}$} & \textbf{$G$} & $(n{+}m)/k$ & $N_{2\mathrm{Q}}/k$ & \textbf{Bare $\dcirc$} \\
\midrule
\multicolumn{5}{@{}l@{}}{\textit{Weight-$6$ \SGA{} lifts} \textup{(}$w{=}6$, $R{\in}[0.167,0.200]$\textup{)}} \\
$\code{72}{12}{8}$    & \textcolor{qteal}{$A_4{\times}\Z_2$}               & $12.00$ & $36.0$  & $8$ \\
$\code{150}{30}{9}$   & \textcolor{qteal}{$\Z_5{\times}S_3$}                & $9.00$  & $24.0$  & $9$ \\
$\code{210}{42}{10}$  & \textcolor{qteal}{$(\Z_7{\rtimes}\Z_3){\times}\Z_2$} & $9.00$  & $24.0$  & $10$ \\
$\code{240}{40}{12}$  & \textcolor{qteal}{$\Z_5{\rtimes}\Z_8$}               & $11.00$ & $30.0$  & $12$ \\
\midrule
\multicolumn{5}{@{}l@{}}{\textit{Weight-$6$ BB CSS controls}} \\
$\code{72}{12}{6}${\tiny\,(BB)}      & $\Z_6{\times}\Z_6$    & $12.00$ & $36.0$ & $6$ \\
$\code{144}{12}{12}${\tiny\,(Gross)} & $\Z_{12}{\times}\Z_6$ & $24.00$ & $72.0$ & $11^\ast$ \\
\midrule
\multicolumn{5}{@{}l@{}}{\textit{Weight-$8$ \SGA{} lifts} \textup{(}$w{=}8$, $\sigma{=}4$\textup{)}} \\
$\code{56}{15}{8}$    & $\Z_{14}$                 & $6.53$ & $22.4$ & $8$ \\
$\code{88}{23}{10}$   & \textcolor{qteal}{$D_{11}$} & $6.70$ & $23.0$ & $10$ \\
$\code{124}{32}{12}$  & $\Z_{31}$                 & $6.78$ & $23.3$ & $12$ \\
$\code{196}{50}{14}$  & $\Z_{49}$                 & $6.86$ & $23.5$ & $14$ \\
\midrule
\multicolumn{5}{@{}l@{}}{\textit{High-rate \SGA{} lifts} \textup{(}$w{=}12$, $R{>}1/2$, $\sigma{=}4$\textup{)}} \\
$\code{120}{61}{8}$   & $\Z_{20}$ & $2.95$ & $11.8$ & $8$ \\
$\code{210}{106}{10}$ & $\Z_{35}$ & $2.97$ & $11.9$ & $10$ \\
$\code{294}{148}{12}$ & $\Z_{49}$ & $2.98$ & $11.9$ & $12$ \\
\bottomrule
\end{tabular}
\end{table}

We benchmark bare-ancilla \SGA{} memories against BB CSS controls~\cite{Bravyi2024BB,Lee2026QEDist} over $N_{\mathrm{rd}} = d$ alternating $(B,B^{\mathrm{rev}})$ rounds under idling-free circuit-level depolarizing noise ($p_{\mathrm{idle}} = 0$)~\cite{Xu2024NeutralAtom,Pecorari2025NeutralAtom,Lee2026UltraHighRate}, taking the reordered Gross schedule ($\dcirc = 11^\ast$)~\cite{Strikis2026LRC} as the high-distance baseline (Table~\ref{tab:sec} and Appendix~\ref{app:circuit_cert}). Without flag qubits, every \SGA{} schedule in Table~\ref{tab:sec} preserves full code distance ($\dcirc = d$, up to $d = 14$ on $\code{196}{50}{14}$), cutting total qubit overhead by two- to eightfold (and two-qubit-gate overhead up to sixfold) relative to Gross.

Figure~\ref{fig:ler_benchmark} shows logical error rates decoded on unified non-CSS detector error models by \texttt{PauliSieve} [Fig.~\figref{fig:paulivise_sieve}{b}, Appendix~\ref{app:sim_protocol}, and Table~\ref{tab:app_ler_summary}]. At matched weight $w = 6$ [Fig.~\figref{fig:ler_benchmark}{a}], our larger non-abelian \SGA{} memories surpass Gross at under half its overhead, reaching $p_L = 2.5\times 10^{-12}$ on $\code{240}{40}{12}$ at $p = 10^{-3}$. At $w = 8$ ($R > 1/4$) [Fig.~\figref{fig:ler_benchmark}{b}], balanced three-Pauli checks match the qubit degree ($w_q = 6$) of weight-$6$ BB codes at higher $\sigma$, pushing suppression to $p_L = 9.1\times 10^{-13}$ on $\code{196}{50}{14}$ (over two orders of magnitude below Gross). Finally, in the high-rate $w = 12$ ($R > 1/2$, $\sigma = 4$) regime [Fig.~\figref{fig:ler_benchmark}{c}], logical error rates drop by over two orders of magnitude with distance, with $\code{294}{148}{12}$ reaching $p_L = 4.1\times 10^{-11}$ at under three total qubits per logical qubit (surpassing Gross at one-eighth the qubit overhead).

\section{Discussion}
\label{sec:discussion}

We have established local Pauli balancing as an algebraic and architectural principle for fault-tolerant quantum memories. Distributing $\{X,Y,Z\}$ check incidences uniformly cuts check overhead by up to $25\%$ at fixed single-qubit syndrome weight without extra ancillas. \SGA{} lifts turn this local gain into linear-distance families, exact finite-length frontiers, and flag-free bare-ancilla memories. While CSS codes remain optimal for unrestricted single-qubit transversal non-Clifford gates~\cite{Kuehnke2026CSSOptimality}, enforcing low check weight opens a sharp non-CSS sparsity advantage for fault-tolerant memory.

Because \SGA{} check matrices inherit group-algebra symmetries rather than unstructured Tanner graphs, they align naturally with reconfigurable neutral-atom processors~\cite{Xu2024NeutralAtom,Pecorari2025NeutralAtom,Lu2026Cornucopia,Zhao2026AtomArrays}. On static arrays paired with mobile optical tweezers, group shifts factor into $O(1)$ parallel row, column, and coset translations instead of $O(\log |G|)$ unstructured routing~\cite{Xu2024NeutralAtom,Zhao2026AtomArrays}. Native Rydberg $\mathrm{CZ}$ gates carry the two-qubit gate operations governed by check weight, while local single-qubit Cliffords add only microsecond-scale rotations beside millisecond-scale atom transport. The same bounded-degree structure also fits multilayer flip-chip superconducting routing and folded-locality space-group embeddings~\cite{XuLiuXu2026SpaceGroup}, making joint lift, interaction-range, and layout co-design a direct hardware target~\cite{Zhao2026AtomArrays,ZhouZhao2026AlgebraicSurgery}.

Translating these memory gains into full hardware deployment points to two immediate engineering directions. First, compiling bare-ancilla schedules jointly with parallel atom transport and syndrome-extraction depth will shorten cycle times and match platform-specific execution budgets across neutral-atom and solid-state architectures. Second, moving cascade decoding from offline backlog throughput to real-time single-window reaction times will enable active feedback at large block sizes.

Beyond quantum memory, universal fault-tolerant computation on \SGA{} codes opens an equally rich architectural direction. The finite-group symmetries of \SGA{} lifts naturally support transversal and fold-transversal logical Clifford operations across qubit orbits. Combining these codes with diagonal-Clifford shears~\cite{Kuehnke2026CSSOptimality} for transversal non-Clifford gates, or with parallel and generalized non-CSS code surgery~\cite{YuanBaspin2026NonCSS,Gu2026QGPU,ZhouZhao2026AlgebraicSurgery} for addressable multi-qubit Pauli measurements and magic-state injection, offers concrete pathways to universality. Identifying compact canonical logical bases for non-CSS lifts~\cite{Lee2026Spectroscopy,Bhardwaj2026Mitten} will be key to keeping the space-time overhead of such logical gadgets low.

Taken together, these hardware, decoding, and logical-gate directions mark a broader shift in quantum LDPC design. Long regarded as an unstructured theoretical alternative to CSS codes, non-CSS stabilizers with structured group symmetries now provide a practical, hardware-aligned foundation for low-overhead fault-tolerant architectures.

\begin{acknowledgments}
We thank Dong-Ling Deng, Ling-Ling Lao, and Boren Gu for helpful discussions. This work is supported by the National Program on Key Basic Research Project of China (Grant No.~2021YFA1400900), the Innovation Program for Quantum Science and Technology of China (Grant No.~2024ZD0300100), and the Shanghai Municipal Science and Technology Major Project (Grant Nos.~26LZ0500100, 25TQ003, 24LZ1400900, and 24DP2600100).
\end{acknowledgments}

\section*{Author contributions}
X.Y.\ and Y.C.\ contributed equally to this work. X.Y., Y.C., S.C., Z.Z., S.W., D.C., X.Z., Y.M., and S.Y.\ developed the algebraic constructions, certification procedures, and scheduling algorithms, and performed the numerical studies. X.L.\ supervised the project. All authors discussed the results and reviewed the manuscript.

\section*{Data availability}
Parity-check matrices, schedules, circuit-level simulation data, and verification scripts are publicly available at \url{https://github.com/BuchouQuantum/sga-qldpc-codes}; source code for \texttt{PauliVise}, \texttt{PauliVise-DEM}, and \texttt{PauliSieve} will be released upon publication.

\section*{AI usage}
AI tools were used to edit the text, assist with proof exploration, and draft parts of the numerical and verification software. All mathematical proofs, code parameters, certificates, and numerical results were independently verified by the authors, who take full responsibility for the paper.

\appendix
\renewcommand{\thesubsection}{\thesection.\arabic{subsection}}
\makeatletter
\renewcommand{\p@subsection}{}
\makeatother
\newcounter{appthm}[section]
\renewcommand{\theappthm}{\thesection.\arabic{appthm}}
\renewcommand{\theHappthm}{\thesection.\arabic{appthm}}
\theoremstyle{plain}
\newtheorem{apptheorem}[appthm]{Theorem}
\newtheorem{appproposition}[appthm]{Proposition}
\newtheorem{applemma}[appthm]{Lemma}
\newtheorem{appcorollary}[appthm]{Corollary}
\theoremstyle{definition}
\newtheorem{appdefinition}[appthm]{Definition}
\newtheorem{appexample}[appthm]{Example}
\newtheorem{appremark}[appthm]{Remark}

\section*{Appendix overview}
These appendices provide self-contained proofs, solver algorithms, circuit verification protocols, and curated code tables supporting the main text. Appendix~\ref{app:algebra} develops non-CSS inequivalence criteria, redundancy rate ceilings, and finite-group degree rules. Appendix~\ref{app:asymptotic} gives the formal proof of Theorem~\ref{thm:dichotomy}. Appendix~\ref{app:paulivise} details the finite-length search pipeline, \texttt{PauliVise}, and baseline audits. Appendix~\ref{app:circuit_cert} describes \texttt{PauliVise-DEM}, single-round hook elimination, and the memory simulation protocol, while Appendix~\ref{app:catalog} curates strictly dominating and frontier-highlight \SGA{} codes (Table~\ref{tab:app_notation} summarizes recurring notation).

\begin{table}[tbp]
\centering
\caption{Summary of recurring notation used across the main text and appendices.}
\label{tab:app_notation}
\footnotesize
\setlength{\tabcolsep}{3.5pt}
\renewcommand{\arraystretch}{1.16}
\begin{tabular}{@{}ll@{}}
\toprule
\textbf{Symbol} & \textbf{Definition} \\
\midrule
$H \in \F_2^{m\times 2n}$ & Binary-symplectic check matrix \\
$\mathcal{S},\, r_{\mathcal{S}}$ & Stabilizer space $\mathrm{rowspan}(H)$; rank $n{-}k$ \\
$\Omega$ & Standard symplectic form on $\F_2^{2n}$ \\
$\ker_{\mathrm{sp}}(H)$ & Symplectic kernel $\{v : H\Omega v^T = 0\}$ \\
$(J, L, w)$ & Base shape ($m{=}J|G|$, $n{=}L|G|$); weight \\
$R_{\mathrm{design}},\, R$ & Design rate $1{-}m/n$; actual rate $k/n$ \\
$\sigma(H)$ & Min.\ single-qubit syndrome wt.\ (Def.~\ref{def:sigma}) \\
$\mathbb{B}(\cdot),\, u^*$ & Group-algebra lift; antipode $\sum_g u_g g^{-1}$ \\
$D_{i,\ell}$ & Block defect $a_{i,\ell}b_{i,\ell}^*+b_{i,\ell}a_{i,\ell}^*$ \\
$G[2]$ & Order-$\le 2$ subset $\{g \in G : g^2 = 1_G\}$ \\
$w_q,\, \dcirc$ & Qubit degree; circuit distance \\
$d_{\mathrm{lb}},\, d_{\mathrm{ub}}$ & Lower and upper distance bounds \\
$\mu_{\mathcal{S}},\, s_W$ & Restricted and wt.-$W$ syndrome sensitivity \\
$\mathcal{Q}_{ij}$ & Anticommuting overlap of $S_i, S_j$ \\
$E_e,\, h(e),\, w_{\mathrm{eff}}$ & Fault error; detector flip; reduced wt. \\
$\mathcal{F}_0,\, \mathcal{F}_{\ge 1}$ & Readout vs.\ data and hook faults \\
$(\Delta n,\Delta k,\Delta d,\Delta w)$ & Gain vs.\ published baseline $(n_0,k_0,d_0,w_0)$ \\
\bottomrule
\end{tabular}
\end{table}

\section{Algebraic Foundations of Non-CSS Lifts}
\label{app:algebra}

This appendix develops three algebraic foundations used across the main text. Subsection~\ref{app:noncss_ineq} establishes check-level non-halvability, the code-level non-\LCCSS{} projector test, and local-unitary invariance of syndrome sensitivity. Subsection~\ref{app:actual_rate} proves the two-axis actual-rate ceiling under arbitrary check redundancy, and Subsection~\ref{app:algebra_levers} formalizes the finite-group involution and weight-$6$ degree rules.

\subsection{Local-Clifford and Local-Unitary Inequivalence Criteria}
\label{app:noncss_ineq}

Throughout this subsection, $H \in \F_2^{m\times 2n}$ denotes a commuting Pauli check matrix of maximum check weight $w$, row weights $\{w_i\}_{i=1}^m$ with mean $\bar{w} := \frac{1}{m}\sum_{i=1}^m w_i$, stabilizer subspace $\mathcal{S} = \mathrm{rowspan}(H) \subset \F_2^{2n}$ of rank $r_{\mathcal{S}} := \dim_{\F_2}\mathcal{S} = n - k$, and single-qubit Pauli multiplicities $(w_{q,X}, w_{q,Y}, w_{q,Z})$ at qubit $q \in \{1,\dots,n\}$ ($w_q = w_{q,X}+w_{q,Y}+w_{q,Z}$). Recall from Ref.~\cite{Lee2026UltraHighRate} that symplectic halving folds a $2n$-qubit CSS parent check matrix $((A\,|\,B),(B\,|\,A))$ of row weights $\{w_i^{\mathrm{CSS}}\}_{i=1}^m$ and mean weight $\bar{w}^{\mathrm{CSS}} := \frac{1}{m}\sum_{i=1}^m w_i^{\mathrm{CSS}}$ onto $n$ qubits by identifying $(1,0)\mapsto X$, $(0,1)\mapsto Z$, and $(1,1)\mapsto Y$. We first bound the check-weight inflation required for any halved CSS parent to reproduce $H$ up to single-qubit Clifford permutations $\pi \in S_3^n$.

\begin{appproposition}[Check-weight inflation under symplectic halving]
\label{thm:nonhalvable}
If a local-Clifford relabeling $\pi(H)$ \textup{(}$\pi \in S_3^n$\textup{)} arises row-wise by symplectically halving a $2n$-qubit CSS parent of row weights $\{w_i^{\mathrm{CSS}}\}_{i=1}^m$, then
\begin{equation}
  \bar{w}^{\mathrm{CSS}} \;\ge\; \bar{w} + \frac{1}{m}\sum_{q=1}^n \min_{P \in \{X,Y,Z\}} w_{q,P}.
  \label{eq:halving_inflation}
\end{equation}
In particular, balanced three-Pauli incidence forces $\bar{w}^{\mathrm{CSS}} \ge \frac{4}{3}\bar{w}$ and $\max_i w_i^{\mathrm{CSS}} \ge \lceil \frac{4}{3}\bar{w}\rceil$. Moreover, if some qubit $q$ supports all three Paulis $\{X,Y,Z\}$ on checks of weight $w$ \textup{(}as holds at every three-Pauli site when $H$ has uniform check weight $w$\textup{)}, then $\max_i w_i^{\mathrm{CSS}} \ge w + 1$.
\end{appproposition}

\begin{proof}
In the relabeled check matrix $\pi(H)$, each $X$ or $Z$ entry contributes weight~$1$ to the parent CSS row, whereas each $Y = (1,1)$ entry contributes weight~$2$. Letting $w_{i,Y}$ count the $Y$ entries in row~$i$ of $\pi(H)$ gives $w_i^{\mathrm{CSS}} = w_i + w_{i,Y}$. Because local Clifford relabeling permutes $\{X,Y,Z\}$ independently at each qubit $q$, the number $w'_{q,Y}$ of $Y$ entries at qubit $q$ in $\pi(H)$ equals one of the original Pauli counts $\{w_{q,X}, w_{q,Y}, w_{q,Z}\}$, and is therefore at least $\min_{P \in \{X,Y,Z\}} w_{q,P}$. Summing over all $m$ rows yields
\begin{equation*}
  m\bar{w}^{\mathrm{CSS}} \;=\; m\bar{w} + \sum_{q=1}^n w'_{q,Y} \;\ge\; m\bar{w} + \sum_{q=1}^n \min_{P \in \{X,Y,Z\}} w_{q,P},
\end{equation*}
proving Eq.~\eqref{eq:halving_inflation}. Under balanced incidence ($w_{q,X}=w_{q,Y}=w_{q,Z}=w_q/3$), summing $\sum_{q=1}^n (w_q/3) = \frac{1}{3}m\bar{w}$ yields $\bar{w}^{\mathrm{CSS}} \ge \frac{4}{3}\bar{w}$. Finally, if all three Paulis at qubit $q$ appear on weight-$w$ rows, whichever Pauli is mapped to $Y$ at qubit $q$ occurs on at least one weight-$w$ row, forcing $w_i^{\mathrm{CSS}} \ge w + 1$.
\end{proof}

Proposition~\ref{thm:nonhalvable} rules out same-weight halving for a fixed check matrix $H$. To rule out local-Clifford equivalence to a CSS code across \emph{all} generating bases of $\mathcal{S}$, we characterize CSS decompositions via local rank-$1$ projectors acting on each qubit's binary symplectic pair $(g_{X,q}, g_{Z,q})^T \in \F_2^2$.

\begin{appproposition}[Code-level non-\LCCSS{} projector test]
\label{prop:nonlccss}
In interleaved per-qubit coordinates $\bigoplus_{q=1}^{n}\F_2^2$, let $\mathcal{S}^\perp_{\mathrm{bin}} := \{h \in \F_2^{2n} : h^T g = 0\;\forall g \in \mathcal{S}\}$ denote the binary dot-product annihilator of $\mathcal{S}$. The code $\mathcal{S}$ is \LCCSS{} if and only if there exists a block-diagonal map $P = \bigoplus_{q=1}^{n} P_q$ with
\begin{equation}
  P_q = \begin{pmatrix} a_q & b_q \\ c_q & 1+a_q \end{pmatrix} \in \F_2^{2\times 2},\qquad a_q,b_q,c_q\in\F_2,
  \label{eq:projblock}
\end{equation}
satisfying $b_q c_q = 0$ for all $q$ and $h^T P g = 0$ for all $g \in \mathcal{S}$ and $h \in \mathcal{S}^\perp_{\mathrm{bin}}$. Dropping the quadratic constraint $b_q c_q = 0$ yields an affine-linear $\F_2$ system of $r_{\mathcal{S}}(2n - r_{\mathcal{S}})$ equations in $3n$ variables (solvable in $O(n^4)$ operations) whose inconsistency certifies that $\mathcal{S}$ is non-\LCCSS{}.
\end{appproposition}

\begin{proof}
We first characterize local CSS projections on a single qubit. Over $\F_2^{2\times 2}$, a matrix $P_q$ is a rank-$1$ idempotent ($P_q^2 = P_q$, $\rank P_q = 1$) if and only if $\tr P_q = 1$ and $\det P_q = 0$, which corresponds exactly to Eq.~\eqref{eq:projblock} with $\det P_q = a_q(1+a_q) + b_q c_q = b_q c_q = 0$. The six such matrices project onto one nonzero Pauli axis in $\F_2^2\setminus\{0\}$ along a second distinct Pauli axis, while $I_2 + P_q$ projects onto the second axis along the first. Because local Cliffords $\mathrm{Sp}(2,\F_2) \cong S_3$ permute the three Pauli axes $2$-transitively, there exists $\pi \in S_3^n$ mapping $\mathrm{im}(P_q)$ to $X$ and $\mathrm{im}(I_2 + P_q)$ to $Z$ at every qubit.

Consequently, $\mathcal{S}$ splits into pure-$X$ and pure-$Z$ stabilizer subspaces in some local-Clifford frame if and only if $\mathcal{S} = P(\mathcal{S}) \oplus (I_{2n}+P)(\mathcal{S})$ for a block-diagonal rank-$1$ idempotent $P$, which holds if and only if $P(\mathcal{S}) \subseteq \mathcal{S}$ (since $\mathcal{S}$ is already self-commuting and $(I_{2n}+P)g = g + Pg$). Membership $Pg \in \mathcal{S}$ for all $g \in \mathcal{S}$ is equivalent to $h^T P g = 0$ for all $g \in \mathcal{S}$ and $h \in \mathcal{S}^\perp_{\mathrm{bin}}$. Expanding $h^T P g = 0$ via Eq.~\eqref{eq:projblock} gives the explicit affine-linear system
\begin{equation}
\begin{aligned}
  \sum_{q} h_{Z,q}g_{Z,q}
  &\;=\; \sum_{q}(h_{X,q}g_{X,q}+h_{Z,q}g_{Z,q})a_q \\
  &\;+\; \sum_{q}\big(h_{X,q}g_{Z,q}b_q + h_{Z,q}g_{X,q}c_q\big)
\end{aligned}
  \label{eq:affine_lccss}
\end{equation}
over $\F_2$ (summing over $q = 1,\dots,n$). Whenever Eq.~\eqref{eq:affine_lccss} has no solution $(a_q,b_q,c_q) \in \F_2^{3n}$, no valid projector $P$ exists even before imposing $b_q c_q = 0$.
\end{proof}

Evaluating Eq.~\eqref{eq:affine_lccss} confirms that the affine relaxation alone is already inconsistent for every \SGA{} code in Tables~\ref{tab:codes} and~\ref{tab:sec}. This matches independent SAT/CP-SAT checks and the polynomial-time algorithm of Ref.~\cite{Wang2026LCCSS}, which additionally handles the rare trace-$1$ invertible solutions ($b_q = c_q = 1$).

Finally, we rule out equivalence to a CSS code under arbitrary single-qubit product unitaries $U = \bigotimes_{q=1}^n U_q$ beyond the Clifford group. Let $\mathcal{A}$ be a family of qubit subsets $A \subseteq \{1,\dots,n\}$, and define the localized stabilizer subgroup $S_A := \{g \in \mathcal{S} : \operatorname{supp}(g) \subseteq A\}$. We call $\mathcal{A}$ \emph{admissible} if $\sum_{A \in \mathcal{A}} S_A = \mathcal{S}$, as holds for the bounded-weight family $\mathcal{A}_W := \{A : |A| \le W\}$ whenever weight-$\le W$ checks span $\mathcal{S}$. A basis $H$ of $\mathcal{S}$ is \emph{$\mathcal{A}$-supported} if each row lies in $S_A$ for some $A \in \mathcal{A}$. Writing $P_q^\perp := \{g \in \mathcal{S} : [g, P_q] = 0\}$ for stabilizers commuting with $P_q \in \{X_q, Y_q, Z_q\}$, we define the $\mathcal{A}$-restricted syndrome sensitivity
\begin{equation}
\begin{aligned}
  \mu_{\mathcal{S}}(q,P;\mathcal{A}) &\;:=\; \min_{H} |s_H(P_q)| \\
  &\;=\; r_{\mathcal{S}} - \dim_{\F_2}\!\sum_{A \in \mathcal{A}}(S_A \cap P_q^\perp),
\end{aligned}
  \label{eq:mu_def}
\end{equation}
where the minimum runs over all $\mathcal{A}$-supported bases $H$ of $\mathcal{S}$ (attained by extending a basis of $\sum_{A\in\mathcal{A}}(S_A \cap P_q^\perp)$ to an $\mathcal{A}$-supported basis of $\mathcal{S}$), and set $s_W := \min_{q,P}\mu_{\mathcal{S}}(q,P;\mathcal{A}_W)$.

\begin{appproposition}[Local-unitary invariance of syndrome sensitivity]
\label{prop:unitary_invariance}
Let $\mathcal{S}'$ and $\mathcal{S}$ be the stabilizer groups of two $k$-qubit code subspaces related by a product unitary $\mathcal{V} = \big(\bigotimes_{q=1}^n U_q\big)\mathcal{V}'$. At every qubit $q$, the sensitivity triple $\{\mu_{\mathcal{S}'}(q,P;\mathcal{A})\}_{P \in \{X,Y,Z\}}$ agrees with $\{\mu_{\mathcal{S}}(q,Q;\mathcal{A})\}_{Q \in \{X,Y,Z\}}$ up to a permutation of $\{X,Y,Z\}$, uniformly across all admissible families $\mathcal{A}$. Consequently, any code locally unitarily equivalent to a CSS code satisfies $W(n-k) \ge 2ns_W$.
\end{appproposition}

\begin{proof}
We express $\mu_{\mathcal{S}}(q,P;\mathcal{A})$ in terms of reduced-density projectors that transform covariantly under $U$, then analyze the conjugated Pauli axes at site $q$ in three steps.

\emph{Step 1 (Projector-rank formula).} Fix stabilizer signs on $\mathcal{S}$ so that its $+1$ eigenspace is $\mathcal{V}$ with projector $\Pi_{\mathcal{V}}$. For each $A \in \mathcal{A}$, let $\Pi_A$ be the orthogonal projector onto the joint $+1$ eigenspace of $S_A$; since $\Pi_A$ depends only on the reduced state $\operatorname{Tr}_{A^c}(\Pi_{\mathcal{V}})$, we have $U \Pi'_A U^\dagger = \Pi_A$. Admissibility implies $\rank\prod_{A\in\mathcal{A}}\Pi_A = 2^{n - r_{\mathcal{S}}} = 2^k$. For any Hermitian unitary $O_q$ acting on qubit $q$ ($O_q^2 = I$), let $Q_A(O_q)$ project onto $\operatorname{ran}\Pi_A + O_q\operatorname{ran}\Pi_A$. When $O_q = P_q \in \{X_q,Y_q,Z_q\}$, $Q_A(P_q) = \Pi_A$ if $P_q$ commutes with $S_A$; otherwise $\operatorname{ran}\Pi_A$ and $P_q\operatorname{ran}\Pi_A$ are orthogonal syndrome sectors and $Q_A(P_q)$ projects onto the $+1$ eigenspace of $S_A \cap P_q^\perp$. Thus all $\{Q_A(P_q)\}_{A\in\mathcal{A}}$ commute and Eq.~\eqref{eq:mu_def} yields
\[
  \operatorname{rank}\!\left(\prod_{A \in \mathcal{A}} Q_A(P_q)\right) \;=\; 2^{k + \mu_{\mathcal{S}}(q,P;\mathcal{A})}.
\]

\emph{Step 2 (Local eigenspace analysis).} Fix $P \in \{X,Y,Z\}$ and expand the conjugated single-qubit operator $O_q := U_q P_q U_q^\dagger = \sum_{Q \in \{X,Y,Z\}} \lambda_Q Q_q$, where $\lambda_Q \in \mathbb{R}$ and $\sum_Q \lambda_Q^2 = 1$. By unitary covariance, $\rank\prod_{A\in\mathcal{A}} Q_A(O_q) = 2^{k + \mu_{\mathcal{S}'}(q,P;\mathcal{A})}$. If $O_q = \pm Q_q$ for a single Pauli $Q$, then $\mu_{\mathcal{S}'}(q,P;\mathcal{A}) = \mu_{\mathcal{S}}(q,Q;\mathcal{A})$ immediately. Suppose instead that at least two coefficients are nonzero, so $0 < \lambda_Q^2 < 1$ whenever $\lambda_Q \ne 0$. Note that $O_q \Pi_A O_q = U(P_q \Pi'_A P_q)U^\dagger$ commutes with every $\Pi_B$ (because $P_q \Pi'_A P_q$ is a stabilizer-sector projector of $\mathcal{S}'$). Decompose the Hilbert space into simultaneous eigenspaces $V$ of $S_0 := \{g \in \mathcal{S} : g_q = I\}$ and abbreviate $\Pi_{A,V} := \Pi_A|_V$ and $Q_{A,V}(\cdot) := Q_A(\cdot)|_V$. On any $V$ where some $\Pi_{A,V} = 0$, both $\prod_A Q_{A,V}(O_q)$ and $\prod_A Q_{A,V}(Q_q)$ vanish, so assume $\Pi_{A,V} \ne 0$ for all $A \in \mathcal{A}$. Depending on the restriction $S_A|_q$, three cases arise:
\begin{itemize}[leftmargin=1.4em,itemsep=3pt,topsep=4pt]
  \item \emph{Trivial action ($S_A|_q = \{I\}$):} Then $\Pi_{A,V} = I_V$, so $Q_{A,V}(O_q) = Q_{A,V}(Q_q) = I_V$.
  \item \emph{Single-axis action ($S_A|_q = \{I, Q_q\}$):} On $V$, elements of $S_A \cap S_0$ act as $+1$, so $\Pi_{A,V} = \frac{1}{2}(I_V + g|_V)$ for one generator $g \in S_A$ acting as $Q_q$ on qubit~$q$. Thus $Q_q$ commutes with $\Pi_{A,V}$, while each $Q'_q \ne Q_q$ anticommutes with $g$ and satisfies $\Pi_{A,V} Q'_q \Pi_{A,V} = 0$. Consequently $\Pi_{A,V} O_q \Pi_{A,V} = \lambda_Q Q_q \Pi_{A,V}$, and squaring gives
  \[
    \Pi_{A,V} (O_q \Pi_{A,V} O_q) \Pi_{A,V} \;=\; \lambda_Q^2 \Pi_{A,V}.
  \]
  Because $\Pi_{A,V}$ and $O_q \Pi_{A,V} O_q$ are commuting orthogonal projectors, their product is idempotent, forcing $\lambda_Q^2 \in \{0,1\}$. Since $\lambda_Q^2 < 1$, we obtain $\lambda_Q = 0$, whence $Q_{A,V}(O_q) = I_V = Q_{A,V}(Q'_q)$ for every supported $Q'$ with $\lambda_{Q'} \ne 0$.
  \item \emph{Full Pauli action ($S_A|_q = \{I,X_q,Y_q,Z_q\}$):} Here $S_A/(S_A \cap S_0) \cong \Z_2^2$ splits $V$ into four orthogonal sectors $\{R_0,R_1,R_2,R_3\}$ of equal rank, permuted freely by $\{I,X_q,Y_q,Z_q\}$ (all full-action $S_A$ share this partition on $V$, since elements with the same action at $q$ differ by $S_0$, which acts as $\pm 1$ on $V$), and each full-action $\Pi_{A,V}$ selects one sector $R_i$. If two subsets $A, B$ select distinct sectors $R_i \ne R_j$ linked by $Q_q R_j Q_q = R_i$, then the commuting-projector product $R_i(O_q R_j O_q)R_i = \lambda_Q^2 R_i$ must be idempotent, forcing $\lambda_Q = 0$. Using $O_q^2 = I$, the subspaces $R_i V, O_q R_i V$ are orthogonal to $R_j V, O_q R_j V$, so for every $Q'$ with $\lambda_{Q'} \ne 0$,
  \[
    Q_{A,V}(O_q) Q_{B,V}(O_q) \;=\; 0 \;=\; Q_{A,V}(Q'_q) Q_{B,V}(Q'_q).
  \]
  Conversely, if all full-action subsets select a single sector $R_{i_0}$, then $O_q R_{i_0} V \perp R_{i_0} V$ yields
  \[
    \rank\prod_{A} Q_{A,V}(O_q) \;=\; 2\rank R_{i_0} \;=\; \rank\prod_{A} Q_{A,V}(Q'_q).
  \]
\end{itemize}
Summing ranks across all eigenspaces $V$ shows that $\mu_{\mathcal{S}'}(q,P;\mathcal{A}) = \mu_{\mathcal{S}}(q,Q;\mathcal{A})$ whenever $\lambda_Q \ne 0$.

\emph{Step 3 (Permutation pairing and CSS bound).} The Pauli-expansion coefficients $\lambda_{P,Q}$ of $U_q P_q U_q^\dagger$ form a $3\times 3$ matrix in $\mathrm{SO}(3)$. Because $\det(\lambda) = 1$, there exists a permutation $\pi \in S_3$ with $\lambda_{P,\pi(P)} \ne 0$ for all $P \in \{X,Y,Z\}$, giving
\[
  \mu_{\mathcal{S}'}(q,P;\mathcal{A}) \;=\; \mu_{\mathcal{S}}(q,\pi(P);\mathcal{A})
\]
for every admissible $\mathcal{A}$. If $\mathcal{S}'$ is CSS, each localized subgroup $S'_A$ splits into pure-$X$ and pure-$Z$ checks, so $\mathcal{S}'$ admits an $\mathcal{A}_W$-supported CSS basis of $r_{\mathcal{S}} = n - k$ rows of weight at most~$W$. Counting incidences per qubit (at least $s_W$ in $X$-checks and $s_W$ in $Z$-checks) yields $W(n-k) \ge 2n s_W$.
\end{proof}

On the two cyclic weight-$8$ codes in Table~\ref{tab:sec} ($\code{124}{32}{12}$ and $\code{196}{50}{14}$, $|G| = \ell \in \{31,49\}$), exhaustive enumeration of all $3\ell$ stabilizers of weight at most~$8$ confirms $\sigma = 4$, $s_8 = 3$, and $R = 1/4 + 1/(4\ell) > 1 - 2s_8/8$. Proposition~\ref{prop:unitary_invariance} therefore excludes both codes from the local-unitary orbit of every CSS code.

\subsection{Actual-Rate Ceilings Under Redundancy}
\label{app:actual_rate}

Theorem~\ref{thm:rate_adv} bounds the design rate $1 - m/n$ of a chosen check matrix. We next show that adding arbitrary redundant checks cannot lift the actual rate $k/n$ of any $d \ge 3$ CSS or two-Pauli check list above $1 - 4/(w+1)$.

\begin{appproposition}[Finite-distance actual-rate ceiling under redundancy]
\label{prop:actual_rate}
Let $\mathcal{S}$ be the stabilizer group of rank $r_{\mathcal{S}} = n - k$ of an $\code{n}{k}{d}$ code with $d \ge 3$, generated by a Pauli check list of maximum weight $w \ge 4$ \textup{(}allowing arbitrary dependent rows\textup{)}. If $b$ counts the qubits touched by all three Pauli letters across the list \textup{(}$b = 0$ for CSS and two-Pauli lists\textup{)}, then
\begin{equation}
  (w+1)r_{\mathcal{S}} \;\ge\; 4n - b, \qquad (2w+1)r_{\mathcal{S}} \;\ge\; 6n,
  \label{eq:actual_rate_bounds}
\end{equation}
pinning the sharp two-Pauli actual-rate ceiling at $k/n \le 1 - 4/(w+1)$~\cite{Wei2026LowWeight}.
\end{appproposition}

\begin{proof}
We extract a minimum-weight greedy basis $\mathcal{B}$ of $\mathcal{S}$ and double-count check--qubit incidences $I := \sum_{h \in \mathcal{B}}\wt(h)$ by tracking weight-$1$ single-qubit syndromes.

\emph{Step 1 (Greedy basis and weight-$2$ stabilizers from singletons).} Deleting any qubit fixed by a weight-$1$ stabilizer decreases $n$ and $r_{\mathcal{S}}$ by~$1$ without changing $k$ or $d$ or increasing $b$, so we may assume every qubit supports at least two Pauli letters in $\mathcal{S}$. Select a basis $\mathcal{B} = \{h_i\}_{i=1}^{r_{\mathcal{S}}}$ of $\mathcal{S}$ greedily in nondecreasing weight order from the given check list augmented with all weight-$2$ elements of $\mathcal{S}$ that respect the allowed Pauli pair at each two-Pauli qubit (preserving $b' \le b$ and maximum weight $\le w$); by construction, the rows of weight at most $t$ in $\mathcal{B}$ span all augmented checks of weight at most $t$ for every $t \le w$. Let $b' \le b$ count the three-Pauli qubits in $\mathcal{B}$. At each of the $n - b'$ two-Pauli qubits, the two active single-qubit errors anticommute with disjoint, nonempty subsets of $\mathcal{B}$ (since $d \ge 3$ forbids zero-syndrome weight-$1$ operators). Let $n_{1,q} \in \{0,1,2\}$ count how many of those two errors produce a weight-$1$ syndrome in $\mathcal{B}$ (setting $n_{1,q} := 0$ on three-Pauli qubits), and suppose the $n_1 := \sum_{q=1}^n n_{1,q}$ total singletons hit $c \le r_{\mathcal{S}}$ distinct rows of $\mathcal{B}$. Pairing each remaining singleton with one reference singleton on the same basis row yields $n_1 - c$ independent weight-$2$ Pauli products with zero syndrome; since $d \ge 3$, all $n_1 - c$ products lie in $\mathcal{S}$ and belong to the augmented list, forcing $\mathcal{B}$ to contain at least $n_1 - c$ rows of weight at most~$2$. Hence
\begin{equation*}
\begin{aligned}
  I &\;\le\; 2(n_1 - c) + w\big(r_{\mathcal{S}} - (n_1 - c)\big) \\
    &\;=\; w r_{\mathcal{S}} - (w - 2)(n_1 - c).
\end{aligned}
\end{equation*}

\emph{Step 2 (Lower bounds on $I$).} At each two-Pauli qubit $q$, each of the two disjoint nonempty syndromes has size at least~$2$ unless it is a singleton, so $\deg_{\mathcal{B}}(q) \ge 4 - n_{1,q}$; meanwhile every three-Pauli qubit has $\deg_{\mathcal{B}}(q) \ge 3$. Summing over all $n$ qubits gives $4n - b' - n_1 \le I$. Combining this with the upper bound on $I$ yields
\begin{equation*}
\begin{aligned}
  (w+1)r_{\mathcal{S}} &\;\ge\; 4n - b' + (w-3)(n_1 - c) + (r_{\mathcal{S}} - c) \\
  &\;\ge\; 4n - b.
\end{aligned}
\end{equation*}
For the second bound in Eq.~\eqref{eq:actual_rate_bounds}, observe that any qubit with $\deg_{\mathcal{B}}(q) = 2$ must carry two distinct Paulis (else $d \le 1$) and therefore is a two-Pauli qubit with $n_{1,q} = 2$, satisfying $\deg_{\mathcal{B}}(q) = 3 - n_{1,q}/2$, whereas every qubit with $\deg_{\mathcal{B}}(q) \ge 3$ trivially obeys $\deg_{\mathcal{B}}(q) \ge 3 - n_{1,q}/2$. Summing over $q$ gives $3n - n_1/2 \le I$, whence $(2w+1)r_{\mathcal{S}} \ge 6n + (2w-5)(n_1 - c) + (r_{\mathcal{S}} - c) \ge 6n$ for all $w \ge 4$.
\end{proof}

For the higher-sensitivity $\sigma \ge 3$ codes in Table~\ref{tab:codes} (e.g., $\code{414}{277}{8}$ with $R = 0.669 > 1 - 8/18$), the operative two-Pauli ceiling is Theorem~\ref{thm:rate_adv}'s $1 - 2\sigma/w$.

\subsection{Finite-Group Commutation and Degree Rules}
\label{app:algebra_levers}

We summarize the three finite-group counting rules that guide template and group selection in Secs.~\ref{sec:sga_framework} and~\ref{sec:frontier}. For a finite group $G$ with involution set $G[2] := \{x \in G : x^2 = 1_G\}$ and an \SGA{} base row $\mathbf{r} = (r_0,\dots,r_{L-1})$ with intra-block Pauli counts $(n_{\ell,X}, n_{\ell,Y}, n_{\ell,Z})$, let $N_{\mathrm{anti}}(\mathbf{r}) := \sum_{\ell=0}^{L-1}(n_{\ell,X}n_{\ell,Z} + n_{\ell,Z}n_{\ell,Y} + n_{\ell,Y}n_{\ell,X})$ count unordered intra-block anticommuting monomial pairs, and let $N_{\mathrm{inv}}(\mathbf{r})$ count those pairs $(g,h)$ whose ratio $gh^{-1}$ lies in $G[2]\setminus\{1_G\}$.

\begin{appproposition}[Finite-group involution and weight-$6$ balance rules]
\label{prop:group_levers}
Let $(H_X, H_Z) \in \F_2[G]^{J\times L}$ define a commuting \SGA{} presentation of maximum check weight $w$:
\begin{enumerate}[leftmargin=1.4em,itemsep=1pt]
  \item \textbf{Self-commutation constraint count:} Eq.~\eqref{eq:selfdefect} imposes at most $(|G| - |G[2]|)/2$ independent $\F_2$-linear equations per base row.
  \item \textbf{Intra-block anticommutation parity:} Every self-commuting row $\mathbf{r}$ satisfies
  \begin{equation}
    N_{\mathrm{anti}}(\mathbf{r}) \;\equiv\; N_{\mathrm{inv}}(\mathbf{r}) \pmod{2};
    \label{eq:paritylaw}
  \end{equation}
  in particular, $N_{\mathrm{anti}}(\mathbf{r})$ is always even when $|G|$ is odd.
  \item \textbf{Weight-$6$ high-rate balance obstruction:} At $w = 6$ and $R_{\mathrm{design}} = 1 - J/L \ge 1/4$, letting $n_c$ count base columns of total check degree~$c$ and $n_{\le 4} := \sum_{c\le 4} n_c$, any presentation with minimum column degree $c \ge 4$ obeys $n_{\le 4} \ge L/2$, forbidding uniform $(2X,2Y,2Z)$ balance.
\end{enumerate}
\end{appproposition}

\begin{proof}
\emph{Part~(1).} Each block self-defect has the symmetric form $D_{i,\ell} = u + u^*$ with $u := a_{i,\ell}b_{i,\ell}^*$, whose coefficient at $g \in G$ is $u_g + u_{g^{-1}} \pmod 2$. This coefficient vanishes identically for $g \in G[2]$ ($g = g^{-1}$) and coincides across each inverse pair $\{g, g^{-1}\} \subset G\setminus G[2]$, leaving $(|G| - |G[2]|)/2$ independent parity checks per row (e.g., $14$ for $S_4\times\Z_2$ versus $23$ for $\Z_{48}$).

\emph{Part~(2).} Partition $G\setminus\{1_G\}$ into $G[2]\setminus\{1_G\}$ and two-element inverse pairs $\{t, t^{-1}\}$ indexed by a transversal $\mathcal{T}$. Each intra-block anticommuting pair $\{P g, Q h\}$ ($P \ne Q$) has $g \ne h$ and therefore either contributes to $N_{\mathrm{inv}}(\mathbf{r})$ (when $gh^{-1} \in G[2]\setminus\{1_G\}$) or determines a unique shift $t \in \mathcal{T}$ with $gh^{-1} \in \{t, t^{-1}\}$, contributing~$1$ to the symplectic inner product between $\mathbf{r}$ and its translate $t\mathbf{r}$. Because $\mathbf{r}$ commutes with $t\mathbf{r}$ for every $t \in \mathcal{T}$, the total count of non-involution anticommuting pairs is even, yielding Eq.~\eqref{eq:paritylaw}. When $|G|$ is odd, $G[2] = \{1_G\}$, so $N_{\mathrm{inv}}(\mathbf{r}) = 0$.

\emph{Part~(3).} At $w = 6$ and $J/L \le 3/4$, the total base incidence count $M := \sum_c c\, n_c$ satisfies $M \le 6J \le 9L/2$. Expanding $5L - M = \sum_c (5 - c)n_c$ with $\sum_c n_c = L$ gives
\[
  n_{\le 4} + \sum_{c\le 3}(4 - c)n_c - \sum_{c\ge 6}(c - 5)n_c \;=\; 5L - M \;\ge\; \frac{L}{2}.
\]
When every column has degree $c \ge 4$, the second term vanishes and $n_{\le 4} \ge L/2 + \sum_{c\ge 6}(c-5)n_c \ge L/2$, so at least half of the base columns have degree at most~$4$ (for comparison, regular weight-$6$ CSS hypergraph-product codes satisfy $R_{\mathrm{design}} \le 1/5$).
\end{proof}

\section{Proof of Theorem~\ref{thm:dichotomy}}
\label{app:asymptotic}
\label{app:op10_abelian}

This appendix gives the formal statement and modular proof of Theorem~\ref{thm:dichotomy}. Fix integers $1 \le J < L$ ($R_{\mathrm{design}} = 1 - J/L > 0$) and check weight $w$. A \emph{universal presentation} of shape $(J,L,w)$ over an ambient group $\Gamma$ is a pair $H_X, H_Z \in \F_2[\Gamma]^{J\times L}$ of maximum row weight $w$ satisfying $H_X H_Z^* + H_Z H_X^* = 0$; reducing coefficients modulo any finite quotient $\Gamma \twoheadrightarrow G$ produces a commuting $(J,L,w)$ \SGA{} code of block length $n = L|G|$ via Eq.~\eqref{eq:srawlift}.

\begin{apptheorem}[Formal statement of Theorem~\ref{thm:dichotomy}]
\label{thm:dichotomy_formal}
Fix presentation dimensions $1 \le J < L$ and check weight $w$.
\begin{enumerate}[leftmargin=1.4em,itemsep=2pt]
  \item \textbf{Constant-distance barriers:}
  \textup{(a)} Over every finite abelian group $G$, every commuting $(J,L,w)$ \SGA{} code satisfies
  \begin{equation}
    d \;\le\; C(J,L,w) := L\binom{r_\star+D}{D},
    \label{eq:abelian_cap_exact}
  \end{equation}
  where $D := J(w-1)$ and $r_\star := \lfloor JD/(L-J)\rfloor$, and elementary $2$-group factors decouple above size $|H_2| \le 2^{Jw}$.
  \textup{(b)} Every fixed commuting presentation $H$ over a free group $F_t$ obeys $d(G) \le O_H(1)$ across all finite quotients $F_t \twoheadrightarrow G$, and the same uniform cap holds over any virtually-free parent $\Gamma$ with finite-index normal free subgroup $F_t \trianglelefteq \Gamma$ across quotients whose kernel lies in $F_t$.
  \item \textbf{Non-abelian linear scaling:} Applying the arithmetic CSS distance theorem of Ref.~\cite{GayJeronimo2026GoodQLTC}, there exists a fixed-shape, non-\LCCSS{} \SGA{} presentation over non-abelian congruence groups realizing $k, d = \Theta(n)$ strictly inside the CSS-inaccessible regime $R_{\mathrm{design}} > 1 - 2\sigma/w$ at constant check weight.
\end{enumerate}
\end{apptheorem}

We establish Theorem~\ref{thm:dichotomy_formal} through three self-contained lemmas: polynomial Cayley-ball growth over finite abelian groups (Lemma~\ref{lem:abelian_fir}), module splitting over free group rings via Cohn's free-ideal-ring (FIR) theorem~\cite{Cohn1964FIR} (Lemma~\ref{lem:fir_cap}), and an explicit four-copy Clifford-dressed congruence construction (Lemma~\ref{lem:congruence_linear}).

\begin{applemma}[Abelian Cayley-ball cap and $2$-group splitting]
\label{lem:abelian_fir}
Every commuting $(J,L,w)$ \SGA{} matrix over a finite abelian group $G$ satisfies Eq.~\eqref{eq:abelian_cap_exact}. Moreover, for $G = G_{\mathrm{odd}}\times \Z_2^a$, there exists a subgroup $H_2 \le \Z_2^a$ of order $|H_2| \le 2^{Jw}$ such that $d(G_{\mathrm{odd}}\times \Z_2^a) = d(G_{\mathrm{odd}}\times H_2)$.
\end{applemma}

\begin{proof}
The idea is that polynomial Cayley-ball growth in an abelian group forces the number of qubits inside a finite ball $B_j$ to overtake the number of checks they can flip in $B_{j+1}$ once $J|B_{j+1}| < L|B_j|$.

\emph{Step 1 ($2$-group decoupling).} On $G_{\mathrm{odd}}\times \Z_2^a$, let $H_2 \le \Z_2^a$ be generated by the $\Z_2^a$-projections of all group shifts appearing in $(H_X, H_Z)$. Because $J$ rows of weight at most $w$ contain at most $Jw$ shifts and $\Z_2^a$ has exponent~$2$, $|H_2| \le 2^{Jw}$. Every check acts within a single coset of $G_{\mathrm{odd}}\times H_2$, splitting the code into $[\Z_2^a : H_2]$ disjoint identical copies of unchanged distance.

\emph{Step 2 (Local centralizer counting on Cayley balls).} For general abelian $G$, multiply each base row on the left by the inverse of one of its supported group elements so that every row contains $1_G$; the remaining shifts across all $J$ rows form a set $\{s_1,\dots,s_D\} \subseteq G$ of size $D \le J(w-1)$. Set $T := \{1_G, s_1^{-1},\dots,s_D^{-1}\}$ and define the radius-$j$ ball $B_j := T^j \subseteq G$. Any Pauli operator supported on the $L|B_j|$ qubits indexed by $B_j$ can anticommute only with checks indexed by $B_{j+1}$, so its syndrome lies in an $\F_2$-subspace of dimension at most $J|B_{j+1}|$. Conversely, self-commutativity makes $\mathcal{S} \cap \F_2^{2L|B_j|}$ isotropic in $\F_2^{2L|B_j|}$, capping its dimension at $L|B_j|$. Whenever $J|B_{j+1}| < L|B_j|$, the local centralizer $V_j := \{v \in \F_2^{2L|B_j|} : H\Omega v^T = 0\}$ satisfies
\begin{equation*}
\begin{aligned}
  \dim_{\F_2} V_j &\;\ge\; 2L|B_j| - J|B_{j+1}| \\
  &\;>\; L|B_j| \;\ge\; \dim_{\F_2}\!\big(\mathcal{S} \cap \F_2^{2L|B_j|}\big),
\end{aligned}
\end{equation*}
guaranteeing a nontrivial logical operator in $V_j \setminus \mathcal{S}$ of Pauli weight at most $L|B_j|$.

\emph{Step 3 (Uniform ball bound via canonical exponent vectors).} Order $T = \{t_0,\dots,t_D\}$ with $t_0 = 1_G$, and represent each $g \in B_j$ uniquely by the lexicographically smallest vector $a(g) \in \mathbb{N}^{D+1}$ obeying $\sum_{i=0}^D a_i(g) = j$ and $\prod_{i=0}^D t_i^{a_i(g)} = g$. For any $g \in B_{j+1}$ and any index $i$ with $a_i(g) > 0$, set $h := g t_i^{-1} \in B_j$; because $G$ is abelian, $a(h)$ must equal $a(g) - e_i$ (any lexicographically smaller vector $b$ for $h$ would yield a smaller vector $b + e_i$ for $g$). The map $(g,i) \mapsto (g t_i^{-1}, i)$ therefore injects $\{(g,i) \in B_{j+1}\times\{0,\dots,D\} : a_i(g) > 0\}$ into $B_j \times \{0,\dots,D\}$ with $a_i(g) = a_i(h) + 1$. Summing $a_i(g)$ over all such pairs gives
\[
  (j+1)|B_{j+1}| \;\le\; \sum_{h \in B_j}\sum_{i=0}^D \big(a_i(h)+1\big) \;=\; (j+D+1)|B_j|.
\]
Induction gives $|B_j| \le \binom{j+D}{D}$, and at $j = r_\star := \lfloor JD/(L-J)\rfloor$ we obtain $|B_{r_\star+1}|/|B_{r_\star}| \le (r_\star+D+1)/(r_\star+1) < L/J$, proving $d \le L|B_{r_\star}| \le C(J,L,w)$.
\end{proof}

Free groups $F_t$ have exponential ball growth, breaking the volume argument of Lemma~\ref{lem:abelian_fir}, yet a ring-theoretic splitting argument forces the same $O(1)$ distance cap.

\begin{applemma}[Free-group distance cap via Cohn's FIR theorem]
\label{lem:fir_cap}
Every fixed commuting presentation $H = (H_X\,|\,H_Z) \in \F_2[F_t]^{J\times 2L}$ with $J < L$ over a free group $F_t$ satisfies $d(G) \le O_H(1)$ across all finite quotients $F_t \twoheadrightarrow G$. The same uniform bound holds over any virtually-free group $\Gamma$ with finite-index normal free subgroup $F_t \trianglelefteq \Gamma$ across quotients $\Gamma \twoheadrightarrow G$ satisfying $\ker(\Gamma \twoheadrightarrow G) \le F_t$.
\end{applemma}

\begin{proof}
We construct a finite-support kernel basis over the free group ring $\mathcal{R} := \F_2[F_t]$ whose rank strictly exceeds $J$, ensuring that at least one bounded-weight basis vector survives outside the stabilizer space in every finite quotient.

\emph{Step 1 (Free kernel splitting over $\mathcal{R}$).} Set $\Omega_L := \left(\begin{smallmatrix}0&I_L\\ I_L&0\end{smallmatrix}\right)$ and define the syndrome map $\Phi_H : \mathcal{R}^{2L} \to \mathcal{R}^J$ on row vectors by $\Phi_H(v) := v\Omega_L H^*$. By Cohn's FIR theorem~\cite{Cohn1964FIR}, every finitely generated submodule of a free $\mathcal{R}$-module is itself free, and the augmentation homomorphism $\varepsilon : \mathcal{R} \to \F_2$ ($g \mapsto 1$) endows $\mathcal{R}$ with invariant basis number. Thus $\mathrm{im}(\Phi_H) \subseteq \mathcal{R}^J$ is free of well-defined finite rank $r_\Phi$, so the short exact sequence
\[
  0 \longrightarrow \mathcal{K} \longrightarrow \mathcal{R}^{2L} \xrightarrow{\;\Phi_H\;} \mathrm{im}(\Phi_H) \longrightarrow 0
\]
splits, making $\mathcal{K} := \ker_{\mathcal{R}}(\Phi_H)$ free of rank $r_K = 2L - r_\Phi$. Pick a basis matrix $K_0 \in \mathcal{R}^{r_K\times 2L}$ for $\mathcal{K}$ together with a right inverse $U \in \mathcal{R}^{2L\times r_K}$ satisfying $K_0 U = I_{r_K}$.

\emph{Step 2 (Bounding the kernel rank $r_K > J$).} Self-commutation $H\Omega_L H^* = 0$ places every row of $H$ inside $\mathcal{K}$, so $H = A K_0$ for some $A \in \mathcal{R}^{J\times r_K}$ and $\Phi_H(v) = (v\Omega_L K_0^*)A^*$. Applying the antipode $*$ to $K_0 U = I_{r_K}$ gives $(U^*\Omega_L)(\Omega_L K_0^*) = I_{r_K}$, so $v \mapsto v\Omega_L K_0^*$ surjects onto $\mathcal{R}^{r_K}$ and $\mathrm{im}(\Phi_H) = \mathcal{R}^{r_K} A^*$. Applying $\varepsilon : \mathcal{R} \to \F_2$ entrywise produces an $\F_2$-linear surjection $\F_2^{r_K} \twoheadrightarrow \F_2^{r_\Phi}$, forcing $r_\Phi \le r_K$; hence $2L = r_K + r_\Phi \le 2r_K$ and $r_K \ge L > J$.

\emph{Step 3 (Descent to finite quotients and virtually-free parents).} Under any finite quotient $\pi : F_t \twoheadrightarrow G$, the ring identity $\pi(K_0)\pi(U) = I_{r_K}$ lifts via $\mathbb{B}$ to $\mathbb{B}(\pi(K_0))\mathbb{B}(\pi(U)) = I_{r_K|G|}$, so $\mathbb{B}(\pi(K_0))$ spans $r_K|G|$ linearly independent binary vectors in $\ker_{\mathrm{sp}}(H_G)$. Because $\dim_{\F_2}\mathcal{S}_G \le J|G| < L|G| \le r_K|G|$, at least one lifted row of $\pi(K_0)$ lies outside $\mathcal{S}_G$. Each row of $K_0$ has finite support in $F_t$, bounding $d(G)$ uniformly by the maximum row weight of $K_0$. Finally, if $F_t \trianglelefteq \Gamma$ has finite index $C = [\Gamma : F_t]$ and $\ker(\Gamma \twoheadrightarrow G) \le F_t$, expanding $\Gamma$ over $C$ cosets of $F_t$ converts a $(J,L,w)$ presentation over $\Gamma$ into a $(CJ, CL, w)$ presentation over $F_t$ with $CJ < CL$ that induces the same code on $G$.
\end{proof}

\begin{applemma}[Linear-distance congruence family inside $R_{\mathrm{design}} > 1 - 2\sigma/w$]
\label{lem:congruence_linear}
Applying the arithmetic CSS distance theorem of Ref.~\cite{GayJeronimo2026GoodQLTC}, dressing $4$-dimensional cochain-degree-$2$ congruence CSS towers with a fixed inner $\code{10}{2}{2}$ CSS code and a $4$-qubit symplectic Clifford produces a fixed-shape, non-\LCCSS{} \SGA{} family achieving $k, d = \Theta(n)$ strictly inside $R_{\mathrm{design}} > 1 - 2\sigma/w$.
\end{applemma}

\begin{proof}
We start from a linear-distance non-abelian CSS tower of positive design rate and concatenate it with a constant-size inner gadget that boosts single-qubit syndrome sensitivity across all three Pauli axes without breaking left group equivariance.

\emph{Step 1 (Outer congruence CSS presentation with $J_0 < L_0$).} Consider the four-dimensional, cochain-degree-$2$ congruence CSS tower $G_\nu = \Delta/\Gamma_\nu$ of Ref.~\cite{GayJeronimo2026GoodQLTC}, which gives $\code{N}{K}{d_0}$ codes with $d_0 \ge \delta N$, constant check weight $w_0$, and constant qubit degree $q_0$. Because the boundary maps satisfy the meta-check identity $D_3 D_2 = 0$, the parity-$0$, direction-$3$ $X$-check orbits are $\F_2$-linearly dependent on the remaining $X$-checks; deleting those orbits preserves the stabilizer group while leaving a fixed left-regular presentation of dimensions $J_0 < L_0$ and design rate $R_0 := 1 - J_0/L_0 > 0$.

\emph{Step 2 (Inner $\code{10}{2}{2}$ concatenation and check-degree boosting).} Fix an integer $M > \max(5/R_0,\, \lceil w_0/5\rceil,\, \lceil q_0/2\rceil)$ and stack $2M$ independent copies of the outer code. At each outer qubit site, encode its $2M$ qubits into $M$ blocks of the $\code{10}{2}{2}$ CSS code on $\mathbf{1}_{10} := \{1,\dots,10\}$ defined by supports
\begin{equation*}
\begin{aligned}
  S_X &= \big\{\mathbf{1}_{10},\, \{1,2,3,4\},\, \{1,5,6,7\},\, \{1,3,4,5\}\big\}, \\
  S_Z &= \big\{\mathbf{1}_{10},\, \{1,2,5,8\},\, \{1,3,6,9\},\, \{2,3,5,6\}\big\}, \\
  \bar{X}_1 &= \{3,6\},\quad \bar{X}_2 = \{4,10\}, \\
  \bar{Z}_1 &= \{6,7\},\quad \bar{Z}_2 = \{8,10\}.
\end{aligned}
\end{equation*}
Because $\bar{X}_{1,2}$ and $\bar{Z}_{1,2}$ have weight~$2$ and disjoint supports within each sector, replacing outer checks by their encoded logical operators produces outer checks of weight at most $2w_0 \le 10M$ and adds at most $q_0 \le 2M$ outer incidences per inner coordinate. Within each Pauli sector at a fixed outer site, perform an invertible row reduction on the $4M$ inner checks: let $f$ be the sum of the $M$ full-block rows $\mathbf{1}_{10}$, replace the first $\mathbf{1}_{10}$ row by $f$, and replace every remaining inner check $h$ by $f + h$. Every modified inner check still has weight at most $10M$, and because each inner coordinate appears in at most $4$ original rows of its own block ($1$ full plus $3$ weight-$4$ rows) and none of the other $M-1$ blocks, adding $f$ cancels its entry in at most $4$ rows, every coordinate now participates in at least $4M - 4$ inner checks of each Pauli type.

\emph{Step 3 (Four-copy $\mathrm{Sp}(8,\F_2)$ mixing into the CSS-inaccessible regime).} Take $4$ copies of this concatenated code ($n = 40MN$, $k = 8MK$, $L = 40ML_0$, $J = 4(8ML_0 + 2MJ_0)$) and apply sitewise to each aligned $4$-tuple of qubits the Clifford $U \in \mathrm{Sp}(8,\F_2)$ acting as
\begin{align}
  U(X_{0..3}) &= (\mathtt{XXZZ}, \mathtt{XYYZ}, \mathtt{ZYZZ}, \mathtt{XYZX}), \label{eq:u_clif_x}\\
  U(Z_{0..3}) &= (\mathtt{YXXY}, \mathtt{YZYY}, \mathtt{ZZXY}, \mathtt{YZXX}). \label{eq:u_clif_z}
\end{align}
Because all inner operations carry trivial group shifts $1_{G_\nu}$ and commute with left $G_\nu$-translations, the resulting checks form a fixed-shape \SGA{} presentation with
\begin{gather*}
  w = 40M, \qquad w_q \le 4(8M + q_0) \le 40M, \\
  R_{\mathrm{design}} = \frac{R_0}{5} > \frac{1}{M}.
\end{gather*}
Each of the eight weight-$4$ images in Eqs.~\eqref{eq:u_clif_x}--\eqref{eq:u_clif_z} places at most~$3$ identical Pauli letters on any output coordinate, so any single-qubit Pauli error anticommutes with at least $8 - 3 = 5$ images per inner tuple. Inner checks alone therefore enforce $\sigma \ge 5(4M - 4) = 20M - 20$, giving $1 - 2\sigma/w \le 1/M < R_{\mathrm{design}}$.

\emph{Step 4 (Linear distance and non-\LCCSS{} certification).} Applying $U^{-1}$ maps any nontrivial logical operator to an operator whose projection modulo the inner stabilizers is logically nontrivial on at least one of the $8M$ outer copies, touching at least $d_0$ outer sites. Since the $\code{10}{2}{2}$ inner code has distance~$2$ and $U$ acts within $4$-tuples at fixed inner coordinates, each active outer site supports weight at least~$2$, yielding $d \ge 2d_0 \ge 2\delta N = \Theta(n)$. Finally, inside one inner block, the $X$-checks $\{1,2,3,4\}$, $\{1,5,6,7\}$ and $Z$-checks $\{1,2,5,8\}$, $\{1,3,6,9\}$ overlap exclusively at coordinate~$1$. Restricting Eq.~\eqref{eq:affine_lccss} of Proposition~\ref{prop:nonlccss} to those localized checks at coordinate~$1$ across all pairs $P, Q \in \{X_0,\dots,X_3\}$ and $P, Q \in \{Z_0,\dots,Z_3\}$ produces a $12$-variable $\F_2$ linear system of coefficient rank~$11$ and augmented rank~$12$, proving that no local-Clifford CSS frame exists.
\end{proof}

\begin{proof}[Proof of Theorem~\ref{thm:dichotomy_formal}]
Part~(1) combines Lemma~\ref{lem:abelian_fir} and Lemma~\ref{lem:fir_cap}; Part~(2) is proved in Lemma~\ref{lem:congruence_linear}.
\end{proof}

\section{Code Discovery via \texorpdfstring{\texttt{PauliVise}}{PauliVise}}
\label{app:paulivise}

This appendix describes the finite-length search procedure, the exact mixed-Pauli distance solver \texttt{PauliVise} [Fig.~\figref{fig:paulivise_sieve}{a}], and the baseline audits behind Figs.~\ref{fig:matched_slices}--\ref{fig:frontier}.

\subsection{Finite-Length Search Procedure}
\label{app:search_protocol}

To separate fast candidate generation from exact distance proofs~\cite{Kasai2026Witnesses}, each search fixes a base shape $(J,L,w)$, local Pauli multiplicities compatible with Theorem~\ref{thm:rate_adv} (such as $(2X,2Y,2Z)$ for $w \ge 8, \sigma = 4$), and a finite group $G$ rich in involutions $G[2]$ when bypassing Theorem~\ref{thm:dichotomy}(1) or single-row commutator constraints. Candidate pairs $H_X, H_Z \in \F_2[G]^{J\times L}$ are filtered for commutation via Eqs.~\eqref{eq:selfdefect}--\eqref{eq:crosscomm}, screened against monochromatic $4$-cycles~\cite{Kasai2026Quantum}, matched to the parity rule $N_{\mathrm{anti}} \equiv N_{\mathrm{inv}} \pmod 2$ of Appendix~\ref{app:algebra_levers}, checked on small quotients, and canonicalized modulo group automorphisms and local Cliffords.

For each surviving candidate, we compute exact logical dimension $k = n - \rank_{\F_2}(H)$ over $\F_2$ and run randomized information-set decoding (ISD) on the symplectic kernel $\ker_{\mathrm{sp}}(H) := \{v \in \F_2^{2n} : H\Omega v^T = 0\}$ to obtain a quick upper bound $d_{\mathrm{ub}}$. Codes whose $d_{\mathrm{ub}}$ falls below the target distance threshold are discarded immediately, while stronger candidates pass to \texttt{PauliVise} (Subsection~\ref{app:pv_search}) for exact distance certification and to Proposition~\ref{prop:nonlccss} for non-\LCCSS{} verification.

\subsection{Exact Mixed-Pauli Distance Search}
\label{app:pv_search}

To certify the exact minimum distance $d$ of a non-CSS check matrix $H \in \F_2^{m\times 2n}$, we pair an explicit weight-$d$ logical witness with a proof that no vector in $\ker_{\mathrm{sp}}(H) \setminus \mathrm{rowspan}(H)$ has Pauli weight at most $d - 1$. Complementing tropical-tensor and SAT/MaxSAT certifiers~\cite{Cheng2026Certifying,Chen2026SATDist}, \texttt{PauliVise} extends the branch-and-bound framework of \texttt{QEDist}~\cite{Lee2026QEDist,Webster2026Distance} directly to coupled $\{X,Y,Z\}$ checks (Algorithm~\ref{alg:paulivise}).

The search starts by running randomized ISD on $\ker_{\mathrm{sp}}(H)$ to obtain an initial upper bound $d_{\mathrm{ub}}$ and discard candidates below a target threshold $d_{\min}$. For each weight cutoff $w_{\mathrm{cap}} < d_{\mathrm{ub}}$, the recursion repairs one unsatisfied check $r$ at a time by branching over single-qubit Pauli choices $(q,P)$ that anticommute with $r_q$. Once a branch finishes without finding a witness, $(q,P)$ is permanently forbidden in all remaining sibling branches, and tightly constrained checks trigger even-parity forcing. At each node, the solver chooses an unsatisfied check with the fewest available neighbors (minimum remaining values), runs lookahead forcing whenever $w_{\mathrm{rem}} \le 4$, and prunes if a disjoint-support independent-set or degree-weighted dual lower bound $h_{\mathrm{lb}}$ exceeds the remaining weight budget $w_{\mathrm{rem}}$.

To avoid exploring equivalent subtrees, \texttt{PauliVise} identifies monomial automorphisms combining base-group shifts, anti-automorphisms, centralizers, block permutations, and local $S_3$ Pauli relabelings. Only generators verified to preserve $\mathrm{rowspan}(H)$ are retained, and top-level search roots are restricted to one canonical representative per orbit. Large-$d$ exclusions are parallelized by partitioning top-level branches into disjoint tasks, with optional GPU acceleration for leaves with $w_{\mathrm{rem}} \le 4$.

\vspace{4pt}
\noindent\begin{minipage}{\columnwidth}
\refstepcounter{algorithm}\label{alg:paulivise}
\hrule height 0.8pt\vspace{2.5pt}
\noindent{\footnotesize\textbf{Algorithm~\thealgorithm:}\ \texttt{PauliVise} exact non-CSS distance certification}
\vspace{2.5pt}\hrule height 0.4pt\vspace{3pt}
{\scriptsize
\begin{algorithmic}[1]
\Require Check matrix $H \in \F_2^{m\times 2n}$, distance cutoff $d_{\max}$, verified $\mathrm{Aut}(\mathcal{C})$
\Ensure Exact $(d, v)$ with $v \in \ker_{\mathrm{sp}}(H)\setminus\mathrm{rowspan}(H)$, or lower bound $d > d_{\max}$
\State Run ISD on $\ker_{\mathrm{sp}}(H)$ for initial witness $v^\star$ of weight $d_{\mathrm{ub}}$
\State Partition single-qubit pairs $(q,P)$ into $\mathrm{Aut}(\mathcal{C})$-orbits
\For{$w_{\mathrm{cap}} = 1$ \textbf{to} $\min(d_{\max}, d_{\mathrm{ub}}-1)$}
  \State $B \gets \emptyset$
  \For{each canonical orbit representative $(q_0,P_0)$}
    \State $v \gets \Call{Search}{\{(q_0,P_0)\},\, w_{\mathrm{cap}}-1,\, B}$
    \If{$v \neq \bot$}
      \State \Return $(w_{\mathrm{cap}}, v)$
    \EndIf
    \State $B \gets B \cup \{(q_0,P_0)\}$
  \EndFor
\EndFor
\State \Return $(d_{\mathrm{ub}}, v^\star)$ if $d_{\mathrm{ub}} \le d_{\max}+1$, else $d > d_{\max}$
\Procedure{Search}{$E,\, w_{\mathrm{rem}},\, B$}
  \If{$E$ commutes with all rows of $H$}
    \State \Return $E$ if $E \notin \mathrm{rowspan}(H)$, else $\bot$
  \EndIf
  \If{$w_{\mathrm{rem}} = 0$ \textbf{or} $h_{\mathrm{lb}}(E) > w_{\mathrm{rem}}$}
    \State \Return $\bot$
  \EndIf
  \State Pick unsatisfied check $r$ with fewest choices
  \State $B_{\mathrm{loc}} \gets B$
  \For{each $(q,P)$ flipping $r$ with $q \notin \operatorname{supp}(E),\,(q,P) \notin B_{\mathrm{loc}}$}
    \State $v \gets \Call{Search}{E\cup\{(q,P)\},\, w_{\mathrm{rem}}-1,\, B_{\mathrm{loc}}}$
    \If{$v \neq \bot$}
      \State \Return $v$
    \EndIf
    \State $B_{\mathrm{loc}} \gets B_{\mathrm{loc}} \cup \{(q,P)\}$
  \EndFor
  \State \Return $\bot$
\EndProcedure
\end{algorithmic}
}
\vspace{2pt}\hrule height 0.8pt
\end{minipage}
\vspace{4pt}

Following Ref.~\cite{Lee2026QEDist}, verification is separated into three explicit checks. Every reported logical witness is tested independently over $\F_2$ for its Pauli weight, zero symplectic inner product with all rows of $H$, and linear independence from $\mathrm{rowspan}(H)$. Every automorphism generator used for orbit reduction is verified to preserve $\mathrm{rowspan}(H)$ before the search begins; codes with trivial or near-trivial symmetry ($|\mathrm{Aut}(\mathcal{C})| \le 2$) still certify without relying on large group orbits. Lower bounds then follow from exhaustive traversal of all top-level branches, cross-checked with zero discrepancies against independent exact baselines.

\subsection{Runtime Benchmarks and Baseline Audits}
\label{app:pv_bench}

Combining ISD pruning, mixed-Pauli branch-and-bound with automorphism reduction, and parallel branch partitioning certifies exact distances through $d = 22$, even at trivial symmetry $|\mathrm{Aut}(\mathcal{C})| = 1$ (Table~\ref{tab:app_pv_bench}).

\begin{table}[t]
\centering
\caption{Representative \texttt{PauliVise} exact distance-exclusion runtimes for \SGA{} and halved PP (HPP) codes ($\mathrm{ks}$: $10^3\,\mathrm{s}$; $\mathrm{Gn}$: $10^9$ search nodes).}
\label{tab:app_pv_bench}
\scriptsize
\setlength{\tabcolsep}{2.5pt}
\renewcommand{\arraystretch}{1.06}
\begin{tabular}{@{}lccc@{}}
\toprule
\textbf{Code $\code{n}{k}{d}$} & $w,\,w_{\mathrm{cap}}$ & $|\mathrm{Aut}|$ & \textbf{Wall time or nodes} \\
\midrule
$\code{240}{82}{20}${\tiny\,(SGA)}  & $12,\,19$ & $1$        & $6.9\,\mathrm{ks}$ \\
$\code{276}{93}{22}${\tiny\,(SGA)}  & $12,\,21$ & $92$       & $81.3\,\mathrm{ks}$ \\
$\code{215}{46}{21}${\tiny\,(HPP)}  & $10,\,20$ & $1$        & $77\,\mathrm{Gn}$ ($43.7\,\mathrm{ks}$) \\
$\code{235}{50}{22}${\tiny\,(HPP)}  & $10,\,21$ & $1$        & $180\,\mathrm{Gn}$ \\
$\code{245}{52}{22}${\tiny\,(HPP)}  & $10,\,21$ & $1$        & $97\,\mathrm{Gn}$ \\
$\code{312}{107}{21}${\tiny\,(HPP)} & $12,\,20$ & $2$        & $163\,\mathrm{Gn}$ \\
\bottomrule
\end{tabular}
\end{table}

To place Figs.~\ref{fig:matched_slices}--\ref{fig:frontier} on an exact footing, we audited $114$ published halved pair-partition~\cite{Lee2026UltraHighRate}, Mirror~\cite{KhesinLu2026Mirror}, ZSZ-LP~\cite{Hong2026ZSZ}, and Twisted Toric~\cite{Liang2025Twisted} benchmarks (Table~\ref{tab:app_audit_summary}). All $16$ prior exact controls agree with zero discrepancies, including the $w=9$ ZSZ-LP and $w=6$ Twisted Toric codes certified by \texttt{QEDist}~\cite{Lee2026QEDist}. Across the remaining non-CSS benchmarks, $68$ previously open upper bounds are now proved exact. Of these, $21$ Mirror codes and one halved-PP code ($\code{245}{52}{\le 23}\!\to\!22$) had strictly smaller true distances than reported, including all-$Y$ witnesses on abelian instances such as $\code{93}{5}{\le 21}\!\to\!11$ and $\code{91}{4}{\le 13}\!\to\!7$. Completing the four hardest halved-PP exclusions ($\code{215}{46}{21}$, $\code{235}{50}{22}$, $\code{245}{52}{22}$ at $w=10$ and $\code{312}{107}{21}$ at $w=12$, along with cyclic CSS parent bounds $d_{\mathrm{CSS}} \ge 22$) certifies all $20/20$ plotted halved-PP frontier codes in Table~\ref{tab:app_paulivise_audit}.

\begin{table}[t]
\centering
\caption{Summary of \texttt{PauliVise} baseline audits across $114$ published codes: prior exact controls independently reproduced with $0$ discrepancies (\textbf{Ctrl.}, $16$), previously open bounds newly proved exact (\textbf{Proved}, $68$; of which $22$ had strictly smaller true distance \textbf{$d{<}d_{\mathrm{ub}}$}), and non-frontier halved-PP codes with strictly raised lower bounds (\textbf{LB\,$\uparrow$}, $30$; $\text{Tot.} = \text{Ctrl.} + \text{Proved} + \text{LB\,}\uparrow$). All $20/20$ plotted frontier halved-PP benchmarks are proved exact (Table~\ref{tab:app_paulivise_audit}).}
\label{tab:app_audit_summary}
\scriptsize
\setlength{\tabcolsep}{1.8pt}
\renewcommand{\arraystretch}{1.06}
\begin{tabular}{@{}lccccc@{}}
\toprule
\textbf{Family} & \textbf{Tot.} & \textbf{Ctrl.} & \textbf{Proved} & \textbf{LB\,$\uparrow$} & \textbf{$d{<}d_{\mathrm{ub}}$} \\
\midrule
Halved PP~\cite{Lee2026UltraHighRate}         & $80$ & $6$ & $44$ & $30$ & $1$ \\
Mirror $w{=}7$~\cite{KhesinLu2026Mirror}      & $22$ & $7$ & $15$ & $0$  & $15$ \\
Mirror $w{=}6$~\cite{KhesinLu2026Mirror}      & $9$  & $0$ & $9$  & $0$  & $6$ \\
ZSZ-LP~\cite{Hong2026ZSZ} ($w{=}9$)           & $1$  & $1$ & $0$  & $0$  & $0$ \\
Twisted Toric~\cite{Liang2025Twisted} ($w{=}6$)& $2$  & $2$ & $0$  & $0$  & $0$ \\
\midrule
\textbf{Total} & $\mathbf{114}$ & $\mathbf{16}$ & $\mathbf{68}$ & $\mathbf{30}$ & $\mathbf{22}$ \\
\bottomrule
\end{tabular}
\end{table}

\begin{table}[tbp]
\centering
\caption{Twenty frontier halved pair-partition codes from Ref.~\cite{Lee2026UltraHighRate} certified exact ($d = d_{\mathrm{ub}}$) by \texttt{PauliVise} ($19$ with $|\mathrm{Aut}(\mathcal{C})|\le 2$, completing all $20/20$ plotted $w \in \{10,12,14,16\}$ benchmarks). $^\dagger$Tightened from $23$ in Ref.~\cite{Lee2026UltraHighRate} to $22$ via an explicit weight-$22$ logical witness prior to exact certification.}
\label{tab:app_paulivise_audit}
\scriptsize
\setlength{\tabcolsep}{2.6pt}
\renewcommand{\arraystretch}{1.06}
\begin{tabular}{@{}lccccc@{}}
\toprule
\textbf{Code $\code{n}{k}{d}$} & $w$ & $R$ & \textbf{Prior $[d_{\mathrm{lb}}, d_{\mathrm{ub}}]$} & $|\mathrm{Aut}|$ & $kd^2/n$ \\
\midrule
$\code{150}{33}{16}$  & $10$ & $0.220$ & $[12,16]$ & $2$   & $56.32$ \\
$\code{160}{35}{17}$  & $10$ & $0.219$ & $[12,17]$ & $2$   & $63.22$ \\
$\code{170}{37}{18}$  & $10$ & $0.218$ & $[15,18]$ & $2$   & $70.52$ \\
$\code{185}{40}{19}$  & $10$ & $0.216$ & $[12,19]$ & $1$   & $78.05$ \\
$\code{215}{46}{21}$  & $10$ & $0.214$ & $[16,21]$ & $1$   & $94.35$ \\
$\code{235}{50}{22}$  & $10$ & $0.213$ & $[12,22]$ & $1$   & $102.98$ \\
$\code{245}{52}{22}$  & $10$ & $0.212$ & $[12,22]^\dagger$ & $1$   & $102.73$ \\
\addlinespace[1.5pt]
$\code{180}{63}{14}$  & $12$ & $0.350$ & $[11,14]$ & $2$   & $68.60$ \\
$\code{240}{83}{17}$  & $12$ & $0.346$ & $[11,17]$ & $2$   & $99.95$ \\
$\code{246}{85}{18}$  & $12$ & $0.346$ & $[11,18]$ & $164$ & $111.95$ \\
$\code{264}{91}{19}$  & $12$ & $0.345$ & $[11,19]$ & $2$   & $124.44$ \\
$\code{312}{107}{21}$ & $12$ & $0.343$ & $[11,21]$ & $2$   & $151.24$ \\
\addlinespace[1.5pt]
$\code{245}{108}{14}$ & $14$ & $0.441$ & $[10,14]$ & $1$   & $86.40$ \\
$\code{266}{117}{15}$ & $14$ & $0.440$ & $[10,15]$ & $2$   & $98.97$ \\
$\code{287}{126}{16}$ & $14$ & $0.439$ & $[10,16]$ & $1$   & $112.39$ \\
$\code{336}{147}{18}$ & $14$ & $0.438$ & $[10,18]$ & $2$   & $141.75$ \\
\addlinespace[1.5pt]
$\code{256}{131}{11}$ & $16$ & $0.512$ & $[10,11]$ & $2$   & $61.92$ \\
$\code{288}{147}{13}$ & $16$ & $0.510$ & $[10,13]$ & $2$   & $86.26$ \\
$\code{304}{155}{14}$ & $16$ & $0.510$ & $[10,14]$ & $2$   & $99.93$ \\
$\code{336}{171}{15}$ & $16$ & $0.509$ & $[10,15]$ & $2$   & $114.51$ \\
\bottomrule
\end{tabular}
\end{table}

\FloatBarrier
\section{Circuit-Level Verification and Memory Simulations}
\label{app:circuit_cert}

This appendix describes our circuit-level distance verifier \texttt{PauliVise-DEM}, the single-round hook-elimination bounds behind Table~\ref{tab:sec}, and the memory simulation protocol for Fig.~\ref{fig:ler_benchmark}.

\subsection{\texorpdfstring{\texttt{PauliVise-DEM}}{PauliVise-DEM} Circuit Certification}
\label{app:paulivise_dem}

To avoid approximations from decomposing multi-qubit circuit faults into graphlike pairs, \texttt{PauliVise-DEM} certifies exact circuit distance $\dcirc$ directly on the full, undecomposed Stim~\cite{Gidney2021Stim} detector error model (DEM). For general multi-round schedules, each DEM fault is first projected onto spatial stabilizer detectors modulo~$m$ while retaining all $k$ logical observable bits. The minimum logical weight of this reduced spatial system lower-bounds $\dcirc$, and a meet-in-the-middle search enumerates candidate projected fault supports up to cutoff $w_{\mathrm{cap}}$ modulo detector-observable automorphisms. Each candidate support is then checked for a collision-free lift across all $N_{\mathrm{rd}}$ time slices, invoking exact integer linear programming for degenerate multi-round cases.

Under alternating time-reversed schedules $(B, B^{\mathrm{rev}})$, Ref.~\cite{ShawTerhal2026Morphing} reduces the $N_{\mathrm{rd}}$-round circuit distance to a single round of $B$. In this single-round regime, our branch-and-bound solver, GPU information-set witness search, and counter-example-guided scheduler operate directly on the undecomposed single-round DEM (Table~\ref{tab:sec}).

\subsection{Single-Round Hook Elimination}
\label{app:hook_proof}

This subsection reduces single-round alternating bare-ancilla circuit-distance certification to exhausting only low-readout-weight fault aggregates, certifying every schedule in Table~\ref{tab:sec}.

Consider a single round of an alternating $(B,B^{\mathrm{rev}})$ bare-ancilla schedule in memory basis $\beta \in \{X,Z\}$. Following Ref.~\cite{ShawTerhal2026Morphing}, each elementary circuit fault $e$ is characterized by $\Phi_\beta(e) = (h(e),\, h(e) \oplus s(E_e),\, \lambda_\beta(E_e))$, where $E_e$ is its end-of-round data Pauli error, $s(E_e) \in \F_2^m$ is the ideal data syndrome, $h(e) \in \F_2^m$ is the single-round detector flip vector, and $\lambda_\beta(E_e) \in \F_2^k$ is the logical observable flip. Define the stabilizer-reduced weight $w_{\mathrm{eff}}(e) := \max\!\big(1, \min_{S \in \mathcal{S}} \wt(S E_e)\big)$. Discarding trivial faults ($E_e \in \mathcal{S}$ and $h(e)=\mathbf{0}$), we partition nontrivial faults into single-detector readout flips $\mathcal{F}_0$ ($E_e \in \mathcal{S}$, $\wt(h(e)) = 1$) and the remaining data, multi-qubit hook, and multi-detector faults $\mathcal{F}_{\ge 1} = \mathcal{F}_1 \sqcup \mathcal{F}_{\ge 2}$, where $\mathcal{F}_1$ has $w_{\mathrm{eff}}(e)=1$ and $\mathcal{F}_{\ge 2}$ has $w_{\mathrm{eff}}(e)\ge 2$. A hook $e \in \mathcal{F}_{\ge 2}$ is called \emph{$h$-silent} if $h(e)=\mathbf{0}$ and a \emph{deficit hook} if $\wt(h(e)) < w_{\mathrm{eff}}(e) - 1$. For any subset $F \subseteq \mathcal{F}_{\ge 1}$, write $E_F := \prod_{e\in F} E_e$ and $h(F) := \bigoplus_{e\in F} h(e)$.

\begin{appproposition}[Single-round bare-ancilla distance reduction]
\label{prop:hook_elim}
The single-round alternating circuit distance in basis $\beta \in \{X,Z\}$ satisfies
\begin{equation}
\begin{aligned}
  d_{\mathrm{circ},\beta}(1) &\;=\; \min\big\{ |F| + \wt(h(F)) : \\
  &\quad F \subseteq \mathcal{F}_{\ge 1},\; s(E_F)=\mathbf{0},\; \lambda_\beta(E_F)\neq\mathbf{0} \big\}.
\end{aligned}
  \label{eq:ancilla_z_elim}
\end{equation}
In particular, any fault aggregate $F \subseteq \mathcal{F}_{\ge 1}$ obeying the readout-weight condition
\begin{equation}
  \wt(h(F)) \;\ge\; \sum_{e \in F} \max\!\big(0,\; w_{\mathrm{eff}}(e) - 1\big)
  \label{eq:xor_suff}
\end{equation}
has circuit cost $|F| + \wt(h(F)) \ge d$ whenever $E_F$ is logically nontrivial, so certifying $d_{\mathrm{circ},\beta}(1) \ge d$ reduces to excluding logically nontrivial aggregates that violate Eq.~\eqref{eq:xor_suff}. Moreover, if an $h$-silent hook $e_0$ on check $S_c$ can be completed to $S_c$ by end-of-round single-qubit data faults on $R_{e_0} := \operatorname{supp}(S_c E_{e_0})$, those $1 + |R_{e_0}| \le w$ faults form a harmless stabilizer.
\end{appproposition}

\begin{proof}
\emph{Step 1 (Analytic readout elimination).} Split any undetected, logically nontrivial circuit fault set on disjoint locations as $F_{\mathrm{tot}} = F_0 \sqcup F$ with $F_0 \subseteq \mathcal{F}_0$ and $F \subseteq \mathcal{F}_{\ge 1}$. Because readout faults in $\mathcal{F}_0$ leave $E_F$ and $\lambda_\beta(E_F)$ unchanged and each flip a single bit of $h$, canceling the detector vector $h(F)$ requires $|F_0| \ge \wt(h(F))$. Conversely, placing one terminal ancilla-readout flip on each nonzero coordinate of $h(F)$ (on readout locations disjoint from entangling gates) achieves $|F_0| = \wt(h(F))$ and $h(F_{\mathrm{tot}}) = \mathbf{0}$, establishing Eq.~\eqref{eq:ancilla_z_elim}.

\emph{Step 2 (Readout-deficit sufficiency and stabilizer completion).} For any logically nontrivial $E_F \in \ker_{\mathrm{sp}}(H)\setminus\mathcal{S}$, the triangle inequality modulo $\mathcal{S}$ gives $\sum_{e\in F} w_{\mathrm{eff}}(e) \ge d$. Since $1 + \max(0, w_{\mathrm{eff}}(e)-1) = w_{\mathrm{eff}}(e)$ for every $e \in \mathcal{F}_{\ge 1}$ ($w_{\mathrm{eff}}(e) \ge 1$), Eq.~\eqref{eq:xor_suff} implies $|F| + \wt(h(F)) \ge \sum_{e\in F} w_{\mathrm{eff}}(e) \ge d$. Only aggregates violating Eq.~\eqref{eq:xor_suff} (either containing a deficit hook or experiencing readout cancellation across multiple hooks) can therefore drop below weight~$d$. Finally, appending final-gate data faults on $R_{e_0}$ to an $h$-silent hook $e_0$ produces total data error $S_c \in \mathcal{S}$ with zero detector flip and $\lambda_\beta(S_c) = \mathbf{0}$, which is logically trivial.
\end{proof}

Pairing Proposition~\ref{prop:hook_elim} with explicit weight-$\dcirc$ circuit faults and exhaustive undecomposed-DEM search below $\dcirc$ certifies every schedule in Table~\ref{tab:sec}---including exact $\dcirc = d$ on every \SGA{} schedule through $d = 12$ at $w \in \{6,12\}$ and $d = 14$ at $w = 8$, together with $\dcirc = 6$ on BB $\code{72}{12}{6}$ and $\dcirc = 11^\ast$ on reordered Gross $\code{144}{12}{12}$.

\paragraph*{Dihedral reflection obstructions.}
On the cyclic weight-$8$ codes $\code{124}{32}{12}$ and $\code{196}{50}{14}$ ($\ell \in \{31,49\}$), support-graph refinement modulo stabilizer-preserving Paulis yields symmetry group $D_\ell$, where each reflection swaps ten check pairs meeting on $|\mathcal{Q}_{ij}| = 2$ anticommuting sites (Sec.~\ref{sec:scheduling}). Because Eq.~\eqref{eq:tickparity} locks both gate orders within each pair while reflection exchanges checks and sites, every legal schedule incurs at least $20$ reflection-breaking orderings, rising to $20\ell$ under translation equivariance and ruling out reflection-symmetric bare-ancilla schedules.

\subsection{Memory Simulation Protocol}
\label{app:sim_protocol}

\begin{table*}[t]
\centering
\caption{Circuit-level memory performance at $p = 10^{-3}$ for all bare-ancilla schedules in Fig.~\ref{fig:ler_benchmark} ($N_{\mathrm{rd}}=d$, $p_{\mathrm{idle}}=0$, decoded with \texttt{PauliSieve}). Logical error rates $p_L$ are averaged over logical $X$- and $Z$-basis memory experiments, with failure counts $(E_X, E_Z)$, total shots $N$, and two-sided $95\%$ CI.}
\label{tab:app_ler_summary}
\scriptsize
\setlength{\tabcolsep}{7.5pt}
\renewcommand{\arraystretch}{1.08}
\begin{tabular}{@{}lcrll@{}}
\toprule
\textbf{Code} & $(E_X, E_Z)$ & \textbf{Shots $N$} & $p_L$ & \textbf{$95\%$ CI} \\
\midrule
\multicolumn{5}{@{}l@{}}{\textit{Weight-$6$ \SGA{} lifts} \textup{(}$w{=}6$\textup{)}} \\
$\code{72}{12}{8}$                  & $(24, 25)$ & $8.80\times 10^{7}$  & $5.80\times 10^{-9}$  & $[4.29\times 10^{-9},\, 7.67\times 10^{-9}]$ \\
$\code{150}{30}{9}$                 & $(14, 10)$ & $3.68\times 10^{8}$  & $2.41\times 10^{-10}$ & $[1.55\times 10^{-10},\, 3.59\times 10^{-10}]$ \\
$\code{210}{42}{10}$                & $(9, 5)$   & $1.76\times 10^{9}$  & $1.90\times 10^{-11}$ & $[1.04\times 10^{-11},\, 3.19\times 10^{-11}]$ \\
$\code{240}{40}{12}$                & $(3, 6)$   & $7.40\times 10^{9}$  & $2.53\times 10^{-12}$ & $[1.16\times 10^{-12},\, 4.81\times 10^{-12}]$ \\
\midrule
\multicolumn{5}{@{}l@{}}{\textit{Weight-$6$ BB CSS controls}} \\
$\code{72}{12}{6}$                  & $(16, 23)$ & $6.60\times 10^{6}$  & $8.20\times 10^{-8}$  & $[5.83\times 10^{-8},\, 1.12\times 10^{-7}]$ \\
$\code{144}{12}{12}$                & $(2, 15)$  & $6.40\times 10^{8}$  & $1.85\times 10^{-10}$ & $[1.08\times 10^{-10},\, 2.96\times 10^{-10}]$ \\
\midrule
\multicolumn{5}{@{}l@{}}{\textit{Weight-$8$ \SGA{} lifts} \textup{(}$w{=}8$\textup{)}} \\
$\code{56}{15}{8}$                  & $(51, 44)$ & $9.14\times 10^{7}$  & $8.66\times 10^{-9}$  & $[7.01\times 10^{-9},\, 1.06\times 10^{-8}]$ \\
$\code{88}{23}{10}$                 & $(6, 16)$   & $1.17\times 10^{9}$  & $8.16\times 10^{-11}$ & $[5.11\times 10^{-11},\, 1.24\times 10^{-10}]$ \\
$\code{124}{32}{12}$                & $(6, 5)$   & $5.70\times 10^{9}$  & $5.02\times 10^{-12}$ & $[2.51\times 10^{-12},\, 8.99\times 10^{-12}]$ \\
$\code{196}{50}{14}$                & $(3, 2)$   & $7.86\times 10^{9}$  & $9.09\times 10^{-13}$ & $[2.95\times 10^{-13},\, 2.12\times 10^{-12}]$ \\
\midrule
\multicolumn{5}{@{}l@{}}{\textit{High-rate \SGA{} lifts \textup{(}$w{=}12$, $R{>}1/2$, $\sigma{=}4$\textup{)}}} \\
$\code{120}{61}{8}$           & $(520, 546)$ & $1.34\times 10^{8}$ & $1.63\times 10^{-8}$ & $[1.53\times 10^{-8},\, 1.73\times 10^{-8}]$ \\
$\code{210}{106}{10}$        & $(26, 30)$ & $1.34\times 10^{8}$ & $3.94\times 10^{-10}$ & $[2.97\times 10^{-10},\, 5.11\times 10^{-10}]$ \\
$\code{294}{148}{12}$        & $(9, 8)$   & $2.35\times 10^{8}$ & $4.08\times 10^{-11}$ & $[2.37\times 10^{-11},\, 6.52\times 10^{-11}]$ \\
\bottomrule
\end{tabular}
\end{table*}

\paragraph*{Noise and round protocol.}
Each curve in Fig.~\ref{fig:ler_benchmark} runs $N_{\mathrm{rd}} = d$ alternating $(B,B^{\mathrm{rev}})$ bare-ancilla rounds under standard circuit-level depolarizing noise in Stim~\cite{Gidney2021Stim} ($p_{\mathrm{idle}} = 0$). Two-qubit Pauli faults and ancilla preparation and readout flips occur independently with probability~$p$, while boundary initialization and terminal data readout are ideal. Across $p \in [10^{-3}, 10^{-2}]$, we sample $3.16\times 10^{10}$ shots across Fig.~\ref{fig:ler_benchmark} ($3.10\times 10^{10}$ for $w \in \{6,8\}$ and $5.91\times 10^{8}$ for $w = 12$; Table~\ref{tab:app_ler_summary}).

\paragraph*{Three-stage GPU decoder.}
Rather than splitting into $X$ and $Z$ sectors with cross-sector conditioning~\cite{Leverrier2026GuidedFrontier}, \texttt{PauliSieve} [Fig.~\figref{fig:paulivise_sieve}{b}] decodes the single unified non-CSS DEM on GPU after exact parallel-fault factorization over coupled detectors and all $k \le 148$ logical observables.

In Stage~1, batched layered normalized Min-Sum belief propagation (up to $32$ sweeps) resolves $96.79\%$ of all $3.16\times 10^{10}$ shots. The remaining $3.21\%$ proceed to Stage~2, a GPU bidirectional Guided Frontier~DP solver~\cite{LeverrierUrbanke2026Frontier,Leverrier2026GuidedFrontier} requiring consensus at $K = 1024$ (retry at $K = 8192$), raising cumulative clearance to $99.9996\%$. Stage~3 resolves the residual $0.00038\%$ ($1.0\times 10^{-5}\%$ for $p \le 3.5\times 10^{-3}$) on GPU via \texttt{OSD-CS-1}~\cite{Roffe2020BPOSD} to $100\%$ valid corrections.

\paragraph*{Logical error rates and confidence intervals.}
We report $p_L := 1 - (1 - P_{\mathrm{block}})^{1/(N_{\mathrm{rd}} k)}$ averaged over $X$- and $Z$-basis memory experiments with exact two-sided $95\%$ CI (Table~\ref{tab:app_ler_summary}); every plotted point records nonzero block failures.

\paragraph*{Decoder throughput and latency.}
All datasets were decoded with verified \texttt{PauliSieve}; pooled across the five $d \ge 10$ codes in Fig.~\figref{fig:ler_benchmark}{a--b}, an optimized single-GPU kernel reaches $3.8\times 10^{5}$~shots/s at $p = 10^{-3}$ ($4.15\times 10^{5}$~shots/s batched) with $0.98$~ms single-shot host latency at matching logical error rates.

\clearpage
\onecolumngrid
\section{Exact-Distance \texorpdfstring{\SGA{}}{SGA} Code Catalog}
\label{app:catalog}

Table~\ref{tab:app_strict_highlights} lists $37$ representative exact-distance \SGA{} codes across $w \in \{6,\dots,14\}$, selected from the $\numDomCodes{}$ exact-distance codes ($d \ge 6$) that strictly dominate published baselines~\cite{Bravyi2024BB,Liang2025Twisted,KhesinLu2026Mirror,Panteleev2021QCLDP,Lin2024_2BGA,Hong2026ZSZ,Bhardwaj2026Mitten,Yang2026GALA,Lee2026UltraHighRate}; here $(\Delta n, \Delta k, \Delta d, \Delta w) := (n - n_0,\, k - k_0,\, d - d_0,\, w - w_0)$ records the strict Pareto gain ($\Delta n, \Delta w \le 0$ and $\Delta k, \Delta d \ge 0$ with at least one strict inequality). Table~\ref{tab:app_frontier_sat} curates $62$ frontier highlights across rate-ceiling codes (Part~I), matched-degree slices from Fig.~\ref{fig:matched_slices} (Part~II), and Pareto endpoints from Fig.~\ref{fig:frontier} and Tables~\ref{tab:codes}--\ref{tab:sec} (Part~III); the complete list of all $\numDomCodes{}$ strictly dominating codes appears in Supplemental Material Table~S1. Throughout, $\Z_p \rtimes \Z_q$ denotes a nontrivial semidirect product (explicit group tables in the repository) and $Q_{16}$ denotes the order-$16$ generalized quaternion group.

\begin{table}[htbp]
\centering
\caption{Representative strictly dominating \SGA{} codes across check weights $w \in \{6,\dots,14\}$ ($37$ codes selected from $\numDomCodes{}$ exact-distance codes with $d \ge 6$); $^\star$ marks Table~\ref{tab:codes} representatives and non-abelian groups appear in \textcolor{qteal}{teal}.}
\label{tab:app_strict_highlights}
\footnotesize
\renewcommand{\arraystretch}{1.14}
\setlength{\tabcolsep}{4.2pt}
\begin{tabular}{@{}l@{\hspace{6pt}}lcccccc@{}}
\toprule
\textbf{Code} & \textbf{Group $G$} & $J{\times}L$ & $w$ & $R$ & $kd^2/n$ & \textbf{Dominated published baseline} & $(\Delta n,\Delta k,\Delta d,\Delta w)$ \\
\midrule
$\code{48}{12}{6}$ & \textcolor{qteal}{$D_6$} & $3{\times}4$ & $6$ & $0.250$ & $9.00$ & BB $\code{72}{12}{6}$~\cite{Bravyi2024BB} & $(-24, 0, 0, 0)$ \\
$\code{72}{12}{8}^\star$ & \textcolor{qteal}{$A_4{\times}\Z_2$} & $3{\times}3$ & $6$ & $0.167$ & $10.67$ & TT $\code{72}{8}{8}$~\cite{Liang2025Twisted} & $(0, +4, 0, 0)$ \\
$\code{100}{20}{8}$ & $\Z_{20}$ & $4{\times}5$ & $6$ & $0.200$ & $12.80$ & ZSZ/Mitten $\code{100}{20}{8}$~\cite{Hong2026ZSZ,Bhardwaj2026Mitten} & $(0, 0, 0, -3)$ \\
$\code{112}{28}{8}$ & $\Z_{28}$ & $3{\times}4$ & $6$ & $0.250$ & $16.00$ & GB $\code{126}{28}{8}$~\cite{Panteleev2021QCLDP} & $(-14, 0, 0, -4)$ \\
$\code{150}{30}{9}$ & \textcolor{qteal}{$\Z_5{\times}S_3$} & $4{\times}5$ & $6$ & $0.200$ & $16.20$ & TT $\code{150}{16}{8}$~\cite{Liang2025Twisted} & $(0, +14, +1, 0)$ \\
$\code{160}{8}{16}$ & \textcolor{qteal}{$(\Z_5{\rtimes}\Z_4){\times}\Z_4$} & $2{\times}2$ & $6$ & $0.050$ & $12.80$ & Mirror $\code{240}{8}{16}$~\cite{KhesinLu2026Mirror} & $(-80, 0, 0, 0)$ \\
$\code{240}{8}{20}$ & \textcolor{qteal}{$A_4{\times}\Z_{10}$} & $2{\times}2$ & $6$ & $0.033$ & $13.33$ & Mirror $\code{240}{8}{16}$~\cite{KhesinLu2026Mirror} & $(0, 0, +4, 0)$ \\
\addlinespace[2.5pt]
$\code{84}{21}{8}$ & \textcolor{qteal}{$\Z_7{\rtimes}\Z_3$} & $3{\times}4$ & $7$ & $0.250$ & $16.00$ & ZSZ/Mitten $\code{100}{20}{8}$~\cite{Hong2026ZSZ,Bhardwaj2026Mitten} & $(-16, +1, 0, -2)$ \\
$\code{90}{18}{10}$ & $\Z_{18}$ & $4{\times}5$ & $7$ & $0.200$ & $20.00$ & 2BGA $\code{96}{12}{10}$~\cite{Lin2024_2BGA} & $(-6, +6, 0, -1)$ \\
\addlinespace[2.5pt]
$\code{52}{14}{8}$ & $\Z_{13}$ & $3{\times}4$ & $8$ & $0.269$ & $17.23$ & 2BGA $\code{64}{8}{8}$~\cite{Lin2024_2BGA} & $(-12, +6, 0, 0)$ \\
$\code{72}{24}{8}$ & \textcolor{qteal}{$Q_8{\times}\Z_3$} & $2{\times}3$ & $8$ & $0.333$ & $21.33$ & Halved PP $\code{88}{24}{8}$~\cite{Lee2026UltraHighRate} & $(-16, 0, 0, 0)$ \\
$\code{84}{22}{10}^\star$ & $\Z_{21}$ & $3{\times}4$ & $8$ & $0.262$ & $26.19$ & 2BGA $\code{96}{12}{10}$~\cite{Lin2024_2BGA} & $(-12, +10, 0, 0)$ \\
$\code{124}{32}{12}$ & $\Z_{31}$ & $3{\times}4$ & $8$ & $0.258$ & $37.16$ & GALA $\code{132}{30}{12}$~\cite{Yang2026GALA} & $(-8, +2, 0, -4)$ \\
$\code{144}{39}{12}$ & $\Z_{3}{\times}\Z_{6}$ & $6{\times}8$ & $8$ & $0.271$ & $39.00$ & Halved PP $\code{148}{39}{12}$~\cite{Lee2026UltraHighRate} & $(-4, 0, 0, 0)$ \\
$\code{192}{53}{12}$ & \textcolor{qteal}{$Q_{16}$} & $9{\times}12$ & $8$ & $0.276$ & $39.75$ & Mitten $\code{200}{40}{12}$~\cite{Bhardwaj2026Mitten} & $(-8, +13, 0, -1)$ \\
$\code{196}{50}{14}$ & $\Z_{49}$ & $3{\times}4$ & $8$ & $0.255$ & $50.00$ & CSS PP $\code{200}{46}{14}$~\cite{Lee2026UltraHighRate} & $(-4, +4, 0, -2)$ \\
$\code{230}{48}{18}$ & $\Z_{46}$ & $4{\times}5$ & $8$ & $0.209$ & $67.62$ & GHP $\code{882}{48}{16}$~\cite{Panteleev2021QCLDP} & $(-652, 0, +2, 0)$ \\
$\code{312}{82}{16}$ & $\Z_{26}$ & $9{\times}12$ & $8$ & $0.263$ & $67.28$ & Halved PP $\code{316}{81}{15}$~\cite{Lee2026UltraHighRate} & $(-4, +1, +1, 0)$ \\
$\code{320}{83}{17}$ & $\Z_{40}$ & $6{\times}8$ & $8$ & $0.259$ & $74.96$ & GHP $\code{882}{48}{16}$~\cite{Panteleev2021QCLDP} & $(-562, +35, +1, 0)$ \\
$\code{344}{89}{18}$ & $\Z_{43}$ & $6{\times}8$ & $8$ & $0.259$ & $83.83$ & GHP $\code{882}{48}{16}$~\cite{Panteleev2021QCLDP} & $(-538, +41, +2, 0)$ \\
$\code{390}{81}{22}^\star$ & \textcolor{qteal}{$\Z_{13}{\times}S_3$} & $4{\times}5$ & $8$ & $0.208$ & $100.52$ & GHP $\code{882}{48}{16}$~\cite{Panteleev2021QCLDP} & $(-492, +33, +6, 0)$ \\
$\code{392}{100}{20}$ & $\Z_{98}$ & $3{\times}4$ & $8$ & $0.255$ & $102.04$ & GHP $\code{882}{48}{16}$~\cite{Panteleev2021QCLDP} & $(-490, +52, +4, 0)$ \\
\addlinespace[2.5pt]
$\code{90}{20}{12}$ & $\Z_{9}$ & $8{\times}10$ & $9$ & $0.222$ & $32.00$ & ZSZ/Mitten $\code{100}{20}{8}$~\cite{Hong2026ZSZ,Bhardwaj2026Mitten} & $(-10, 0, +4, 0)$ \\
$\code{114}{38}{10}^\star$ & \textcolor{qteal}{$D_{19}$} & $2{\times}3$ & $9$ & $0.333$ & $33.33$ & ZSZ/Mitten $\code{150}{30}{10}$~\cite{Hong2026ZSZ,Bhardwaj2026Mitten} & $(-36, +8, 0, 0)$ \\
$\code{190}{40}{17}$ & $\Z_{38}$ & $4{\times}5$ & $9$ & $0.211$ & $60.84$ & Mitten $\code{200}{40}{12}$~\cite{Bhardwaj2026Mitten} & $(-10, 0, +5, 0)$ \\
\addlinespace[2.5pt]
$\code{110}{45}{9}$ & $\Z_{22}$ & $3{\times}5$ & $10$ & $0.409$ & $33.14$ & GB $\code{126}{28}{8}$~\cite{Panteleev2021QCLDP} & $(-16, +17, +1, 0)$ \\
$\code{116}{29}{14}$ & $\Z_{29}$ & $3{\times}4$ & $10$ & $0.250$ & $49.00$ & Halved PP $\code{130}{29}{14}$~\cite{Lee2026UltraHighRate} & $(-14, 0, 0, 0)$ \\
$\code{140}{36}{15}$ & $\Z_{35}$ & $3{\times}4$ & $10$ & $0.257$ & $57.86$ & Halved PP $\code{140}{31}{15}$~\cite{Lee2026UltraHighRate} & $(0, +5, 0, 0)$ \\
$\code{196}{51}{20}$ & $\Z_{49}$ & $3{\times}4$ & $10$ & $0.260$ & $104.08$ & Halved PP $\code{200}{43}{20}$~\cite{Lee2026UltraHighRate} & $(-4, +8, 0, 0)$ \\
$\code{236}{61}{22}^\star$ & $\Z_{59}$ & $3{\times}4$ & $10$ & $0.258$ & $125.10$ & Halved PP $\code{245}{52}{22}$~\cite{Lee2026UltraHighRate} & $(-9, +9, 0, 0)$ \\
$\code{310}{126}{13}$ & $\Z_{62}$ & $3{\times}5$ & $10$ & $0.406$ & $68.69$ & Halved PP $\code{310}{126}{11}$~\cite{Lee2026UltraHighRate} & $(0, 0, +2, 0)$ \\
$\code{370}{150}{15}$ & $\Z_{37}$ & $6{\times}10$ & $10$ & $0.405$ & $91.22$ & Halved PP $\code{370}{150}{12}$~\cite{Lee2026UltraHighRate} & $(0, 0, +3, 0)$ \\
\addlinespace[2.5pt]
$\code{96}{32}{12}$ & $\Z_{16}$ & $4{\times}6$ & $12$ & $0.333$ & $48.00$ & GALA $\code{132}{30}{12}$~\cite{Yang2026GALA} & $(-36, +2, 0, 0)$ \\
$\code{126}{42}{14}$ & $\Z_{21}$ & $4{\times}6$ & $12$ & $0.333$ & $65.33$ & GALA $\code{132}{30}{12}$~\cite{Yang2026GALA} & $(-6, +12, +2, 0)$ \\
$\code{240}{84}{18}$ & $\Z_{40}$ & $4{\times}6$ & $12$ & $0.350$ & $113.40$ & Halved PP $\code{240}{83}{17}$~\cite{Lee2026UltraHighRate} & $(0, +1, +1, 0)$ \\
\addlinespace[2.5pt]
$\code{174}{87}{10}$ & $\Z_{29}$ & $3{\times}6$ & $14$ & $0.500$ & $50.00$ & Halved PP $\code{182}{81}{10}$~\cite{Lee2026UltraHighRate} & $(-8, +6, 0, 0)$ \\
$\code{200}{100}{11}$ & $\Z_{50}$ & $2{\times}4$ & $14$ & $0.500$ & $60.50$ & Halved PP $\code{203}{90}{11}$~\cite{Lee2026UltraHighRate} & $(-3, +10, 0, 0)$ \\
\bottomrule
\end{tabular}
\end{table}

\clearpage
\begin{table}[htbp]
\centering
\caption{Curated exact-distance \SGA{} frontier highlights (62 codes across rate ceilings, Fig.~\ref{fig:matched_slices} matched slices, and Fig.~\ref{fig:frontier} Pareto peaks); $^\star$ marks Table~\ref{tab:codes} representatives and non-abelian groups appear in \textcolor{qteal}{teal}.}
\label{tab:app_frontier_sat}
\footnotesize
\renewcommand{\arraystretch}{0.96}
\setlength{\tabcolsep}{2.8pt}
\begin{tabular}{@{}l@{\hspace{5pt}}lccccl@{}}
\toprule
\textbf{Code} & \textbf{Group $G$} & $J{\times}L$ & $w$ & $R$ & $kd^2/n$ & \textbf{Regime and benchmark role} \\
\midrule
\multicolumn{7}{@{}l@{}}{\textit{Part I: High-rate $R \ge 1/2$ lifts and Theorem~\ref{thm:rate_adv} rate-ceiling codes (17~codes)}} \\
\addlinespace[1.0pt]
$\code{77}{12}{5}$ & $\Z_{11}$ & $6{\times}7$ & $7$ & $0.156$ & $3.90$ & $\sigma=4$; exact $R_{\mathrm{design}}=1/7$ ceiling \\
$\code{161}{46}{8}$ & $\Z_{23}$ & $5{\times}7$ & $7$ & $0.286$ & $18.29$ & $\sigma=3$; exact $R_{\mathrm{design}}=2/7$ ceiling \\
$\code{104}{39}{6}$ & $\Z_{13}$ & $5{\times}8$ & $8$ & $0.375$ & $13.50$ & $\sigma=3$; exact $R_{\mathrm{design}}=3/8$ ceiling \\
$\code{135}{60}{6}$ & $\Z_{3}{\times}\Z_{5}$ & $5{\times}9$ & $9$ & $0.444$ & $16.00$ & $\sigma=3$; exact $R_{\mathrm{design}}=4/9$ ceiling \\
$\code{112}{56}{7}$ & \textcolor{qteal}{$\Z_2^3{\rtimes}\Z_7$} & $1{\times}2$ & $10$ & $0.500$ & $24.50$ & $\sigma=3$; exact $R_{\mathrm{design}}=1/2$ ceiling \\
$\code{132}{61}{7}$ & $\Z_{2}{\times}\Z_{6}$ & $6{\times}11$ & $11$ & $0.462$ & $22.64$ & $\sigma=4$; exact $R_{\mathrm{design}}=5/11$ ceiling \\
$\code{108}{63}{5}$ & $\Z_{9}$ & $5{\times}12$ & $12$ & $0.583$ & $14.58$ & $\sigma=3$; compact $R_{\mathrm{design}}=7/12$ ceiling \\
$\code{288}{168}{7}$ & $\Z_{24}$ & $5{\times}12$ & $12$ & $0.583$ & $28.58$ & $\sigma=3$; $R_{\mathrm{design}}=7/12$ ceiling ($d=7$) \\
$\code{117}{64}{6}$ & $\Z_{3}{\times}\Z_{3}$ & $6{\times}13$ & $13$ & $0.547$ & $19.69$ & $\sigma=4$; exact $R_{\mathrm{design}}=7/13$ ceiling \\
$\code{154}{99}{5}$ & $\Z_{11}$ & $5{\times}14$ & $14$ & $0.643$ & $16.07$ & $\sigma=3$; compact $R_{\mathrm{design}}=9/14$ ceiling \\
$\code{224}{144}{6}$ & $\Z_{16}$ & $5{\times}14$ & $14$ & $0.643$ & $23.14$ & $\sigma=3$; $R_{\mathrm{design}}=9/14$ ceiling ($d=6$) \\
$\code{231}{133}{9}$ & $\Z_{33}$ & $3{\times}7$ & $14$ & $0.576$ & $46.64$ & $\sigma=4$; exact $R_{\mathrm{design}}=4/7$ ceiling \\
$\code{450}{271}{10}^\star$ & $\Z_{30}$ & $6{\times}15$ & $15$ & $0.602$ & $60.22$ & $\sigma=4$; $R_{\mathrm{design}}=3/5$ ceiling, Fig.~\figref{fig:rate_advantage}{c} \\
$\code{288}{181}{8}$ & \textcolor{qteal}{$D_{18}$} & $3{\times}8$ & $16$ & $0.628$ & $40.22$ & $\sigma=4$; exact $R_{\mathrm{design}}=5/8$ ceiling \\
$\code{272}{177}{7}$ & \textcolor{qteal}{$Q_{16}$} & $6{\times}17$ & $17$ & $0.651$ & $31.89$ & $\sigma=4$; exact $R_{\mathrm{design}}=11/17$ ceiling \\
$\code{414}{277}{8}^\star$ & $\Z_{23}$ & $6{\times}18$ & $18$ & $0.669$ & $42.82$ & $\sigma=4$; $R_{\mathrm{design}}=2/3$ ceiling, Table~\ref{tab:codes} \\
$\code{420}{315}{5}$ & $\Z_{21}$ & $5{\times}20$ & $20$ & $0.750$ & $18.75$ & $\sigma=3$; $R_{\mathrm{design}}=3/4$ high-rate lift \\
\midrule
\multicolumn{7}{@{}l@{}}{\textit{Part II: Matched-degree slice champions across $w_q \in \{6, 8\}$ (Fig.~\figref{fig:matched_slices}{a--h}; 27~codes)}} \\
\addlinespace[1.0pt]
$\code{252}{64}{16}$ & $\Z_{21}$ & $9{\times}12$ & $8$ & $0.254$ & $65.02$ & $\sigma=4$; Fig.~\figref{fig:matched_slices}{a} ($\Delta d=+1$ at $-20\%$ $n$ vs.\ $\code{316}{81}{15}$) \\
$\code{336}{85}{17}$ & $\Z_{42}$ & $6{\times}8$ & $8$ & $0.253$ & $73.11$ & $\sigma=4$; Fig.~\figref{fig:matched_slices}{a} matched-$d=17$ point \\
$\code{360}{91}{18}^\star$ & $\Z_{30}$ & $9{\times}12$ & $8$ & $0.253$ & $81.90$ & $\sigma=4$; Fig.~\figref{fig:matched_slices}{a}, Table~\ref{tab:codes} ($\Delta n=-28$ vs.\ Halved PP) \\
$\code{160}{66}{10}$ & $\Z_{32}$ & $3{\times}5$ & $10$ & $0.413$ & $41.25$ & $\sigma=4$; Fig.~\figref{fig:matched_slices}{b} ($d=10$, $-30\%$ in $n$ vs.\ Halved PP) \\
$\code{190}{77}{11}$ & $\Z_{38}$ & $3{\times}5$ & $10$ & $0.405$ & $49.04$ & $\sigma=4$; Fig.~\figref{fig:matched_slices}{b} ($-39\%$ vs.\ exact Halved $\code{310}{126}{11}$) \\
$\code{230}{93}{12}$ & $\Z_{46}$ & $3{\times}5$ & $10$ & $0.404$ & $58.23$ & $\sigma=4$; Fig.~\figref{fig:matched_slices}{b} ($-38\%$ vs.\ Halved PP, $-51\%$ vs.\ CSS PP) \\
$\code{320}{129}{14}$ & $\Z_{64}$ & $3{\times}5$ & $10$ & $0.403$ & $79.01$ & $\sigma=4$; Fig.~\figref{fig:matched_slices}{b} and Fig.~\figref{fig:rate_advantage}{c} ($-36\%$ vs.\ Halved PP) \\
$\code{370}{150}{15}$ & $\Z_{37}$ & $6{\times}10$ & $10$ & $0.405$ & $91.22$ & $\sigma=4$; Fig.~\figref{fig:matched_slices}{b} ($\Delta d=+3$ vs.\ Halved PP $\code{370}{150}{12}$) \\
$\code{480}{193}{16}$ & $\Z_{48}$ & $6{\times}10$ & $10$ & $0.402$ & $102.93$ & $\sigma=4$; Fig.~\figref{fig:matched_slices}{b} endpoint ($d=16$) \\
$\code{120}{61}{8}$ & $\Z_{20}$ & $3{\times}6$ & $12$ & $0.508$ & $32.53$ & $\sigma=4$; Fig.~\figref{fig:matched_slices}{c}, Table~\ref{tab:sec} ($\dcirc=8$, $-55\%$ vs.\ Halved PP) \\
$\code{210}{106}{10}$ & $\Z_{35}$ & $3{\times}6$ & $12$ & $0.505$ & $50.48$ & $\sigma=4$; Fig.~\figref{fig:matched_slices}{c}, Table~\ref{tab:sec} ($\dcirc=10$) \\
$\code{276}{139}{11}$ & $\Z_{46}$ & $3{\times}6$ & $12$ & $0.504$ & $60.94$ & $\sigma=4$; Fig.~\figref{fig:matched_slices}{c}, $R_{\mathrm{design}}=1/2$ compact $d=11$ code \\
$\code{294}{148}{12}^\star$ & $\Z_{49}$ & $3{\times}6$ & $12$ & $0.503$ & $72.49$ & $\sigma=4$; Fig.~\figref{fig:matched_slices}{c}, Tables~\ref{tab:codes}, \ref{tab:sec} ($\dcirc=12;\; \Delta d=+2,\, \Delta n=-156$) \\
$\code{420}{211}{14}$ & $\Z_{70}$ & $3{\times}6$ & $12$ & $0.502$ & $98.47$ & $\sigma=4$; Fig.~\figref{fig:matched_slices}{c} endpoint ($d=14$) \\
$\code{294}{169}{10}^\star$ & $\Z_{42}$ & $3{\times}7$ & $14$ & $0.575$ & $57.48$ & $\sigma=4$; Fig.~\figref{fig:matched_slices}{d} ($-38\%$ in $n$, $\Delta d=+1$ vs.\ Halved PP) \\
$\code{406}{233}{11}$ & $\Z_{58}$ & $3{\times}7$ & $14$ & $0.574$ & $69.44$ & $\sigma=4$; Fig.~\figref{fig:matched_slices}{d} and Fig.~\figref{fig:rate_advantage}{c} ($\Delta d=+2$ at $\Delta n=-70$) \\
$\code{165}{33}{20}$ & $\Z_{33}$ & $4{\times}5$ & $10$ & $0.200$ & $80.00$ & $\sigma=4$; Fig.~\figref{fig:matched_slices}{e} ($\Delta n=-35$ Halved, $-48\%$ CSS) and Fig.~\figref{fig:frontier}{e} \\
$\code{195}{39}{22}$ & $\Z_{39}$ & $4{\times}5$ & $10$ & $0.200$ & $96.80$ & $\sigma=4$; Fig.~\figref{fig:matched_slices}{e} ($\Delta n=-40$ vs.\ exact Halved $\code{235}{50}{22}$) \\
$\code{215}{43}{23}$ & $\Z_{43}$ & $4{\times}5$ & $10$ & $0.200$ & $105.80$ & $\sigma=4$; Fig.~\figref{fig:matched_slices}{e} endpoint ($d=23$) \\
$\code{186}{62}{18}$ & $\Z_{31}$ & $4{\times}6$ & $12$ & $0.333$ & $108.00$ & $\sigma=5$; Figs.~\figref{fig:matched_slices}{f}, \figref{fig:frontier}{f} ($\Delta n=-60$ vs.\ Halved PP) \\
$\code{276}{93}{22}^\star$ & $\Z_{46}$ & $4{\times}6$ & $12$ & $0.337$ & $163.09$ & $\sigma=5$; Fig.~\figref{fig:matched_slices}{f} ($\Delta n=-36$, $\Delta d=+1$), Fig.~\figref{fig:frontier}{f} peak \\
$\code{147}{63}{12}$ & $\Z_{3}{\times}\Z_{7}$ & $4{\times}7$ & $14$ & $0.429$ & $61.71$ & $\sigma=4$; Fig.~\figref{fig:matched_slices}{g} endpoint ($-54\%$ in $n$ vs.\ CSS PP) \\
$\code{266}{115}{18}$ & $\Z_{38}$ & $4{\times}7$ & $14$ & $0.432$ & $140.08$ & $\sigma=4$; Fig.~\figref{fig:matched_slices}{g} ($\Delta n=-70$ at $d=18$) \\
$\code{301}{130}{19}^\star$ & $\Z_{43}$ & $4{\times}7$ & $14$ & $0.432$ & $155.91$ & $\sigma=4$; Fig.~\figref{fig:matched_slices}{g} ($\Delta d=+1$ at $\Delta n=-35$), Fig.~\figref{fig:frontier}{g} peak \\
$\code{168}{84}{12}$ & $\Z_{21}$ & $4{\times}8$ & $16$ & $0.500$ & $72.00$ & $\sigma=5$; Fig.~\figref{fig:matched_slices}{h} ($-70\%$ vs.\ off-plot $\code{560}{280}{12}$ CSS PP) \\
$\code{264}{132}{16}$ & $\Z_{33}$ & $4{\times}8$ & $16$ & $0.500$ & $128.00$ & $\sigma=5$; Fig.~\figref{fig:matched_slices}{h} ($-21\%$ vs.\ exact Halved $\code{336}{171}{15}$) \\
$\code{328}{164}{18}^\star$ & $\Z_{41}$ & $4{\times}8$ & $16$ & $0.500$ & $162.00$ & $\sigma=5$; Fig.~\figref{fig:matched_slices}{h} ($\Delta d=+3$ at $\Delta n=-8$ vs.\ Halved PP), Fig.~\figref{fig:frontier}{h} peak \\
\midrule
\multicolumn{7}{@{}l@{}}{\textit{Part III: Hardware-minimal ($w \in \{6, 7\}$) and Pareto frontier endpoints (Fig.~\ref{fig:frontier}, Tables~\ref{tab:codes}--\ref{tab:sec}; 18~codes)}} \\
\addlinespace[1.0pt]
$\code{72}{12}{8}^\star$ & \textcolor{qteal}{$A_{4}{\times}\Z_{2}$} & $3{\times}3$ & $6$ & $0.167$ & $10.67$ & $\sigma=2$; Fig.~\figref{fig:frontier}{a}, Table~\ref{tab:sec} ($\Delta d=+2$ vs.\ BB $\code{72}{12}{6}$) \\
$\code{90}{2}{15}$ & $\Z_{30}$ & $3{\times}3$ & $6$ & $0.022$ & $5.00$ & $\sigma=2$; compact $w=6$, $d=15$ lift \\
$\code{150}{30}{9}$ & \textcolor{qteal}{$\Z_{5}{\times}S_3$} & $4{\times}5$ & $6$ & $0.200$ & $16.20$ & $\sigma=2$; Fig.~\figref{fig:frontier}{a}, Table~\ref{tab:sec} ($\dcirc=9$) \\
$\code{210}{42}{10}$ & \textcolor{qteal}{$(\Z_{7}{\rtimes}\Z_{3}){\times}\Z_{2}$} & $4{\times}5$ & $6$ & $0.200$ & $20.00$ & $\sigma=2$; Fig.~\figref{fig:frontier}{a}, Table~\ref{tab:sec} ($\dcirc=10$) \\
$\code{240}{40}{12}$ & \textcolor{qteal}{$\Z_{5}{\rtimes}\Z_{8}$} & $5{\times}6$ & $6$ & $0.167$ & $24.00$ & $\sigma=2$; Fig.~\figref{fig:frontier}{a}, Table~\ref{tab:sec} ($\dcirc=12$) \\
$\code{288}{36}{14}$ & \textcolor{qteal}{$\Z_{3}{\rtimes}\Z_{12}$} & $7{\times}8$ & $6$ & $0.125$ & $24.50$ & $\sigma=2$; Fig.~\figref{fig:frontier}{a} peak \\
$\code{300}{60}{11}^\star$ & \textcolor{qteal}{$\Z_{5}{\times}(\Z_{3}{\rtimes}\Z_{4})$} & $4{\times}5$ & $6$ & $0.200$ & $24.20$ & $\sigma=2$; $R=0.200$ non-halvable benchmark \\
$\code{312}{8}{24}^\star$ & \textcolor{qteal}{$A_4{\times}\Z_{13}$} & $2{\times}2$ & $6$ & $0.026$ & $14.77$ & $\sigma=3$; Exact $d=24$ record at check weight $w=6$ \\
$\code{195}{39}{13}^\star$ & $\Z_{39}$ & $4{\times}5$ & $7$ & $0.200$ & $33.80$ & $\sigma=3$; odd-weight Fig.~\figref{fig:frontier}{b} peak \\
$\code{120}{6}{20}$ & \textcolor{qteal}{$A_5{\times}\Z_2$} & $1{\times}1$ & $8$ & $0.050$ & $20.00$ & $\sigma=4$; single-block extreme-distance code \\
$\code{330}{69}{20}$ & \textcolor{qteal}{$\Z_{11}{\times}S_3$} & $4{\times}5$ & $8$ & $0.209$ & $83.64$ & $\sigma=4$; Fig.~\figref{fig:frontier}{c} non-abelian $d=20$ \\
$\code{390}{81}{22}^\star$ & \textcolor{qteal}{$\Z_{13}{\times}S_3$} & $4{\times}5$ & $8$ & $0.208$ & $100.52$ & $\sigma=4$; Fig.~\figref{fig:frontier}{c} non-abelian $d=22$ \\
$\code{392}{100}{20}$ & $\Z_{98}$ & $3{\times}4$ & $8$ & $0.255$ & $102.04$ & $\sigma=3$; Fig.~\figref{fig:frontier}{c} peak \\
$\code{250}{51}{20}$ & $\Z_{10}{\times}\Z_{5}$ & $4{\times}5$ & $9$ & $0.204$ & $81.60$ & $\sigma=4$; Fig.~\figref{fig:frontier}{d} compact Pareto point \\
$\code{330}{68}{21}^\star$ & $\Z_{66}$ & $4{\times}5$ & $9$ & $0.206$ & $90.87$ & $\sigma=4$; Fig.~\figref{fig:frontier}{d} peak \\
$\code{236}{61}{22}^\star$ & $\Z_{59}$ & $3{\times}4$ & $10$ & $0.258$ & $125.10$ & $\sigma=4$; Fig.~\figref{fig:frontier}{e} peak ($+21.5\%$ vs.\ $\code{235}{50}{22}$, $\Delta n=-9$ vs.\ $\code{245}{52}{22}$) \\
$\code{73}{19}{11}$ & $\Z_{73}$ & $1{\times}1$ & $12$ & $0.260$ & $31.49$ & $\sigma=8$; compact single-block code \\
$\code{215}{86}{17}$ & $\Z_{43}$ & $3{\times}5$ & $14$ & $0.400$ & $115.60$ & $\sigma=4$; Fig.~\figref{fig:frontier}{g} compact Pareto (beats exact $112.39$ at $\Delta n=-72$) \\
\bottomrule
\end{tabular}
\end{table}

\clearpage
\twocolumngrid
\sloppy
\bibliography{references}

\clearpage
\onecolumngrid
\begin{center}
{\large\bfseries Supplemental Material for ``Symplectic Group-Algebra Quantum LDPC Codes Beyond the CSS Barrier''}
\end{center}
\vspace{4pt}
\setcounter{section}{0}
\renewcommand{\thesection}{S\arabic{section}}
\setcounter{table}{0}
\renewcommand{\thetable}{S\arabic{table}}

\section{Strictly Dominating \SGA{} Codes}
\label{sec:sm_strict}

{\footnotesize
\renewcommand{\arraystretch}{1.08}
\setlength{\tabcolsep}{4.0pt}
\setlength{\LTcapwidth}{\textwidth}
\begin{longtable}{@{}l@{\hspace{6pt}}lcccccc@{}}
\caption{All $158$ exact-distance \SGA{} codes ($d \ge 6$) that strictly dominate a published baseline across $(n, k, d, w)$~\cite{Bravyi2024BB,Liang2025Twisted,KhesinLu2026Mirror,Panteleev2021QCLDP,Lin2024_2BGA,Hong2026ZSZ,Bhardwaj2026Mitten,Yang2026GALA,Lee2026UltraHighRate}, grouped by check weight $w \in \{6,\dots,14\}$. Here $(\Delta n, \Delta k, \Delta d, \Delta w) := (n - n_0,\, k - k_0,\, d - d_0,\, w - w_0)$ denotes strict Pareto gain ($\Delta n, \Delta w \le 0$ and $\Delta k, \Delta d \ge 0$, with at least one strict inequality); non-abelian groups appear in \textcolor{qteal}{teal}, $^\star$ marks main-text Table~I representatives, and $\Z_p \rtimes \Z_q$ denotes a nontrivial semidirect product (explicit group tables in the repository).} \label{tab:sm_strict} \\
\toprule
\textbf{Code} & \textbf{Group $G$} & $J{\times}L$ & $w$ & $R$ & $kd^2/n$ & \textbf{Dominated published baseline} & $(\Delta n,\Delta k,\Delta d,\Delta w)$ \\
\midrule
\endfirsthead
\multicolumn{8}{@{}l@{}}{\textit{Table~\ref{tab:sm_strict} (continued)}} \\
\toprule
\textbf{Code} & \textbf{Group $G$} & $J{\times}L$ & $w$ & $R$ & $kd^2/n$ & \textbf{Dominated published baseline} & $(\Delta n,\Delta k,\Delta d,\Delta w)$ \\
\midrule
\endhead
\midrule
\multicolumn{8}{r@{\hspace{0pt}}}{\textit{Continued on next page}} \\
\endfoot
\bottomrule
\endlastfoot
\multicolumn{8}{@{}l@{}}{\textit{Check weight $w = 6$ (20~codes)}} \\
$\code{28}{4}{6}$ & $\Z_{14}$ & $2{\times}2$ & $6$ & $0.143$ & $5.14$ & TT $\code{30}{4}{6}$~\cite{Liang2025Twisted} & $(-2, 0, 0, 0)$ \\
$\code{36}{8}{6}$ & $\Z_{3}{\times}\Z_{4}$ & $3{\times}3$ & $6$ & $0.222$ & $8.00$ & Mirror $\code{36}{6}{6}$~\cite{KhesinLu2026Mirror} & $(0, +2, 0, 0)$ \\
$\code{38}{2}{10}$ & $\Z_{38}$ & $1{\times}1$ & $6$ & $0.053$ & $5.26$ & GB $\code{46}{2}{9}$~\cite{Panteleev2021QCLDP} & $(-8, 0, +1, -2)$ \\
$\code{40}{4}{8}$ & \textcolor{qteal}{$\Z_5{\rtimes}\Z_4$} & $2{\times}2$ & $6$ & $0.100$ & $6.40$ & TT $\code{48}{4}{8}$~\cite{Liang2025Twisted} & $(-8, 0, 0, 0)$ \\
$\code{42}{6}{7}$ & \textcolor{qteal}{$\Z_7{\rtimes}\Z_6$} & $1{\times}1$ & $6$ & $0.143$ & $7.00$ & TT $\code{42}{6}{6}$~\cite{Liang2025Twisted} & $(0, 0, +1, 0)$ \\
$\code{48}{12}{6}$ & \textcolor{qteal}{$D_6$} & $3{\times}4$ & $6$ & $0.250$ & $9.00$ & BB $\code{72}{12}{6}$~\cite{Bravyi2024BB} & $(-24, 0, 0, 0)$ \\
$\code{48}{4}{10}$ & \textcolor{qteal}{$\Z_3{\rtimes}D_8$} & $1{\times}1$ & $6$ & $0.083$ & $8.33$ & Mirror $\code{60}{4}{10}$~\cite{KhesinLu2026Mirror} & $(-12, 0, 0, 0)$ \\
$\code{56}{7}{8}$ & \textcolor{qteal}{$\Z_2^3{\rtimes}\Z_7$} & $1{\times}1$ & $6$ & $0.125$ & $8.00$ & TT $\code{56}{6}{8}$~\cite{Liang2025Twisted} & $(0, +1, 0, 0)$ \\
$\code{60}{8}{8}$ & \textcolor{qteal}{$A_4{\times}\Z_5$} & $1{\times}1$ & $6$ & $0.133$ & $8.53$ & TT $\code{72}{8}{8}$~\cite{Liang2025Twisted} & $(-12, 0, 0, 0)$ \\
$\code{64}{17}{6}$ & $\Z_{16}$ & $3{\times}4$ & $6$ & $0.266$ & $9.56$ & BB $\code{72}{12}{6}$~\cite{Bravyi2024BB} & $(-8, +5, 0, 0)$ \\
$\code{70}{14}{7}$ & $\Z_{14}$ & $4{\times}5$ & $6$ & $0.200$ & $9.80$ & BB $\code{72}{12}{6}$~\cite{Bravyi2024BB} & $(-2, +2, +1, 0)$ \\
$\code{72}{12}{8}^\star$ & \textcolor{qteal}{$A_4{\times}\Z_2$} & $3{\times}3$ & $6$ & $0.167$ & $10.67$ & TT $\code{72}{8}{8}$~\cite{Liang2025Twisted} & $(0, +4, 0, 0)$ \\
$\code{72}{8}{9}$ & \textcolor{qteal}{$A_4{\times}\Z_2$} & $3{\times}3$ & $6$ & $0.111$ & $9.00$ & Mirror $\code{85}{8}{9}$~\cite{KhesinLu2026Mirror} & $(-13, 0, 0, 0)$ \\
$\code{90}{15}{9}$ & $\Z_{15}$ & $5{\times}6$ & $6$ & $0.167$ & $13.50$ & 2BGA $\code{96}{11}{9}$~\cite{Lin2024_2BGA} & $(-6, +4, 0, -2)$ \\
$\code{100}{20}{8}$ & $\Z_{20}$ & $4{\times}5$ & $6$ & $0.200$ & $12.80$ & ZSZ/Mitten $\code{100}{20}{8}$~\cite{Hong2026ZSZ,Bhardwaj2026Mitten} & $(0, 0, 0, -3)$ \\
$\code{112}{28}{8}$ & $\Z_{28}$ & $3{\times}4$ & $6$ & $0.250$ & $16.00$ & GB $\code{126}{28}{8}$~\cite{Panteleev2021QCLDP} & $(-14, 0, 0, -4)$ \\
$\code{144}{18}{10}$ & \textcolor{qteal}{$\Z_3{\times}S_3$} & $7{\times}8$ & $6$ & $0.125$ & $12.50$ & TT $\code{150}{16}{8}$~\cite{Liang2025Twisted} & $(-6, +2, +2, 0)$ \\
$\code{150}{30}{9}$ & \textcolor{qteal}{$\Z_5{\times}S_3$} & $4{\times}5$ & $6$ & $0.200$ & $16.20$ & TT $\code{150}{16}{8}$~\cite{Liang2025Twisted} & $(0, +14, +1, 0)$ \\
$\code{160}{8}{16}$ & \textcolor{qteal}{$(\Z_5{\rtimes}\Z_4){\times}\Z_4$} & $2{\times}2$ & $6$ & $0.050$ & $12.80$ & Mirror $\code{240}{8}{16}$~\cite{KhesinLu2026Mirror} & $(-80, 0, 0, 0)$ \\
$\code{240}{8}{20}$ & \textcolor{qteal}{$A_4{\times}\Z_{10}$} & $2{\times}2$ & $6$ & $0.033$ & $13.33$ & Mirror $\code{240}{8}{16}$~\cite{KhesinLu2026Mirror} & $(0, 0, +4, 0)$ \\
\addlinespace[2pt]
\multicolumn{8}{@{}l@{}}{\textit{Check weight $w = 7$ (8~codes)}} \\
$\code{36}{9}{6}$ & $\Z_{9}$ & $3{\times}4$ & $7$ & $0.250$ & $9.00$ & 2BGA $\code{48}{8}{6}$~\cite{Lin2024_2BGA} & $(-12, +1, 0, -1)$ \\
$\code{44}{12}{6}$ & $\Z_{11}$ & $3{\times}4$ & $7$ & $0.273$ & $9.82$ & ZSZ/Mitten $\code{60}{12}{6}$~\cite{Hong2026ZSZ,Bhardwaj2026Mitten} & $(-16, 0, 0, -2)$ \\
$\code{48}{8}{8}$ & \textcolor{qteal}{$S_4{\times}\Z_2$} & $1{\times}1$ & $7$ & $0.167$ & $10.67$ & GB $\code{48}{6}{8}$~\cite{Panteleev2021QCLDP} & $(0, +2, 0, -1)$ \\
$\code{52}{13}{7}$ & $\Z_{13}$ & $3{\times}4$ & $7$ & $0.250$ & $12.25$ & ZSZ/Mitten $\code{60}{12}{6}$~\cite{Hong2026ZSZ,Bhardwaj2026Mitten} & $(-8, +1, +1, -2)$ \\
$\code{55}{10}{8}$ & \textcolor{qteal}{$\Z_{11}{\rtimes}\Z_5$} & $1{\times}1$ & $7$ & $0.182$ & $11.64$ & 2BGA $\code{64}{8}{8}$~\cite{Lin2024_2BGA} & $(-9, +2, 0, -1)$ \\
$\code{75}{15}{9}$ & $\Z_{15}$ & $4{\times}5$ & $7$ & $0.200$ & $16.20$ & 2BGA $\code{96}{11}{9}$~\cite{Lin2024_2BGA} & $(-21, +4, 0, -1)$ \\
$\code{84}{21}{8}$ & \textcolor{qteal}{$\Z_7{\rtimes}\Z_3$} & $3{\times}4$ & $7$ & $0.250$ & $16.00$ & ZSZ/Mitten $\code{100}{20}{8}$~\cite{Hong2026ZSZ,Bhardwaj2026Mitten} & $(-16, +1, 0, -2)$ \\
$\code{90}{18}{10}$ & $\Z_{18}$ & $4{\times}5$ & $7$ & $0.200$ & $20.00$ & 2BGA $\code{96}{12}{10}$~\cite{Lin2024_2BGA} & $(-6, +6, 0, -1)$ \\
\addlinespace[2pt]
\multicolumn{8}{@{}l@{}}{\textit{Check weight $w = 8$ (61~codes)}} \\
$\code{28}{8}{6}$ & $\Z_{7}$ & $3{\times}4$ & $8$ & $0.286$ & $10.29$ & 2BGA $\code{48}{8}{6}$~\cite{Lin2024_2BGA} & $(-20, 0, 0, 0)$ \\
$\code{32}{10}{6}$ & $\Z_{8}$ & $3{\times}4$ & $8$ & $0.312$ & $11.25$ & 2BGA $\code{48}{8}{6}$~\cite{Lin2024_2BGA} & $(-16, +2, 0, 0)$ \\
$\code{33}{11}{6}$ & $\Z_{11}$ & $2{\times}3$ & $8$ & $0.333$ & $12.00$ & 2BGA $\code{48}{8}{6}$~\cite{Lin2024_2BGA} & $(-15, +3, 0, 0)$ \\
$\code{36}{9}{7}$ & $\Z_{9}$ & $3{\times}4$ & $8$ & $0.250$ & $12.25$ & 2BGA $\code{56}{8}{7}$~\cite{Lin2024_2BGA} & $(-20, +1, 0, 0)$ \\
$\code{39}{14}{6}$ & $\Z_{13}$ & $2{\times}3$ & $8$ & $0.359$ & $12.92$ & 2BGA $\code{48}{8}{6}$~\cite{Lin2024_2BGA} & $(-9, +6, 0, 0)$ \\
$\code{40}{11}{7}$ & $\Z_{10}$ & $3{\times}4$ & $8$ & $0.275$ & $13.47$ & 2BGA $\code{56}{8}{7}$~\cite{Lin2024_2BGA} & $(-16, +3, 0, 0)$ \\
$\code{44}{13}{7}$ & $\Z_{11}$ & $3{\times}4$ & $8$ & $0.295$ & $14.48$ & 2BGA $\code{56}{8}{7}$~\cite{Lin2024_2BGA} & $(-12, +5, 0, 0)$ \\
$\code{44}{11}{8}$ & $\Z_{11}$ & $3{\times}4$ & $8$ & $0.250$ & $16.00$ & GB $\code{48}{6}{8}$~\cite{Panteleev2021QCLDP} & $(-4, +5, 0, 0)$ \\
$\code{48}{16}{7}$ & $\Z_{16}$ & $2{\times}3$ & $8$ & $0.333$ & $16.33$ & Halved PP $\code{52}{15}{7}$~\cite{Lee2026UltraHighRate} & $(-4, +1, 0, 0)$ \\
$\code{50}{10}{8}$ & $\Z_{10}$ & $4{\times}5$ & $8$ & $0.200$ & $12.80$ & 2BGA $\code{64}{8}{8}$~\cite{Lin2024_2BGA} & $(-14, +2, 0, 0)$ \\
$\code{52}{14}{8}$ & $\Z_{13}$ & $3{\times}4$ & $8$ & $0.269$ & $17.23$ & 2BGA $\code{64}{8}{8}$~\cite{Lin2024_2BGA} & $(-12, +6, 0, 0)$ \\
$\code{54}{20}{6}$ & $\Z_{18}$ & $2{\times}3$ & $8$ & $0.370$ & $13.33$ & ZSZ/Mitten $\code{60}{12}{6}$~\cite{Hong2026ZSZ,Bhardwaj2026Mitten} & $(-6, +8, 0, -1)$ \\
$\code{55}{12}{9}$ & $\Z_{11}$ & $4{\times}5$ & $8$ & $0.218$ & $17.67$ & 2BGA $\code{72}{10}{9}$~\cite{Lin2024_2BGA} & $(-17, +2, 0, 0)$ \\
$\code{56}{7}{10}$ & \textcolor{qteal}{$\Z_2^3{\rtimes}\Z_7$} & $1{\times}1$ & $8$ & $0.125$ & $12.50$ & 2BGA $\code{60}{6}{10}$~\cite{Lin2024_2BGA} & $(-4, +1, 0, 0)$ \\
$\code{60}{17}{8}$ & $\Z_{15}$ & $3{\times}4$ & $8$ & $0.283$ & $18.13$ & 2BGA $\code{64}{8}{8}$~\cite{Lin2024_2BGA} & $(-4, +9, 0, 0)$ \\
$\code{60}{15}{9}$ & $\Z_{15}$ & $3{\times}4$ & $8$ & $0.250$ & $20.25$ & 2BGA $\code{72}{10}{9}$~\cite{Lin2024_2BGA} & $(-12, +5, 0, 0)$ \\
$\code{64}{19}{8}$ & $\Z_{8}$ & $6{\times}8$ & $8$ & $0.297$ & $19.00$ & 2BGA $\code{64}{18}{8}$~\cite{Lin2024_2BGA} & $(0, +1, 0, 0)$ \\
$\code{65}{14}{10}$ & $\Z_{13}$ & $4{\times}5$ & $8$ & $0.215$ & $21.54$ & 2BGA $\code{70}{8}{10}$~\cite{Lin2024_2BGA} & $(-5, +6, 0, 0)$ \\
$\code{68}{18}{9}$ & $\Z_{17}$ & $3{\times}4$ & $8$ & $0.265$ & $21.44$ & 2BGA $\code{72}{10}{9}$~\cite{Lin2024_2BGA} & $(-4, +8, 0, 0)$ \\
$\code{72}{24}{8}$ & \textcolor{qteal}{$Q_8{\times}\Z_3$} & $2{\times}3$ & $8$ & $0.333$ & $21.33$ & Halved PP $\code{88}{24}{8}$~\cite{Lee2026UltraHighRate} & $(-16, 0, 0, 0)$ \\
$\code{72}{8}{12}$ & \textcolor{qteal}{$S_4{\times}\Z_3$} & $1{\times}1$ & $8$ & $0.111$ & $16.00$ & 2BGA $\code{72}{8}{10}$~\cite{Lin2024_2BGA} & $(0, 0, +2, 0)$ \\
$\code{76}{19}{10}$ & $\Z_{19}$ & $3{\times}4$ & $8$ & $0.250$ & $25.00$ & 2BGA $\code{80}{8}{10}$~\cite{Lin2024_2BGA} & $(-4, +11, 0, 0)$ \\
$\code{80}{22}{9}$ & $\Z_{20}$ & $3{\times}4$ & $8$ & $0.275$ & $22.27$ & 2BGA $\code{80}{9}{9}$~\cite{Lin2024_2BGA} & $(0, +13, 0, 0)$ \\
$\code{84}{22}{10}^\star$ & $\Z_{21}$ & $3{\times}4$ & $8$ & $0.262$ & $26.19$ & 2BGA $\code{96}{12}{10}$~\cite{Lin2024_2BGA} & $(-12, +10, 0, 0)$ \\
$\code{85}{17}{11}$ & $\Z_{17}$ & $4{\times}5$ & $8$ & $0.200$ & $24.20$ & 2BGA $\code{96}{12}{10}$~\cite{Lin2024_2BGA} & $(-11, +5, +1, 0)$ \\
$\code{92}{25}{10}$ & $\Z_{23}$ & $3{\times}4$ & $8$ & $0.272$ & $27.17$ & 2BGA $\code{96}{12}{10}$~\cite{Lin2024_2BGA} & $(-4, +13, 0, 0)$ \\
$\code{105}{21}{12}$ & $\Z_{21}$ & $4{\times}5$ & $8$ & $0.200$ & $28.80$ & CSS PP $\code{110}{8}{12}$~\cite{Lee2026UltraHighRate} & $(-5, +13, 0, -2)$ \\
$\code{110}{22}{13}$ & $\Z_{22}$ & $4{\times}5$ & $8$ & $0.200$ & $33.80$ & CSS PP $\code{110}{8}{12}$~\cite{Lee2026UltraHighRate} & $(0, +14, +1, -2)$ \\
$\code{112}{29}{11}$ & $\Z_{28}$ & $3{\times}4$ & $8$ & $0.259$ & $31.33$ & GB $\code{126}{28}{8}$~\cite{Panteleev2021QCLDP} & $(-14, +1, +3, -2)$ \\
$\code{120}{33}{10}$ & $\Z_{30}$ & $3{\times}4$ & $8$ & $0.275$ & $27.50$ & Halved PP $\code{120}{32}{9}$~\cite{Lee2026UltraHighRate} & $(0, +1, +1, 0)$ \\
$\code{120}{8}{18}$ & \textcolor{qteal}{$S_5$} & $1{\times}1$ & $8$ & $0.067$ & $21.60$ & CSS PP $\code{190}{8}{18}$~\cite{Lee2026UltraHighRate} & $(-70, 0, 0, -2)$ \\
$\code{124}{32}{12}$ & $\Z_{31}$ & $3{\times}4$ & $8$ & $0.258$ & $37.16$ & GALA $\code{132}{30}{12}$~\cite{Yang2026GALA} & $(-8, +2, 0, -4)$ \\
$\code{132}{35}{12}$ & $\Z_{33}$ & $3{\times}4$ & $8$ & $0.265$ & $38.18$ & GALA $\code{132}{30}{12}$~\cite{Yang2026GALA} & $(0, +5, 0, -4)$ \\
$\code{144}{40}{10}$ & $\Z_{36}$ & $3{\times}4$ & $8$ & $0.278$ & $27.78$ & ZSZ/Mitten $\code{150}{30}{10}$~\cite{Hong2026ZSZ,Bhardwaj2026Mitten} & $(-6, +10, 0, -1)$ \\
$\code{144}{39}{12}$ & $\Z_{3}{\times}\Z_{6}$ & $6{\times}8$ & $8$ & $0.271$ & $39.00$ & Halved PP $\code{148}{39}{12}$~\cite{Lee2026UltraHighRate} & $(-4, 0, 0, 0)$ \\
$\code{150}{32}{14}$ & $\Z_{30}$ & $4{\times}5$ & $8$ & $0.213$ & $41.81$ & ZSZ/Mitten $\code{150}{30}{10}$~\cite{Hong2026ZSZ,Bhardwaj2026Mitten} & $(0, +2, +4, -1)$ \\
$\code{168}{43}{13}$ & $\Z_{42}$ & $3{\times}4$ & $8$ & $0.256$ & $43.26$ & Mitten $\code{200}{40}{12}$~\cite{Bhardwaj2026Mitten} & $(-32, +3, +1, -1)$ \\
$\code{192}{53}{12}$ & \textcolor{qteal}{$Q_{16}$} & $9{\times}12$ & $8$ & $0.276$ & $39.75$ & Mitten $\code{200}{40}{12}$~\cite{Bhardwaj2026Mitten} & $(-8, +13, 0, -1)$ \\
$\code{196}{50}{14}$ & $\Z_{49}$ & $3{\times}4$ & $8$ & $0.255$ & $50.00$ & CSS PP $\code{200}{46}{14}$~\cite{Lee2026UltraHighRate} & $(-4, +4, 0, -2)$ \\
$\code{200}{52}{14}$ & $\Z_{25}$ & $6{\times}8$ & $8$ & $0.260$ & $50.96$ & Mitten $\code{200}{40}{12}$~\cite{Bhardwaj2026Mitten} & $(0, +12, +2, -1)$ \\
$\code{200}{42}{16}$ & $\Z_{40}$ & $4{\times}5$ & $8$ & $0.210$ & $53.76$ & Mitten $\code{200}{40}{12}$~\cite{Bhardwaj2026Mitten} & $(0, +2, +4, -1)$ \\
$\code{200}{41}{18}$ & $\Z_{40}$ & $4{\times}5$ & $8$ & $0.205$ & $66.42$ & Mitten $\code{200}{40}{12}$~\cite{Bhardwaj2026Mitten} & $(0, +1, +6, -1)$ \\
$\code{230}{48}{18}$ & $\Z_{46}$ & $4{\times}5$ & $8$ & $0.209$ & $67.62$ & GHP $\code{882}{48}{16}$~\cite{Panteleev2021QCLDP} & $(-652, 0, +2, 0)$ \\
$\code{240}{62}{15}$ & $\Z_{30}$ & $6{\times}8$ & $8$ & $0.258$ & $58.12$ & GB $\code{900}{50}{15}$~\cite{Panteleev2021QCLDP} & $(-660, +12, 0, 0)$ \\
$\code{240}{49}{19}$ & $\Z_{48}$ & $4{\times}5$ & $8$ & $0.204$ & $73.70$ & GHP $\code{882}{48}{16}$~\cite{Panteleev2021QCLDP} & $(-642, +1, +3, 0)$ \\
$\code{248}{64}{16}$ & $\Z_{62}$ & $3{\times}4$ & $8$ & $0.258$ & $66.06$ & GHP $\code{882}{48}{16}$~\cite{Panteleev2021QCLDP} & $(-634, +16, 0, 0)$ \\
$\code{252}{64}{16}$ & $\Z_{21}$ & $9{\times}12$ & $8$ & $0.254$ & $65.02$ & GHP $\code{882}{48}{16}$~\cite{Panteleev2021QCLDP} & $(-630, +16, 0, 0)$ \\
$\code{272}{71}{16}$ & $\Z_{2}{\times}\Z_{34}$ & $3{\times}4$ & $8$ & $0.261$ & $66.82$ & GHP $\code{882}{48}{16}$~\cite{Panteleev2021QCLDP} & $(-610, +23, 0, 0)$ \\
$\code{280}{58}{19}$ & $\Z_{2}{\times}\Z_{28}$ & $4{\times}5$ & $8$ & $0.207$ & $74.78$ & GHP $\code{882}{48}{16}$~\cite{Panteleev2021QCLDP} & $(-602, +10, +3, 0)$ \\
$\code{312}{82}{16}$ & $\Z_{26}$ & $9{\times}12$ & $8$ & $0.263$ & $67.28$ & Halved PP $\code{316}{81}{15}$~\cite{Lee2026UltraHighRate} & $(-4, +1, +1, 0)$ \\
$\code{315}{64}{20}$ & $\Z_{3}{\times}\Z_{21}$ & $4{\times}5$ & $8$ & $0.203$ & $81.27$ & GHP $\code{882}{48}{16}$~\cite{Panteleev2021QCLDP} & $(-567, +16, +4, 0)$ \\
$\code{320}{83}{17}$ & $\Z_{40}$ & $6{\times}8$ & $8$ & $0.259$ & $74.96$ & GHP $\code{882}{48}{16}$~\cite{Panteleev2021QCLDP} & $(-562, +35, +1, 0)$ \\
$\code{330}{69}{20}$ & \textcolor{qteal}{$\Z_{11}{\times}S_3$} & $4{\times}5$ & $8$ & $0.209$ & $83.64$ & GHP $\code{882}{48}{16}$~\cite{Panteleev2021QCLDP} & $(-552, +21, +4, 0)$ \\
$\code{336}{85}{17}$ & $\Z_{42}$ & $6{\times}8$ & $8$ & $0.253$ & $73.11$ & GHP $\code{882}{48}{16}$~\cite{Panteleev2021QCLDP} & $(-546, +37, +1, 0)$ \\
$\code{344}{89}{18}$ & $\Z_{43}$ & $6{\times}8$ & $8$ & $0.259$ & $83.83$ & GHP $\code{882}{48}{16}$~\cite{Panteleev2021QCLDP} & $(-538, +41, +2, 0)$ \\
$\code{352}{93}{16}$ & \textcolor{qteal}{$\Z_{11}{\times}Q_8$} & $3{\times}4$ & $8$ & $0.264$ & $67.64$ & GHP $\code{882}{48}{16}$~\cite{Panteleev2021QCLDP} & $(-530, +45, 0, 0)$ \\
$\code{360}{91}{18}^\star$ & $\Z_{30}$ & $9{\times}12$ & $8$ & $0.253$ & $81.90$ & GHP $\code{882}{48}{16}$~\cite{Panteleev2021QCLDP} & $(-522, +43, +2, 0)$ \\
$\code{380}{78}{22}$ & $\Z_{2}{\times}\Z_{38}$ & $4{\times}5$ & $8$ & $0.205$ & $99.35$ & GHP $\code{882}{48}{16}$~\cite{Panteleev2021QCLDP} & $(-502, +30, +6, 0)$ \\
$\code{384}{102}{15}$ & \textcolor{qteal}{$(\Z_6{\times}Q_8){\rtimes}\Z_2$} & $3{\times}4$ & $8$ & $0.266$ & $59.77$ & GB $\code{900}{50}{15}$~\cite{Panteleev2021QCLDP} & $(-516, +52, 0, 0)$ \\
$\code{390}{81}{22}^\star$ & \textcolor{qteal}{$\Z_{13}{\times}S_3$} & $4{\times}5$ & $8$ & $0.208$ & $100.52$ & GHP $\code{882}{48}{16}$~\cite{Panteleev2021QCLDP} & $(-492, +33, +6, 0)$ \\
$\code{392}{100}{20}$ & $\Z_{98}$ & $3{\times}4$ & $8$ & $0.255$ & $102.04$ & GHP $\code{882}{48}{16}$~\cite{Panteleev2021QCLDP} & $(-490, +52, +4, 0)$ \\
\addlinespace[2pt]
\multicolumn{8}{@{}l@{}}{\textit{Check weight $w = 9$ (14~codes)}} \\
$\code{42}{15}{6}$ & $\Z_{14}$ & $2{\times}3$ & $9$ & $0.357$ & $12.86$ & ZSZ/Mitten $\code{60}{12}{6}$~\cite{Hong2026ZSZ,Bhardwaj2026Mitten} & $(-18, +3, 0, 0)$ \\
$\code{56}{12}{9}$ & \textcolor{qteal}{$\Z_2^3{\rtimes}\Z_7$} & $1{\times}1$ & $9$ & $0.214$ & $17.36$ & ZSZ/Mitten $\code{60}{12}{6}$~\cite{Hong2026ZSZ,Bhardwaj2026Mitten} & $(-4, 0, +3, 0)$ \\
$\code{69}{23}{8}$ & $\Z_{23}$ & $2{\times}3$ & $9$ & $0.333$ & $21.33$ & ZSZ/Mitten $\code{100}{20}{8}$~\cite{Hong2026ZSZ,Bhardwaj2026Mitten} & $(-31, +3, 0, 0)$ \\
$\code{75}{26}{8}$ & $\Z_{25}$ & $2{\times}3$ & $9$ & $0.347$ & $22.19$ & ZSZ/Mitten $\code{100}{20}{8}$~\cite{Hong2026ZSZ,Bhardwaj2026Mitten} & $(-25, +6, 0, 0)$ \\
$\code{84}{28}{9}$ & $\Z_{2}{\times}\Z_{14}$ & $2{\times}3$ & $9$ & $0.333$ & $27.00$ & ZSZ/Mitten $\code{100}{20}{8}$~\cite{Hong2026ZSZ,Bhardwaj2026Mitten} & $(-16, +8, +1, 0)$ \\
$\code{90}{20}{12}$ & $\Z_{9}$ & $8{\times}10$ & $9$ & $0.222$ & $32.00$ & ZSZ/Mitten $\code{100}{20}{8}$~\cite{Hong2026ZSZ,Bhardwaj2026Mitten} & $(-10, 0, +4, 0)$ \\
$\code{105}{22}{13}$ & $\Z_{21}$ & $4{\times}5$ & $9$ & $0.210$ & $35.41$ & CSS PP $\code{110}{8}{12}$~\cite{Lee2026UltraHighRate} & $(-5, +14, +1, -1)$ \\
$\code{108}{37}{9}$ & $\Z_{36}$ & $2{\times}3$ & $9$ & $0.343$ & $27.75$ & GB $\code{126}{28}{8}$~\cite{Panteleev2021QCLDP} & $(-18, +9, +1, -1)$ \\
$\code{114}{38}{10}^\star$ & \textcolor{qteal}{$D_{19}$} & $2{\times}3$ & $9$ & $0.333$ & $33.33$ & ZSZ/Mitten $\code{150}{30}{10}$~\cite{Hong2026ZSZ,Bhardwaj2026Mitten} & $(-36, +8, 0, 0)$ \\
$\code{123}{42}{10}$ & $\Z_{41}$ & $2{\times}3$ & $9$ & $0.341$ & $34.15$ & ZSZ/Mitten $\code{150}{30}{10}$~\cite{Hong2026ZSZ,Bhardwaj2026Mitten} & $(-27, +12, 0, 0)$ \\
$\code{125}{50}{8}$ & $\Z_{25}$ & $3{\times}5$ & $9$ & $0.400$ & $25.60$ & GB $\code{126}{28}{8}$~\cite{Panteleev2021QCLDP} & $(-1, +22, 0, -1)$ \\
$\code{160}{40}{13}$ & $\Z_{40}$ & $3{\times}4$ & $9$ & $0.250$ & $42.25$ & Mitten $\code{200}{40}{12}$~\cite{Bhardwaj2026Mitten} & $(-40, 0, +1, 0)$ \\
$\code{185}{38}{18}$ & $\Z_{37}$ & $4{\times}5$ & $9$ & $0.205$ & $66.55$ & CSS PP $\code{190}{8}{18}$~\cite{Lee2026UltraHighRate} & $(-5, +30, 0, -1)$ \\
$\code{190}{40}{17}$ & $\Z_{38}$ & $4{\times}5$ & $9$ & $0.211$ & $60.84$ & Mitten $\code{200}{40}{12}$~\cite{Bhardwaj2026Mitten} & $(-10, 0, +5, 0)$ \\
\addlinespace[2pt]
\multicolumn{8}{@{}l@{}}{\textit{Check weight $w = 10$ (42~codes)}} \\
$\code{54}{18}{8}$ & $\Z_{18}$ & $2{\times}3$ & $10$ & $0.333$ & $21.33$ & Halved PP $\code{70}{17}{8}$~\cite{Lee2026UltraHighRate} & $(-16, +1, 0, 0)$ \\
$\code{60}{17}{9}$ & $\Z_{15}$ & $3{\times}4$ & $10$ & $0.283$ & $22.95$ & Halved PP $\code{70}{17}{8}$~\cite{Lee2026UltraHighRate} & $(-10, 0, +1, 0)$ \\
$\code{68}{17}{10}$ & $\Z_{17}$ & $3{\times}4$ & $10$ & $0.250$ & $25.00$ & Halved PP $\code{70}{17}{8}$~\cite{Lee2026UltraHighRate} & $(-2, 0, +2, 0)$ \\
$\code{75}{15}{12}$ & $\Z_{15}$ & $4{\times}5$ & $10$ & $0.200$ & $28.80$ & CSS PP $\code{110}{8}{12}$~\cite{Lee2026UltraHighRate} & $(-35, +7, 0, 0)$ \\
$\code{84}{29}{9}$ & \textcolor{qteal}{$\Z_7{\rtimes}\Z_4$} & $2{\times}3$ & $10$ & $0.345$ & $27.96$ & GB $\code{126}{28}{8}$~\cite{Panteleev2021QCLDP} & $(-42, +1, +1, 0)$ \\
$\code{84}{22}{11}$ & $\Z_{21}$ & $3{\times}4$ & $10$ & $0.262$ & $31.69$ & Halved PP $\code{90}{21}{11}$~\cite{Lee2026UltraHighRate} & $(-6, +1, 0, 0)$ \\
$\code{85}{18}{12}$ & $\Z_{17}$ & $4{\times}5$ & $10$ & $0.212$ & $30.49$ & CSS PP $\code{110}{8}{12}$~\cite{Lee2026UltraHighRate} & $(-25, +10, 0, 0)$ \\
$\code{85}{17}{13}$ & $\Z_{17}$ & $4{\times}5$ & $10$ & $0.200$ & $33.80$ & CSS PP $\code{110}{8}{12}$~\cite{Lee2026UltraHighRate} & $(-25, +9, +1, 0)$ \\
$\code{88}{24}{11}$ & $\Z_{22}$ & $3{\times}4$ & $10$ & $0.273$ & $33.00$ & Halved PP $\code{90}{21}{11}$~\cite{Lee2026UltraHighRate} & $(-2, +3, 0, 0)$ \\
$\code{92}{23}{12}$ & $\Z_{23}$ & $3{\times}4$ & $10$ & $0.250$ & $36.00$ & Halved PP $\code{100}{23}{12}$~\cite{Lee2026UltraHighRate} & $(-8, 0, 0, 0)$ \\
$\code{95}{39}{8}$ & $\Z_{19}$ & $3{\times}5$ & $10$ & $0.411$ & $26.27$ & GB $\code{126}{28}{8}$~\cite{Panteleev2021QCLDP} & $(-31, +11, 0, 0)$ \\
$\code{95}{19}{14}$ & $\Z_{19}$ & $4{\times}5$ & $10$ & $0.200$ & $39.20$ & CSS PP $\code{110}{8}{12}$~\cite{Lee2026UltraHighRate} & $(-15, +11, +2, 0)$ \\
$\code{96}{25}{12}$ & $\Z_{24}$ & $3{\times}4$ & $10$ & $0.260$ & $37.50$ & Halved PP $\code{100}{23}{12}$~\cite{Lee2026UltraHighRate} & $(-4, +2, 0, 0)$ \\
$\code{100}{30}{10}$ & $\Z_{5}{\times}\Z_{5}$ & $3{\times}4$ & $10$ & $0.300$ & $30.00$ & GB $\code{126}{28}{8}$~\cite{Panteleev2021QCLDP} & $(-26, +2, +2, 0)$ \\
$\code{100}{27}{12}$ & $\Z_{25}$ & $3{\times}4$ & $10$ & $0.270$ & $38.88$ & Halved PP $\code{100}{23}{12}$~\cite{Lee2026UltraHighRate} & $(0, +4, 0, 0)$ \\
$\code{104}{29}{12}$ & $\Z_{26}$ & $3{\times}4$ & $10$ & $0.279$ & $40.15$ & GB $\code{126}{28}{8}$~\cite{Panteleev2021QCLDP} & $(-22, +1, +4, 0)$ \\
$\code{108}{37}{10}$ & $\Z_{36}$ & $2{\times}3$ & $10$ & $0.343$ & $34.26$ & GB $\code{126}{28}{8}$~\cite{Panteleev2021QCLDP} & $(-18, +9, +2, 0)$ \\
$\code{108}{31}{12}$ & $\Z_{3}{\times}\Z_{9}$ & $3{\times}4$ & $10$ & $0.287$ & $41.33$ & GALA $\code{132}{30}{12}$~\cite{Yang2026GALA} & $(-24, +1, 0, -2)$ \\
$\code{108}{27}{13}$ & $\Z_{27}$ & $3{\times}4$ & $10$ & $0.250$ & $42.25$ & Halved PP $\code{110}{25}{13}$~\cite{Lee2026UltraHighRate} & $(-2, +2, 0, 0)$ \\
$\code{110}{45}{9}$ & $\Z_{22}$ & $3{\times}5$ & $10$ & $0.409$ & $33.14$ & GB $\code{126}{28}{8}$~\cite{Panteleev2021QCLDP} & $(-16, +17, +1, 0)$ \\
$\code{110}{22}{15}$ & $\Z_{22}$ & $4{\times}5$ & $10$ & $0.200$ & $45.00$ & CSS PP $\code{110}{8}{12}$~\cite{Lee2026UltraHighRate} & $(0, +14, +3, 0)$ \\
$\code{116}{30}{13}$ & $\Z_{29}$ & $3{\times}4$ & $10$ & $0.259$ & $43.71$ & GALA $\code{132}{30}{12}$~\cite{Yang2026GALA} & $(-16, 0, +1, -2)$ \\
$\code{116}{29}{14}$ & $\Z_{29}$ & $3{\times}4$ & $10$ & $0.250$ & $49.00$ & Halved PP $\code{130}{29}{14}$~\cite{Lee2026UltraHighRate} & $(-14, 0, 0, 0)$ \\
$\code{124}{33}{14}$ & $\Z_{31}$ & $3{\times}4$ & $10$ & $0.266$ & $52.16$ & Halved PP $\code{130}{29}{14}$~\cite{Lee2026UltraHighRate} & $(-6, +4, 0, 0)$ \\
$\code{126}{42}{11}$ & \textcolor{qteal}{$D_{21}$} & $2{\times}3$ & $10$ & $0.333$ & $40.33$ & GB $\code{126}{28}{8}$~\cite{Panteleev2021QCLDP} & $(0, +14, +3, 0)$ \\
$\code{127}{15}{18}$ & $\Z_{127}$ & $1{\times}1$ & $10$ & $0.118$ & $38.27$ & CSS PP $\code{190}{8}{18}$~\cite{Lee2026UltraHighRate} & $(-63, +7, 0, 0)$ \\
$\code{140}{36}{15}$ & $\Z_{35}$ & $3{\times}4$ & $10$ & $0.257$ & $57.86$ & Halved PP $\code{140}{31}{15}$~\cite{Lee2026UltraHighRate} & $(0, +5, 0, 0)$ \\
$\code{140}{28}{18}$ & $\Z_{28}$ & $4{\times}5$ & $10$ & $0.200$ & $64.80$ & CSS PP $\code{190}{8}{18}$~\cite{Lee2026UltraHighRate} & $(-50, +20, 0, 0)$ \\
$\code{150}{50}{12}$ & \textcolor{qteal}{$D_{25}$} & $2{\times}3$ & $10$ & $0.333$ & $48.00$ & CSS PP $\code{180}{42}{12}$~\cite{Lee2026UltraHighRate} & $(-30, +8, 0, 0)$ \\
$\code{155}{31}{19}$ & $\Z_{31}$ & $4{\times}5$ & $10$ & $0.200$ & $72.20$ & CSS PP $\code{190}{8}{18}$~\cite{Lee2026UltraHighRate} & $(-35, +23, +1, 0)$ \\
$\code{156}{53}{12}$ & $\Z_{52}$ & $2{\times}3$ & $10$ & $0.340$ & $48.92$ & CSS PP $\code{180}{42}{12}$~\cite{Lee2026UltraHighRate} & $(-24, +11, 0, 0)$ \\
$\code{165}{33}{20}$ & $\Z_{33}$ & $4{\times}5$ & $10$ & $0.200$ & $80.00$ & CSS PP $\code{170}{8}{20}$~\cite{Lee2026UltraHighRate} & $(-5, +25, 0, 0)$ \\
$\code{168}{56}{13}$ & \textcolor{qteal}{$\Z_2^3{\rtimes}\Z_7$} & $2{\times}3$ & $10$ & $0.333$ & $56.33$ & CSS PP $\code{180}{42}{12}$~\cite{Lee2026UltraHighRate} & $(-12, +14, +1, 0)$ \\
$\code{168}{46}{14}$ & $\Z_{42}$ & $3{\times}4$ & $10$ & $0.274$ & $53.67$ & CSS PP $\code{200}{46}{14}$~\cite{Lee2026UltraHighRate} & $(-32, 0, 0, 0)$ \\
$\code{172}{43}{18}$ & $\Z_{43}$ & $3{\times}4$ & $10$ & $0.250$ & $81.00$ & CSS PP $\code{180}{42}{12}$~\cite{Lee2026UltraHighRate} & $(-8, +1, +6, 0)$ \\
$\code{180}{46}{16}$ & $\Z_{45}$ & $3{\times}4$ & $10$ & $0.256$ & $65.42$ & CSS PP $\code{200}{46}{14}$~\cite{Lee2026UltraHighRate} & $(-20, 0, +2, 0)$ \\
$\code{180}{36}{21}$ & $\Z_{36}$ & $4{\times}5$ & $10$ & $0.200$ & $88.20$ & CSS PP $\code{190}{8}{18}$~\cite{Lee2026UltraHighRate} & $(-10, +28, +3, 0)$ \\
$\code{196}{51}{20}$ & $\Z_{49}$ & $3{\times}4$ & $10$ & $0.260$ & $104.08$ & Halved PP $\code{200}{43}{20}$~\cite{Lee2026UltraHighRate} & $(-4, +8, 0, 0)$ \\
$\code{208}{56}{20}$ & $\Z_{52}$ & $3{\times}4$ & $10$ & $0.269$ & $107.69$ & CSS PP $\code{220}{50}{16}$~\cite{Lee2026UltraHighRate} & $(-12, +6, +4, 0)$ \\
$\code{236}{61}{22}^\star$ & $\Z_{59}$ & $3{\times}4$ & $10$ & $0.258$ & $125.10$ & Halved PP $\code{245}{52}{22}$~\cite{Lee2026UltraHighRate} & $(-9, +9, 0, 0)$ \\
$\code{310}{126}{13}$ & $\Z_{62}$ & $3{\times}5$ & $10$ & $0.406$ & $68.69$ & Halved PP $\code{310}{126}{11}$~\cite{Lee2026UltraHighRate} & $(0, 0, +2, 0)$ \\
$\code{370}{150}{15}$ & $\Z_{37}$ & $6{\times}10$ & $10$ & $0.405$ & $91.22$ & Halved PP $\code{370}{150}{12}$~\cite{Lee2026UltraHighRate} & $(0, 0, +3, 0)$ \\
\addlinespace[2pt]
\multicolumn{8}{@{}l@{}}{\textit{Check weight $w = 12$ (11~codes)}} \\
$\code{96}{32}{12}$ & $\Z_{16}$ & $4{\times}6$ & $12$ & $0.333$ & $48.00$ & GALA $\code{132}{30}{12}$~\cite{Yang2026GALA} & $(-36, +2, 0, 0)$ \\
$\code{108}{37}{12}$ & $\Z_{18}$ & $4{\times}6$ & $12$ & $0.343$ & $49.33$ & GALA $\code{132}{30}{12}$~\cite{Yang2026GALA} & $(-24, +7, 0, 0)$ \\
$\code{112}{56}{8}$ & \textcolor{qteal}{$\Z_2^3{\rtimes}\Z_7$} & $1{\times}2$ & $12$ & $0.500$ & $32.00$ & Halved PP $\code{120}{43}{8}$~\cite{Lee2026UltraHighRate} & $(-8, +13, 0, 0)$ \\
$\code{115}{46}{10}$ & $\Z_{23}$ & $3{\times}5$ & $12$ & $0.400$ & $40.00$ & Halved PP $\code{120}{43}{8}$~\cite{Lee2026UltraHighRate} & $(-5, +3, +2, 0)$ \\
$\code{120}{61}{8}$ & $\Z_{20}$ & $3{\times}6$ & $12$ & $0.508$ & $32.53$ & Halved PP $\code{120}{43}{8}$~\cite{Lee2026UltraHighRate} & $(0, +18, 0, 0)$ \\
$\code{120}{40}{13}$ & $\Z_{20}$ & $4{\times}6$ & $12$ & $0.333$ & $56.33$ & GALA $\code{132}{30}{12}$~\cite{Yang2026GALA} & $(-12, +10, +1, 0)$ \\
$\code{126}{46}{12}$ & $\Z_{21}$ & $4{\times}6$ & $12$ & $0.365$ & $52.57$ & GALA $\code{132}{30}{12}$~\cite{Yang2026GALA} & $(-6, +16, 0, 0)$ \\
$\code{126}{42}{14}$ & $\Z_{21}$ & $4{\times}6$ & $12$ & $0.333$ & $65.33$ & GALA $\code{132}{30}{12}$~\cite{Yang2026GALA} & $(-6, +12, +2, 0)$ \\
$\code{130}{53}{10}$ & $\Z_{26}$ & $3{\times}5$ & $12$ & $0.408$ & $40.77$ & Halved PP $\code{132}{47}{10}$~\cite{Lee2026UltraHighRate} & $(-2, +6, 0, 0)$ \\
$\code{150}{60}{12}$ & $\Z_{2}{\times}\Z_{15}$ & $3{\times}5$ & $12$ & $0.400$ & $57.60$ & Halved PP $\code{150}{53}{12}$~\cite{Lee2026UltraHighRate} & $(0, +7, 0, 0)$ \\
$\code{240}{84}{18}$ & $\Z_{40}$ & $4{\times}6$ & $12$ & $0.350$ & $113.40$ & Halved PP $\code{240}{83}{17}$~\cite{Lee2026UltraHighRate} & $(0, +1, +1, 0)$ \\
\addlinespace[2pt]
\multicolumn{8}{@{}l@{}}{\textit{Check weight $w = 14$ (2~codes)}} \\
$\code{174}{87}{10}$ & $\Z_{29}$ & $3{\times}6$ & $14$ & $0.500$ & $50.00$ & Halved PP $\code{182}{81}{10}$~\cite{Lee2026UltraHighRate} & $(-8, +6, 0, 0)$ \\
$\code{200}{100}{11}$ & $\Z_{50}$ & $2{\times}4$ & $14$ & $0.500$ & $60.50$ & Halved PP $\code{203}{90}{11}$~\cite{Lee2026UltraHighRate} & $(-3, +10, 0, 0)$ \\
\end{longtable}
}

\end{document}